\documentclass[11pt,a4paper]{article}
\pdfoutput=1
\usepackage{jheppub}

\usepackage{etoolbox} 
\usepackage{graphicx} 
\usepackage{epstopdf} 
\usepackage{dcolumn} 
\usepackage{xcolor} 
\usepackage{amsmath,amssymb} 
\usepackage{hyperref} 
\usepackage[utf8]{inputenc} 
\usepackage[english]{babel} 
\usepackage{ifthen} 
\usepackage{blindtext} 
\usepackage{orcidlink} 
\usepackage{datetime2} 
\ifthenelse{\isundefined{\revtex}}{\usepackage[displaymath, mathlines]{lineno}}{} 

\graphicspath{{figures/}} 

\newboolean{articletitles}
\setboolean{articletitles}{true} 

\RequirePackage{xspace}
\RequirePackage{relsize}

\def\belletwo{\mbox{Belle~II}\xspace}

\def\babar{\mbox{\slshape B\kern-0.1em{\smaller A}\kern-0.1em
    B\kern-0.1em{\smaller A\kern-0.2em R}}\xspace}

\def\Pmu         {\ensuremath{\mu}\xspace}                 
\def\Pnu         {\ensuremath{\nu}\xspace}                 
                 
\def\Ppi         {\ensuremath{\pi}\xspace}                 
                 
\def\Prho        {\ensuremath{\rho}\xspace}                 
                 
\def\Ptau        {\ensuremath{\tau}\xspace}

\mathchardef\PDelta="7101
\mathchardef\PXi="7104
\mathchardef\PLambda="7103
\mathchardef\PSigma="7106
\mathchardef\POmega="710A
\mathchardef\PUpsilon="7107
                 
\def\PB      {\ensuremath{B}\xspace}                 
                 
\def\PD      {\ensuremath{D}\xspace}

\def\PK      {\ensuremath{K}\xspace}

\def\PW      {\ensuremath{W}\xspace}

\def\Pb      {\ensuremath{b}\xspace}                 
\def\Pc      {\ensuremath{c}\xspace}                 
\def\Pd      {\ensuremath{d}\xspace}                 
\def\Pe      {\ensuremath{e}\xspace}

\def\Pq      {\ensuremath{q}\xspace}                 
                 
\def\Ps      {\ensuremath{s}\xspace}                 
                 
\def\Pu      {\ensuremath{u}\xspace}

\def\epem       {\ensuremath{\Pe^+\Pe^-}\xspace}

\def\taup       {\ensuremath{\Ptau^+}\xspace}
\def\taum       {\ensuremath{\Ptau^-}\xspace}
\def\tautau     {\ensuremath{\Ptau^+\Ptau^-}\xspace}

\def\neu        {\ensuremath{\Pnu}\xspace}
\def\neub       {\ensuremath{\overline{\Pnu}}\xspace}

\def\neut       {\ensuremath{\neu_\tau}\xspace}
\def\neutb      {\ensuremath{\neub_\tau}\xspace}

\def\neul       {\ensuremath{\neu_\ell}\xspace}

\def\W      {\ensuremath{\PW}\xspace}

\def\quark     {\ensuremath{\Pq}\xspace}
\def\quarkbar  {\ensuremath{\overline \quark}\xspace}
\def\qqbar     {\ensuremath{\quark\quarkbar}\xspace}
\def\uquark    {\ensuremath{\Pu}\xspace}
\def\uquarkbar {\ensuremath{\overline \uquark}\xspace}

\def\dquark    {\ensuremath{\Pd}\xspace}

\def\squark    {\ensuremath{\Ps}\xspace}

\def\cquark    {\ensuremath{\Pc}\xspace}

\def\bquark    {\ensuremath{\Pb}\xspace}

\def\pion  {\ensuremath{\Ppi}\xspace}
\def\piz   {\ensuremath{\pion^0}\xspace}

\def\pip   {\ensuremath{\pion^+}\xspace}
\def\pim   {\ensuremath{\pion^-}\xspace}
\def\pipi  {\ensuremath{\pion^+\pion^-}\xspace}

\def\kaon  {\ensuremath{\PK}\xspace}
\def\Kbar  {\kern 0.2em\overline{\kern -0.2em \PK}{}\xspace}

\def\Kz    {\ensuremath{\kaon^0}\xspace}
\def\Kzb   {\ensuremath{\Kbar^0}\xspace}
\def\KzKzb {\ensuremath{\Kz \kern -0.16em \Kzb}\xspace}
\def\Kp    {\ensuremath{\kaon^+}\xspace}
\def\Km    {\ensuremath{\kaon^-}\xspace}

\def\KpKm  {\ensuremath{\Kp \kern -0.16em \Km}\xspace}
\def\KS    {\ensuremath{\kaon^0_{\rm\scriptscriptstyle S}}\xspace} 
\def\KL    {\ensuremath{\kaon^0_{\rm\scriptscriptstyle L}}\xspace} 
\def\Kstarz  {\ensuremath{\kaon^{*0}}\xspace}

\def\Kstar   {\ensuremath{\kaon^*}\xspace}

\def\Kstarp  {\ensuremath{\kaon^{*+}}\xspace}

\def\D       {\ensuremath{\PD}\xspace}
\def\Dbar    {\kern 0.2em\overline{\kern -0.2em \PD}{}\xspace}

\def\Dz      {\ensuremath{\D^0}\xspace}
\def\Dzb     {\ensuremath{\Dbar^0}\xspace}
\def\DzDzb   {\ensuremath{\Dz {\kern -0.16em \Dzb}}\xspace}
\def\Dp      {\ensuremath{\D^+}\xspace}
\def\Dm      {\ensuremath{\D^-}\xspace}

\def\DpDm    {\ensuremath{\Dp {\kern -0.16em \Dm}}\xspace}

\def\Dstarp  {\ensuremath{\D^{*+}}\xspace}

\def\B       {\ensuremath{\PB}\xspace}
\def\Bbar    {\ensuremath{\kern 0.18em\overline{\kern -0.18em \PB}{}}\xspace}
\def\Bb      {\ensuremath{\Bbar}\xspace}
\def\BBbar   {\ensuremath{\B\Bbar}\xspace} 
\def\Bz      {\ensuremath{\B^0}\xspace}
\def\Bzb     {\ensuremath{\Bbar^0}\xspace}
\def\Bu      {\ensuremath{\B^+}\xspace}
\def\Bub     {\ensuremath{\B^-}\xspace}
\def\Bp      {\ensuremath{\Bu}\xspace}
\def\Bm      {\ensuremath{\Bub}\xspace}

\def\Y#1S{\ensuremath{\PUpsilon{(#1S)}}\xspace}

\def\FourS {\Y4S}

\def\L {\ensuremath{\PLambda}\xspace}
\def\Lbar {\ensuremath{\kern 0.1em\overline{\kern -0.1em\PLambda}}\xspace}

\def\BF         {{\ensuremath{\cal B}\xspace}}

\def\BR         {\BF}
\newcommand{\decay}[2]{\ensuremath{#1\!\to #2}\xspace}         

\def\to                 {\ensuremath{\rightarrow}\xspace}

\def\CP                {\ensuremath{C\!P}\xspace}

\newcommand{\ACP}{\ensuremath{{\cal A}^{\CP}}\xspace}

\newcommand{\tev}{\ensuremath{\mathrm{\,Te\kern -0.1em V}}\xspace}
\newcommand{\gev}{\ensuremath{\mathrm{\,Ge\kern -0.1em V}}\xspace}
\newcommand{\mev}{\ensuremath{\mathrm{\,Me\kern -0.1em V}}\xspace}
\newcommand{\kev}{\ensuremath{\mathrm{\,ke\kern -0.1em V}}\xspace}
\newcommand{\ev}{\ensuremath{\mathrm{\,e\kern -0.1em V}}\xspace}
\newcommand{\gevc}{\ensuremath{{\mathrm{\,Ge\kern -0.1em V\!/}c}}\xspace}
\newcommand{\mevc}{\ensuremath{{\mathrm{\,Me\kern -0.1em V\!/}c}}\xspace}
\newcommand{\gevcc}{\ensuremath{{\mathrm{\,Ge\kern -0.1em V\!/}c^2}}\xspace}
\newcommand{\gevgevcccc}{\ensuremath{{\mathrm{\,Ge\kern -0.1em V^2\!/}c^4}}\xspace}
\newcommand{\mevcc}{\ensuremath{{\mathrm{\,Me\kern -0.1em V\!/}c^2}}\xspace}

\def\cm   {\ensuremath{\rm \,cm}\xspace}

\def\ns   {\ensuremath{{\rm \,ns}}\xspace}

\def\degrees{\ensuremath{^{\circ}}\xspace}

\def\gsim{{~\raise.15em\hbox{$>$}\kern-.85em
          \lower.35em\hbox{$\sim$}~}\xspace}
\def\lsim{{~\raise.15em\hbox{$<$}\kern-.85em
          \lower.35em\hbox{$\sim$}~}\xspace}

\newcommand{\abs}[1]{\ensuremath{\left\|#1\right\|}} 

\newcommand{\dedx}{\ensuremath{\mathrm{d}\hspace{-0.1em}E/\mathrm{d}x}\xspace}

\def\evtgen   {\mbox{\textsc{EvtGen}}\xspace}
\def\pythia    {\mbox{\textsc{Pythia8}}\xspace}
\def\kkmc     {\mbox{\textsc{KKMC}}\xspace}
\def\geant     {\mbox{\textsc{Geant4}}\xspace}

\newcommand{\eg}{\mbox{\itshape e.g.}\xspace}
\newcommand{\ie}{\mbox{\itshape i.e.}}

\usepackage{siunitx}
\def\signalBz         {\decay{\Bz}{\Kp\pim\piz}}
\def\signalBp         {\decay{\Bp}{\KS\pip\piz}}
\def\controlBz        {\decay{\Bm}{\Dz[\Km\pip\piz]\pim}}
\def\controlBp        {\decay{\Bzb}{\Dp[\KS\pip\piz]\pim}}
\def\antisignalBz     {\decay{\Bzb}{\Km\pip\piz}}
\def\antisignalBp     {\decay{\Bm}{\KS\pim\piz}}

\def\vecq		{\ensuremath{\left\lvert\vec{q}\right\lvert}\xspace}
\def\vecqz		{\ensuremath{\left\lvert\vec{q}_0\right\lvert}\xspace}
\def\vecp		{\ensuremath{\left\lvert\vec{p}\right\lvert}\xspace}

\def\deltae         {\ensuremath{\Delta E}\xspace}
\def\mprime         {\ensuremath{m'}\xspace}
\def\thetaprime     {\ensuremath{\theta'}\xspace}
\def\mucs           {\ensuremath{C'}\xspace}

\def\Xbar    {\kern 0.2em\overline{\kern -0.2em X}{}\xspace}

\def\sphysics {\mbox{\textsc{sphysics}}\xspace}

\graphicspath{{figures_prelim/}}

\begin{document}

\preprint{\shortstack[r]{%
Belle II Preprint 2026-027\\
KEK Preprint 2026-24}}

\title{Measurement of the isospin sum-rule parameter \boldmath{$I_{K^*\pi}$} from Dalitz plot analyses of the decays \boldmath{\signalBp} and \boldmath{\signalBz} at \boldmath{\belletwo}
}
\collaboration{The Belle II Collaboration}
  \author{M.~Abumusabh\,\orcidlink{0009-0004-1031-5425},} 
  \author{I.~Adachi\,\orcidlink{0000-0003-2287-0173},} 
  \author{A.~Aggarwal\,\orcidlink{0000-0002-5623-3896},} 
  \author{Y.~Ahn\,\orcidlink{0000-0001-6820-0576},} 
  \author{H.~Aihara\,\orcidlink{0000-0002-1907-5964},} 
  \author{M.~Akdag\,\orcidlink{0009-0004-3728-1077},} 
  \author{N.~Akopov\,\orcidlink{0000-0002-4425-2096},} 
  \author{A.~Akram\,\orcidlink{0000-0003-0198-5852},} 
  \author{S.~Alghamdi\,\orcidlink{0000-0001-7609-112X},} 
  \author{M.~Alhakami\,\orcidlink{0000-0002-2234-8628},} 
% ...

\emailAdd{coll-publications@belle2.org}
\abstract{Measurements of branching fractions and \CP asymmetries in $B \to K^*\pi$ decays proceeding via $\bquark \to \squark$ transitions provide sensitive probes for physics beyond the Standard Model. To cancel leading theoretical uncertainties, four $\B \to \Kstar\pi$ decay modes related by isospin symmetry are combined to form the isospin sum-rule parameter $I_{\Kstar\pi}$, which is predicted to be zero in the Standard Model within percent-level uncertainties. 
We report the first determination of $I_{\Kstar\pi}$ extracted from a single dataset via Dalitz plot analyses of {\decay{\Bp}{\Kz\pip\piz}\xspace} and \signalBz decays. The analysis is based on a sample of energy-asymmetric $e^+e^-$ collisions at the $\Upsilon(4S)$ resonance corresponding to an integrated luminosity of $365\,\mathrm{fb}^{-1}$, which was collected with the Belle~II detector at the SuperKEKB collider.
We measure the branching fractions and \CP asymmetries for eight (twelve) intermediate resonances in {\decay{\Bp}{\Kz\pip\piz}\xspace} (\signalBz) decays, as well as for the inclusive decay modes including all possible intermediate states.
The analysis provides the first evidence for the non-resonant {\decay{\Bp}{\Kz\pip\piz}\xspace} decay, the first determination of $\Bz \to K_2^*(1980)^0[\to \Kp \pim] \piz$, $\Bz \to K_3^*(1780)^+ \pim$ and $\Bz \to \rho_3(1690)^- \Kp$ decays, as well as multiple world leading results.
Combining our results for the $K^*$ resonances, we obtain $I_{\Kstar\pi} = 0.50 \pm 0.34 \pm 0.11$, where the first uncertainty is statistical and the second systematic. The result is consistent with the Standard Model prediction at $1.4\sigma$ level.
}

\maketitle
\flushbottom

\section{Introduction}
\label{sec:Introduction}

Hadronic \B meson decays to final states via tree-level $\bquark \to \uquark \uquarkbar \squark$ transitions are strongly suppressed in the Standard Model (SM) due to the smallness of the associated Cabibbo-Kobayashi-Maskawa (CKM) matrix elements. 
Hence, the loop-level decay via the emission and reabsorption of a \W boson is of comparable strength.
New particles not included in the SM may contribute in the loop diagram and modify the branching fractions and \CP asymmetries of these decays, making them sensitive to physics beyond the SM. 
However, theoretical predictions of branching fractions and \CP asymmetries for these channels suffer from significant uncertainties due to nonfactorizable hadronic contributions. In particular, long-distance final-state rescattering effects pose challenges to the reliable calculation of $1/m_b$ corrections of the corresponding decay amplitudes within perturbative approaches. To cancel theoretical uncertainties and provide a precise SM prediction, four decays related by isospin symmetry are combined to form the  $\Kstar\pi$~\footnote{$\Kstar$ refers to the $K^*(892)$ resonance throughout this article unless stated otherwise.} isospin sum-rule parameter~\cite{Gronau:2005kz, K*_sum_rule}
\begin{equation}
\begin{aligned}
I_{\Kstar\pi} &= \ACP_{K^{*+}\pim} + \ACP_{K^{*0}\pip}\frac{\BF_{K^{*0}\pip}}{\BF_{K^{*+}\pim}}\frac{\tau_0}{\tau_+} - \ACP_{K^{*+}\piz}\frac{2\BF_{K^{*+}\piz}}{\BF_{K^{*+}\pim}}\frac{\tau_0}{\tau_+} - \ACP_{K^{*0}\piz}\frac{2\BF_{K^{*0}\piz}}{\BF_{K^{*+}\pim}}
\end{aligned}
\label{eq:IKstpi}
\end{equation}
which relates the direct \CP asymmetries $\ACP_{X}$ of the four decays\footnote{Charge conjugation is implied throughout this article unless stated otherwise.} $\Bp \to \Kstarp \piz$, $\Bp \to \Kstarz \pip$,  $\Bz \to \Kstarp \pim$ and $\Bz \to \Kstarz \piz$.  
The quantities $\BF_{X}$ are the branching fractions of the $B$ meson decay to the final state $X$ and
$\tau_+$ and $\tau_0$ are the lifetimes of the \Bp and \Bz mesons.
The asymmetry $\ACP_{X}$ is defined as
\begin{equation}
\begin{aligned}
\ACP_{X} = \frac{\Gamma(\Bbar \to \Xbar) - \Gamma(\B \to X)}{\Gamma(\Bbar \to \Xbar) + \Gamma(\B \to X)},
\end{aligned}
\label{eq:ACP}
\end{equation}
where $\Gamma$ is the partial decay width to the final state $X$.
The same sum-rule holds in the $B\to K\pi$ system in which the analogous parameter $I_{K\pi}$ is measured to be $-0.03 \pm 0.13 \pm 0.04$, which is in agreement with the SM~\cite{IKpi}. The extension to the $B\to\Kstar\pi$ system is motivated by the expected ratios of tree to penguin amplitudes being approximately 2–3 times larger than in the $B\to K\pi$ system. This potentially leads to enhanced direct \CP asymmetries and provides increased sensitivity to physics beyond the Standard Model~\cite{K*_sum_rule}. While there are different measurements~\cite{PhysRevD.96.072001, PhysRevD.83.112010} of all the quantities needed to calculate $I_{\Kstar\pi}$, there is no determination of the value which takes into account possible correlations between the uncertainties in the input quantities. 
Using world averages~\cite{ParticleDataGroup:2026aaa} for all inputs and assuming no correlations gives $I_{\Kstar\pi} = 0.47 \pm 0.40$.

In the SM, $I_{\Kstar\pi}$ is expected to vanish up to corrections of a few percent~\cite{Bell:2015koa,K*_sum_rule}. 
Deviations from the SM prediction for $I_{\Kstar\pi}$ could arise from a variety of new-physics scenarios. Among these, contributions from an extended electroweak penguin sector have been identified as particularly interesting~\cite{IKstpi_NP}.

The $B\to \Kstar\pi$ decay appears as an intermediate resonant subprocess of the three-body decay $B\to K\pi\pi$.
We measure the decays \signalBp and \signalBz, which contain as subprocesses all four $\B \to \Kstar \pi$ decays needed to determine $I_{\Kstar\pi}$.
The \signalBp and \signalBz decays also contain subprocesses that proceed via different mechanisms, including intermediate resonances, \eg \Prho resonances, and non-resonant three-body decays. These subprocesses interfere with each other to form the total amplitude describing the three-body $B$ decay.
To disentangle the individual subprocesses and measure their branching fractions and \CP asymmetries, we perform a Dalitz plot analysis of the $B$ decays.

We use data collected with the \belletwo detector at the SuperKEKB facility, where energy-asymmetric \epem collisions at the \FourS resonance are produced. 
The sample contains $(387 \pm 6)\!\times\! 10^6$ $\FourS\to B\bar B$ events corresponding to an integrated luminosity of $365\,\mathrm{fb}^{-1}$.
%
We apply equivalent reconstruction and selection requirements on both $B$ decay channels, where possible.
We train channel-specific multivariate algorithms to suppress the dominant background source, $\epem \to \qqbar$ events, where \quark indicates a \uquark, \dquark, \cquark or \squark quark. 
We construct probability density functions (PDFs) for the signal and background components in observables that provide discrimination between them.
We then perform an unbinned maximum likelihood fit to both flavor states (\ie~$\Bp/\Bm$ and $\Bz/\Bzb$) to extract the physics parameters of interest.
We validate the results in ensemble tests and correct for imperfections in the simulation by comparing it with \epem collision data recorded below the energy threshold for $B\bar{B}$ production and via dedicated control channels.
We determine systematic uncertainties arising from our analysis method and external inputs.
To avoid experimenter bias, we examine the data in the signal region only after all criteria have been finalized using simulated data. 

The article is structured as follows. In Sec.~\ref{sec:AmplitudeAnalysisFormalism} we describe the formalism used for the Dalitz plot analysis. 
The experimental setup, including the detector and the simulated data, is discussed in Sec.~\ref{sec:ExperimentAndSimulation}. 
We describe the sample selection in Sec.~\ref{sec:SampleSelection} followed by the determination of the physics parameters from an unbinned maximum likelihood fit in Sec.~\ref{sec:DeterminationofPhysicsParameters}. 
The reconstruction efficiency and the corrections applied to account for mismodeling between data and simulation are described in Sec.~\ref{sec:EfficiencyCorrections}.
We discuss the resonance selection in Sec.~\ref{sec:ResonanceSelection} followed by the evaluation of the systematic uncertainties in Sec.~\ref{sec:SystematicUncertainties}.
The results are presented in Sec.~\ref{sec:Results} and our conclusion given in Sec.~\ref{sec:Conclusion}.

\section{Dalitz plot analysis formalism}
\label{sec:AmplitudeAnalysisFormalism}

The differential decay rate of pseudoscalar \B meson decays
to three 
pseudoscalar particles, 
\decay{{B}}{{P_{1}\ P_{2}\ P_{3}}}, 
depends on only two kinematic variables.
We choose the squared invariant masses of two of the three two-body subsystems, \ie, $(m_{12}^2, m_{23}^2)$\footnote{The third invariant mass squared can be determined from $m_{B}^2 + m_{1}^2 + m_{2}^2 + m_{3}^2 = m_{12}^2 + m_{13}^2 + m_{23}^2$, where $m_B$, $m_1$, $m_2$ and $m_3$ are the masses of the \B meson, ${P_{1}}$, ${P_{2}}$ and ${P_{3}}$.}.
These two variables span the so-called Dalitz plane, motivating the name \textit{Dalitz plot analysis}.
For the \signalBp and \signalBz analyses, ${P_1}$ is the kaon ($\KS$ and $\Kp$ respectively), while ${P_2}$ is the charged pion ($\pip$ and $\pim$ respectively) and ${P_3}$ is the neutral pion.

The differential decay rate in the Dalitz plane reads~\cite{ParticleDataGroup:2026aaa}
\begin{equation}
d\Gamma = \frac{1}{(2\pi)^3} \frac{1}{32m_B^3}|\mathcal{M} |^2 dm_{12}^2dm_{23}^2,
\end{equation}
where $\mathcal{M}$ is the decay matrix element, which is proportional to the amplitude~$\mathcal{A}$ of the decay.

\subsection{Isobar model}

We describe the three-body decay as two sequential two-body decays via resonance states in the isobar model~\cite{Hansen:1973gb,Herndon:1973yn}.
As various subprocesses with different intermediate resonances can contribute to the three-body decay, we model the total amplitude as a coherent sum over amplitudes $\mathcal{A}_r$ for the individual contributions $r$, \ie,
\begin{equation}
\mathcal{A}(m_{12}^2, m_{23}^2) = \sum_r \mathcal{A}_r(m_{12}^2, m_{23}^2) = \sum_r c_r \psi_r(m_{12}^2, m_{23}^2).
\label{eq:signalAmplitude}
\end{equation}
This sum includes the resonance contributions as well as an amplitude for the non-resonant decay that is uniformly distributed in the Dalitz plane. The amplitudes $\mathcal{A}_r$ factorize into the complex coupling parameters $c_r$ and the decay amplitudes $\psi_r(m_{12}^2, m_{23}^2)$, which are characteristic of the contribution and model the 
distribution in the Dalitz plane. This allows a fit to separate the individual contributions.
The couplings contain phases generated by the weak interaction, which means that in general $c_r \neq \Bar{c}_r$\footnote{Here and in the following, the bar over a symbol denotes \CP conjugation.}.
The amplitude $\psi_r(m_{12}^2, m_{23}^2)$ models the strong interactions and thus $\psi_r(m_{12}^2, m_{23}^2) = \Bar{\psi}_r(m_{12}^2, m_{23}^2)$.
We normalize the decay amplitudes $\psi_r(m_{12}^2, m_{23}^2)$ over the Dalitz plane, such that
\begin{equation}
\iint_{DP} \left\lvert \psi_r(m_{12}^2, m_{23}^2) \right\lvert^2 dm_{12}^2 dm_{23}^2 =1.
\label{eq: psi normalization}
\end{equation}

The decay amplitude for a resonance in the $ij$ system consists of four parts: 
\begin{equation}
\psi_r(m_{12}^2, m_{23}^2) = L_r(m_{ij}^2) \times T_r(m_{12}^2, m_{23}^2) \times B_r (m_{ij}^2) \times B_{\B}(m_{ij}^2).
\label{eq:Psi_dependence}
\end{equation}
The term $T_r(m_{12}^2, m_{23}^2)$ describes the angular dependence of the resonance $r$. We use the Zemach tensor formalism~\cite{Zemach} which evaluates $T_r(m_{12}^2, m_{23}^2)$ for a spin-$J$ resonance in the ($12$) ($K\pi$) system as \cite{Bevan:2014iga}:
\begin{equation}
\label{eq:ang_dep}
\begin{aligned}
J=0:\quad T_r &= 1,\\
J=1:\quad T_r &= -2|\vec{p}||\vec{q}| \cos\theta_{H},\\
J=2:\quad T_r &= \frac{4}{3} (|\vec{p}||\vec{q}|)^2 \left[ 3\cos^2\theta_{H} - 1 \right],\\
J=3:\quad T_r &= -\frac{24}{15} (|\vec{p}||\vec{q}|)^3 \left[ 5\cos^3\theta_{H} - 3\cos\theta_{H} \right],\\
J=4:\quad T_r &= \frac{16}{35} (|\vec{p}||\vec{q}|)^4 \left[ 35\cos^4\theta_{H} - 30\cos^2\theta_{H} + 3 \right]~.\\
\end{aligned}
\end{equation}
%
Here $\vec{p}$ is the momentum of the bachelor particle, \ie~particle $3$ for a resonance in system $(12)$, and $\vec{q}$ is the momentum of one of the daughters of the resonance called the \textit{spin analyzer}, both evaluated in the rest-frame of the resonance, and
$\theta_{H}$ is the angle between $\vec{p}$ and $\vec{q}$. 
As the spin analyzer, we choose particle $2$ for resonances in the $(12)$ system, particle $3$ for resonances in the $(23)$ system and particle $1$ for resonances in the $(13)$ system.

The terms $B_{r}(m_{ij}^2)$ and $B_{\B}(m_{ij}^2)$ are orbital angular momentum barrier factors. 
In the two-body decay of a spin-$J$ state additional energy is needed to create the angular momentum $L=J$ between the decay products to conserve angular momentum. 
We use the Blatt-Weisskopf parametrization (Blatt and Weisskopf, 1952) from Ref.~\cite{Bevan:2014iga}, which reads:
\begin{equation}
\begin{aligned}
J=0:\quad B &= 1,\\
J=1:\quad B &= \sqrt{\frac{z_0+1}{z+1}},\\
J=2:\quad B &= \sqrt{\frac{z_0(z_0+3)+9}{z(z+3)+9}},\\
J=3:\quad B &= \sqrt{\frac{z_0\bigl(z_0(z_0+6)+45\bigr)+225}{z\bigl(z(z+6)+45\bigr)+225}},\\
J=4:\quad B &= \sqrt{\frac{z_0\bigl(z_0\bigl(z_0(z_0+10)+135\bigr)+1575\bigr)+11025}{z\bigl(z\bigl(z(z+10)+135\bigr)+1575\bigr)+11025}}.
\end{aligned}
\label{eq: Barrier factor}
\end{equation}
Here $z=(q(m_{ij}^2)R)^2$, where $q(m_{ij}^2)$ is the momentum of the decay daughters, and $R$ is a scale factor for the momentum related to the radius of the interaction potential between the two decay products.
For $B_{\B}(m_{ij}^2)$, we take $q(m_{ij}^2)$ to be the momentum of the bachelor particle in the resonance rest-frame. 
For $B_{r}(m_{ij}^2)$, we take the two-body breakup momentum of the resonance decay, \ie
\begin{equation}
\left\lvert\vec{q}\right\lvert(m_{ij}^2) = \frac{\sqrt{(m_{ij}^2-(m_i+m_j)^2)(m_{ij}^2-(m_i-m_j)^2)}}{2m_{ij}}.
\label{eq: breakup momentum}
\end{equation}
Equivalently, $z_0 = (q_0 R)^2$, where $q_0 = q(m_{\B})$ for $B_{\B}$ and $q_0 = q(m_{0,r}^2)$ for $B_{r}$ where $m_{0,r}$ is the nominal mass of the resonance.

The functions $L_r(m_{ij}^2)$ describe the line shape of the resonance propagator. 
We use various parameterizations for the lineshape of the resonances. 
Before introducing their parametrization we define $m_0$ and $\Gamma_0$ as the nominal mass and width of the resonance, $\left\lvert\vec{q}(m_{ij}^2)\right\lvert$ is the two-body breakup momentum of the isobar resonance decay from Equation~\ref{eq: breakup momentum} and \vecqz is the two-body breakup momentum for $m_{ij} = m_0$.

Most resonance line shapes are modeled by a relativistic Breit-Wigner amplitude.
For a resonance in system $(ij)$ it is given by
\begin{equation}
L_r(m_{ij}^2) = \frac{m_{0}\Gamma_{0}}{m_{0}^2-m_{ij}^2-im_{0}\Gamma_r(m_{ij}^2)}.
\end{equation}
Here, $\Gamma_r(m_{ij}^2)$ is the mass-dependent width given by
\begin{equation}
\Gamma_r(m_{ij}^2) = \Gamma_0 \frac{\left\lvert\vec{q}(m_{ij}^2)\right\lvert^{2J+1}}{\left\lvert\vec{q}_0\right\lvert^{2J+1}} \frac{m_{0}}{m_{ij}}\frac{B_r^2(m_{ij}^2)}{B_r^2(m_{0}^2)}
\label{eq: mass dependent width}
\end{equation}
where $B$ are the barrier factors from eq.~\ref{eq: Barrier factor}.

We model the $\Prho(770)^+$ resonance using the Gounaris-Sakurai lineshape~\cite{Gounaris_Sakurai}, which reads for a resonance in the $(ij)$ system
\begin{equation}
L_r(m_{ij}^2) = \frac{m_0\Gamma_0}{m_0^2-m_{ij}^2+f(m_{ij}^2) -im_{ij}\Gamma_r(m_{ij}^2)}.
\end{equation}
with $\Gamma(m_{ij}^2)$ being the mass-dependent width from eq.~\ref{eq: mass dependent width}.
The function $f$ is defined as
\begin{equation}
\begin{aligned}
f(m_{ij}^2)
&= \frac{\Gamma_0 m_0^2}{\lvert \vec{q}(m_{ij}^2) \rvert^3}
\Big[
    \lvert \vec{q}(m_{ij}^2) \rvert^2 \big( h(m_{ij}^2) - h_0 \big)
    + \big(m_0^2 - m_{ij}^2\big) \vecqz^2\, H
\Big] \, 
\end{aligned}
\end{equation}
with
\begin{align}
&h(m_{ij}^2) =\frac{2}{\pi}\frac{\left\lvert\vec{q}(m_{ij}^2)\right\lvert}{m_{ij}}\log\left( \frac{m_{ij}+2\left\lvert\vec{q}(m_{ij}^2)\right\lvert}{m_i+m_j} \right),\\
&h_0 = h(m_{ij}^2=m_0^2)\quad \text{and}\\
&H = (\frac{1}{8\vecqz^2} - \frac{1}{2m^2_0}) h_0  + \frac{1}{2\pi m^2_0}.
\end{align}

Finally, we model the S-wave $K\pi$ resonances, $K^{*}_{0}(800)$ and $K^{*}_{0}(1430)$, using a fit to $K\pi$ scattering data performed by Peláez and Rodas~\cite{Pel_ez_2022}. 
For $m_{ij} > 1.7\gevcc$, we set the Peláez-Rodas amplitude to zero and model the $K^{*}_{0}(1930)$ using a separate fit component.

\subsection{Considered resonances}

Due to finite statistical precision, we are able to resolve only those resonances with sufficient intensity in the data. 
We define a large set of resonances which could potentially be observed in data. 
To this end, we include all physically allowed resonances with $J\leq 3$ that are listed as established in the Review of Particle Physics (RPP)~\cite{ParticleDataGroup:2026aaa}. 
In addition, we include the resonance $K_{4}^{*}(2045)$, which has $J=4$, since it was previously observed in an analysis using a dataset of comparable size~\cite{BESIII:2019apb}.
We list the resonances considered in Table~\ref{tab: amplitude model}. 
All parameters listed there are taken from the RPP~\cite{ParticleDataGroup:2026aaa}. 
If the resonance parameters are measured differently for different final states, we use the most precise result from a measurement that uses a final state considered in this work. 
Consequently, we use the same lineshape as in the corresponding measurement. 
If there is no measurement of the resonance's $R_r$ parameter for the barrier factor, we use $R_r = 5.1 \pm 1.0\gev^{-1}$, which corresponds to an assumed strong-interaction radius of $1\,\mathrm{fm}$. 
In the case of the charged and neutral $K^*(892)$ resonances, we use the values specific to the charge and production channel.

\begin{table}
\centering
\caption{Line shape parameters of the resonances considered. The lineshape parameterizations used are relativistic Breit-Wigner (RBW), Gounaris-Sakurai (GS) and Peláez-Rodas (PR), and their parameters are given in columns three to five.}
\label{tab: amplitude model}
\begin{tabular}{lllll}
\hline\hline
Resonance                        & Lineshape & $m_0 [\mevcc]$   &   $\Gamma_0 [\mev]$  &    $R [\gev^{-1}]$    \\ \hline
\multicolumn{5}{c}{$K^*$ Resonances}                                                  \\
\\
$(K\pi)^{*+}_0$ & PR      & - & - & -             \\
$(K\pi)^{*0}_0$ & PR      & - & - & -              \\
$K_0^*(1950)^+$     & RBW     & $1957 \pm 14$ & $170 \pm 50$ & $5.1\pm1.0$  \\
$K_0^*(1950)^0$     & RBW     & $1957 \pm 14$ & $170 \pm 50$ & $5.1\pm1.0$  \\
$K^*(892)^+$      & RBW     & $891.67  \pm 0.26$ & $51.4 \pm 0.8$ & $3.0 \pm 0.5$       \\
$K^*(892)^0$      & RBW     & $895.55  \pm 0.20$ & $47.3 \pm 0.5$ & $3.0 \pm 0.5$       \\
$K^*(1410)^+$     & RBW     & $1414 \pm 15$ & $232 \pm 21$ & $5.1\pm1.0$  \\
$K^*(1410)^0$     & RBW     & $1414 \pm 15$ & $232 \pm 21$ & $5.1\pm1.0$  \\
$K^*(1680)^+$     & RBW     & $1718 \pm 18$ & $320 \pm 110$ & $5.1\pm1.0$ \\
$K^*(1680)^0$     & RBW     & $1718 \pm 18$ & $320 \pm 110$ & $5.1\pm1.0$ \\
$K_2^*(1430)^+$     & RBW     & $1427.3 \pm 1.5$ & $100.0 \pm 2.2$ & $5.1\pm1.0$    \\
$K_2^*(1430)^0$     & RBW     & $1432.4 \pm 1.3$ & $109.0 \pm 5.0$ & $5.1\pm1.0$    \\
$K_2^*(1980)^+$     & RBW     & $1990 \pm 60$ & $348 \pm 50$ & $5.1\pm1.0$  \\
$K_2^*(1980)^0$     & RBW     & $1990 \pm 60$ & $348 \pm 50$ & $5.1\pm1.0$  \\
$K_3^*(1780)^+$     & RBW     & $1779 \pm 8$ & $161 \pm 17$ & $5.1\pm1.0$   \\
$K_3^*(1780)^0$     & RBW     & $1779 \pm 8$ & $161 \pm 17$ & $5.1\pm1.0$   \\
$K_4^*(2045)^+$     & RBW     & $2048 \pm 9$ & $199 \pm 27$ & $5.1\pm1.0$   \\
$K_4^*(2045)^0$     & RBW     & $2048 \pm 9$ & $199 \pm 27$ & $5.1\pm1.0$   \\
\hline
\multicolumn{5}{c}{$\rho$ Resonances}                                                   \\
\\

$\rho(770)^+$         & GS      & $775.26 \pm 0.23$ & $147.4 \pm 0.8$ &               \\
$\rho(1450)^+$        & RBW     & $1465 \pm 25$ & $400 \pm 60$ & $5.1\pm1.0$ \\
$\rho(1700)^+$        & RBW     & $1720 \pm 20$ & $250 \pm 100$ & $5.1\pm1.0$ \\
$\rho_3(1690)^+$      & RBW     & $1686 \pm 4$ & $186 \pm 14$ & $5.1\pm1.0$ \\
\hline
\multicolumn{5}{c}{Other}                                                   \\
\\
non-resonant         & Constant      & - & - & -              \\
\hline\hline
\end{tabular}
\end{table}


\subsection[Extraction of Branching Fractions and Direct \texorpdfstring{\CP}{CP} Violation Parameters]{Extraction of Branching Fractions and Direct \texorpdfstring{\boldmath{\CP}}{CP} Violation Parameters}

We define the branching fraction of a resonance $r$ as
\begin{equation}
\BF_r = F\!F_r\, \frac{N_{sig}}{N_{\B/\Bbar} \cdot \overline{\eta}} = F\!F_r\, \BF_{\text{inc}},
\label{eq:BRs}
\end{equation}
where $N_{sig}$ is the measured yield of inclusive $B\to K\pi\pi$ decays, \ie~the considered three-body decay including all possible intermediate states. The total number of produced \B and \Bbar mesons is
\begin{equation}
    N_{\B / \Bbar}= 2N_{\FourS}f^{+-/00},
\end{equation}
where $N_{\FourS}$ is the number of produced $\FourS$ mesons, which is $(387.1 \pm 5.6) \!\times\! 10^6$, and $f^{+-/00}$ is the  branching fraction of the \FourS to either $\B^+\B^-$ or $\B^0\Bbar^0$, which is $0.5113 \pm 0.0108$ for $\B^+\B^-$\footnote{The uncertainty on $f^{+-}$ is symmetrized by taking the larger of the two asymmetric uncertainties.} and $0.4861 \pm 0.0080$ for $\B^0\Bbar^0$~\cite{HeavyFlavorAveragingGroupHFLAV:2024ctg:19210609}.
The experimental acceptance $\overline{\eta}$ is averaged over the Dalitz plane: 
\begin{equation}
\overline{\eta} =  \frac{\iint_{DP}\eta(m_{12}^2, m_{23}^2) \left(\left\lvert \Bar{\mathcal{A}}\right\rvert^2 + \left\lvert \mathcal{A}\right\rvert^2  \right) dm_{12}^2dm_{23}^2}{\iint_{DP} \left(\left\lvert \Bar{\mathcal{A}}\right\rvert^2 + \left\lvert \mathcal{A}\right\rvert^2  \right) dm_{12}^2dm_{23}^2}
\label{eq: averaged acceptance}
\end{equation}
where $\eta(m_{12}^2, m_{23}^2)$ is the acceptance at the specified coordinates and the integration is over the Dalitz plane. The quantities $F\!F_{r}$ are the so-called \textit{Fit-Fractions} given by
\begin{equation}
\begin{aligned}
F\!F_{r} = \frac{\left\lvert \overline{c}_r \right\rvert^2 + \left\lvert c_r \right\rvert^2}{\iint_{DP} \left( \left\lvert \Bar{\mathcal{A}} \right\rvert^2 + \left\lvert \mathcal{A} \right\rvert^2 \right)\ dm_{12}^2dm_{23}^2}.
\end{aligned}
\end{equation}
The Fit-Fractions do not necessarily sum to one due to interference among the resonance amplitudes.
A value below (above) one indicates overall constructive (destructive) interference.

The inclusive direct \CP-violation is given by
\begin{equation}
\ACP_{\text{inc}} = \frac{\iint_{DP} \left( \left\lvert \Bar{\mathcal{A}} \right\rvert^2 - \left\lvert \mathcal{A} \right\rvert^2 \right)\ dm_{12}^2dm_{23}^2}{\iint_{DP} \left( \left\lvert \Bar{\mathcal{A}} \right\rvert^2 + \left\lvert \mathcal{A} \right\rvert^2 \right)\ dm_{12}^2dm_{23}^2},
\label{eq: inclusive ACP}
\end{equation}
and the direct \CP-violation for a resonance is given by
\begin{equation}
\ACP_{r} = \frac{\left\lvert \overline{c}_r \right\rvert^2 - \left\lvert c_r \right\rvert^2}{\left\lvert \overline{c}_r \right\rvert^2 + \left\lvert c_r \right\rvert^2}.
\end{equation}

For technical reasons, such as simplicity of binning and fit ranges, we perform a coordinate transformation to the so-called ``square'' Dalitz plot variables~\cite{PhysRevD.72.052002}. The new variables \mprime and \thetaprime are defined as
\begin{align}
\mprime &\equiv \frac{1}{\pi}\cos^{-1}\left( 2\frac{m_{12} - m_{12}^\mathrm{min}}{m_{12}^\mathrm{max} - m_{12}^\mathrm{min}} -1 \right)\quad \text{and}\\
\thetaprime &\equiv \frac{\theta_{H}}{\pi},
\end{align}
where $m_{12}^\mathrm{min}=m_1 + m_2$ and $m_{12}^\mathrm{max}=m_\B - m_3$ are the minimal and maximal allowed $m_{12}$ values.
Both $m'$ and \thetaprime can take values between zero and one, justifying the name ``square'' Dalitz plot variables.
The determinant $|J|$ of the Jacobian matrix of this variable transformation reads
\begin{equation}
\left\lvert J(\mprime, \thetaprime) \right\rvert = 4\vecp \vecq m_{12} \frac{\partial m_{12}}{\partial \mprime} \frac{\partial\cos\theta_{H}}{\partial \thetaprime}
\label{eq: Jacobian}
\end{equation}
where $\theta_{H}$ is the angle between \vecp and \vecq. The partial derivatives are
\begin{align}
\frac{\partial m_{12}}{\partial \mprime} &= -\frac{\pi}{2} \sin(\pi\mprime) (m_{12}^\mathrm{max} - m_{12}^\mathrm{min})\quad \text{and}\\
\frac{\partial\cos\theta_{H}}{\partial \thetaprime} &= -\pi \sin(\pi\thetaprime).
\end{align}


\section{Experiment and simulation}
\label{sec:ExperimentAndSimulation}
The \belletwo detector is located at SuperKEKB, where electrons and positrons collide at and near the \FourS resonance~\cite{Akai:2018mbz}.
The detector has a cylindrical geometry around the beam axis.
The inner tracking system reconstructs the trajectories of charged particles (tracks). It consists of a two-layer silicon-pixel detector~(PXD) surrounded by a four-layer double-sided silicon-strip detector~(SVD)~\cite{Belle-IISVD:2022upf} and a 56-layer central drift chamber~(CDC). In addition, the CDC measures the ionization energy loss (\dedx).
Only one sixth of the second layer of the PXD was installed for 
the data analyzed here.
The symmetry axis of these detectors, $z$, is nearly coincident with the direction of the electron beam and the polar angle $\theta$ is measured with respect to the positive $z$ axis.
The tracking detectors are enclosed by a time-of-propagation detector (TOP)~\cite{Kotchetkov:2018qzw} in the barrel region and an aerogel ring-imaging Cherenkov detector (ARICH) in the forward ($+z$) endcap. Together, these detectors provide charged-particle identification (PID). They are enclosed by an electromagnetic calorimeter (ECL) composed of CsI(Tl) crystals, which primarily measures the energies and arrival times of photons and electrons. A superconducting solenoid surrounding the ECL provides a magnetic field of $1.5~\mathrm{T}$ along the $z$ axis. The solenoid flux return is instrumented with resistive-plate chambers and plastic scintillator modules for the detection of muons, \KL, and neutrons.

We create simulated data sets which model the \epem physics processes and the detector response, to study the considered decay channels, estimate reconstruction efficiencies, model signal and background distributions and validate the analysis.
We generate $\epem\to\FourS\to\BBbar$ events using the \evtgen~\cite{Lange:2001uf} and \pythia~\cite{Sjostrand:2014zea} programs, and 
$\epem\to\qqbar$, where $\quark$ is a $u,d,c,$ or $s$ quark, using the \kkmc~\cite{Jadach:1999vf} and \pythia software.
We simulate the interaction of particles with the detector using the \geant~\cite{Agostinelli:2002hh} package.
Our simulation includes effects of beam-induced backgrounds~\cite{Lewis:2018ayu}.
Events in both simulated data and real data are reconstructed using the \belletwo analysis software framework~\cite{Kuhr:2018lps}.
 
We base the analysis on the resonances considered and use corresponding coupling parameters measured by the \babar collaboration in~\cite{PhysRevD.96.072001, PhysRevD.83.112010}. We rescale the models such that the $K^*(892)^0$ is the reference resonance in both cases, meaning that the phase of this resonance for both flavors is set to $0$ and that $|\bar{{c}}_{K^*(892)^0}|=1$.
We use the \sphysics package to calculate the amplitudes in eq.~\ref{eq:signalAmplitude}~\cite{SPhysics}.

We develop the analysis strategy and criteria using simulated data and only examine the Belle II signal data after finalizing the procedure.  

\section{Sample selection}
\label{sec:SampleSelection}

We select events using an online trigger that rejects most $\epem\to\tautau$ events using multiplicity requirements and $\epem\to\epem$ events using the total energy deposited in the calorimeter.

We require all tracks to have a polar angle within the acceptance of the CDC ($17\degrees < \theta < 150\degrees$) and to have a distance of closest approach to the interaction point (IP) of less than $2\cm$ along the $z$-axis and $0.5 \cm$ in the transverse direction.
In addition, we assign a \kaon or \pion hypothesis to each track according the PID information provided by all subdetectors except the PXD~\cite{Belle-II:2025tpe}.

We reconstruct neutral pion candidates from $\piz\to\gamma\gamma$ decays, where the $\gamma$ candidates are detected in the electromagnetic calorimeter as sets of adjacent crystals with energy deposits (clusters) that are not associated with a track.
Clusters are required to involve more than one crystal, to have an energy deposit greater than $100 \mev$ and a measured time within $200 \ns$ of the estimated collision time. 
We calculate, in the \piz rest frame, the angles between each photon and the boost vector of the \piz to the lab frame, and require the absolute value of the cosine of each angle to be below 0.97.
We also require the invariant diphoton mass to satisfy $123<m(\gamma\gamma)<144\mevcc$, a range of approximately $\pm 1.5$ times the $m(\gamma\gamma)$ resolution.
We only keep \piz candidates for which the absolute asymmetry of the individual photon energies in the laboratory frame, defined as $A_\gamma = |E_{\gamma}^1 - E_{\gamma}^2|/(E_{\gamma}^1 + E_{\gamma}^2)$, is below $0.9$.
We constrain the mass of the pion candidate to its nominal mass using the \texttt{kfit} algorithm~\cite{kFit}.

We form \KS candidates from pairs of oppositely charged pions with a dipion mass in the range $485<m(\pi\pi)<536\mevcc$, corresponding to approximately $\pm 10$ times the $m(\pip\pim)$ resolution.
We use two multivariate classifiers to select \KS candidates. 
The first suppresses combinatorial background and uses 15 input variables that include the kinematic information of the \KS and associated \pipi candidates. 
The most discriminating variables are the flight length of the \KS normalized by its uncertainty, and the angle between the direction of the \KS momentum and the vector connecting the interaction point and the vertex position. 
The second classifier reduces background from \L decays. 
It employs five input variables that capture kinematic information for the associated \pion candidates, PID information, and the invariant masses obtained when either one of the tracks is assumed to be a proton. 
The calculated $p\pi$ invariant masses are the most discriminating inputs of the second classifier.

We form \B meson candidates and perform a vertex fit using the \texttt{treeFit}~\cite{Krohn:2019dlq} algorithm and a \piz mass constraint.
We use the beam-constrained mass
\begin{equation}
    M_{bc} \equiv \sqrt{E_\mathrm{beam}^2 - \abs{\vec{p}_\B}^2}
\end{equation}
and energy difference,
\begin{equation}
\Delta E \equiv E_\B - E_\mathrm{beam},    
\end{equation}
as further selection criteria.
Here, $E_\mathrm{beam}$, $E_\B$, and $\vec{p}_\B$ are the beam energy, the \B meson energy, and the \B meson momentum in the \epem center-of-mass frame, respectively.
We select candidates that satisfy the criteria $5.276 < M_{bc} <5.285\gevcc$ and $-0.15 < \Delta E < 0.1\gev$.
To improve the resolution in the Dalitz-plane variables, we perform an additional vertex fit using the \texttt{treeFit} algorithm which also includes a \B meson mass constraint.

The selection requirements described above are optimized by maximizing the combined signal significance
\begin{equation}
    \frac{S_{\Bp}}{\sqrt{S_{\Bp} + B_{\Bp}}} \cdot \frac{S_{\Bz}}{\sqrt{S_{\Bz} + B_{\Bz}}},
\end{equation}
where $S_{\Bp/\Bz}$ and $B_{\Bp/\Bz}$ are the signal and background yields, respectively, in the \signalBp and \signalBz channel after applying the selection requirements.

We then reduce the contribution of the dominant background of $\epem\to\qqbar$ events, called continuum events, by training a boosted decision tree classifier for each of the two \B decay channels under study, similarly to Ref.~\cite{IKpi}.
The classifier uses several topological variables describing the shape of the events, vertex variables and flavor tagger information~\cite{GFlaT}.
We remove all charge information from the input variables, as well as variables that are correlated with the fit variables. Finally, we retain only those variables whose distributions agree between real data and simulated data, as verified using data from collisions below the \FourS energy.
We require the BDT output to satisfy $\text{BDT} > 0.8$, which rejects about $97\%$ of continuum events while retaining around $80\%$ of signal events for both channels.
This requirement is loose since the BDT output is used in the fit.

Decays which proceed to the reconstructed final state via a \D meson do not interfere with the \Kstar resonances of interest due to the long lifetime of the \D meson.
We thus consider these decays as backgrounds.
We use a \D meson veto to reject the most dominant backgrounds from decays via a \D meson. 
In the \signalBp channel, we veto $1.805 < m_{\KS\piz} < 1.925\gevcc$ in order to reject $\Bp\to\Dzb[\to\KS\piz]\pip$ decays.
In the \signalBz channel, we veto $1.805 < m_{\Kp\pim} < 1.925\gevcc$ in order to reject $\Bz\to\Dzb[\to\Kp\pim]\piz$ decays.
These windows correspond to approximately $\pm 8$ and $\pm 12$ times the \D meson mass resolution, respectively. 

After the selection described above each event contains an average of $1.07$ and $1.04$ candidates for the \signalBp and \signalBz channels, respectively.
We select among multiple \piz candidates by choosing the candidate with the smallest photon asymmetry $A_{\gamma}$.
If there are still multiple candidates, we select the one with the largest \B meson vertex fit probability.
This strategy selects the correct candidate in $60\%$ and $62\%$ of simulated \signalBp and \signalBz events with multiple candidates, respectively.
Using the selection criteria described above, we expect from simulation to see about $960$ and $2000$ signal events with reconstruction efficiencies of $16.6\%$ and $16.7\%$ in the \signalBp and \signalBz channels, respectively.
The predicted signal-to-background ratios are $25.4\%$ and $37.5\%$ for \signalBp and \signalBz.

Based on simulated data, we anticipate background contributions from $\epem \to \qqbar$ continuum events (\qqbar), as well as from non-signal \B meson decays that include partially reconstructed decays proceeding via \D mesons.
For \signalBp, we expect contributions from $\Bzb\to\Dp[\to\KS\pip]\rho^-[\to\pim\piz]$ and $\Bb\to\Dz[\to\KS\piz]X$ decays.
For \signalBz, we expect contributions from $\B\to\Dzb[\Kp\pim]X$ decays. Additionally, combinatorial backgrounds from unrelated particles originating from other \B decays (\BBbar) contribute to both signal decays.

\section{Determination of physics parameters}
\label{sec:DeterminationofPhysicsParameters}

For each channel, we perform an extended maximum likelihood fit to the unbinned distributions of \mprime, \thetaprime, \deltae and \mucs, simultaneously in the flavor and anti-flavor samples (\signalBp, \antisignalBp and \signalBz, \antisignalBz), to extract the resonance couplings $c_{r}$ and $\overline{c}_r$, as well as total signal and background yields.
From these, we calculate the branching fractions and \CP-violating asymmetries.
The flavor of the \B candidate is determined by the charge of the pion in the decay chain.
The variable \mucs is the output of the continuum suppression BDT transformed using the probability integral transformation (rarity transformation)~\cite{hoecker2009tmvatoolkitmultivariate}.
In this form, the signal component follows a uniform distribution.
Due to correlations between the sample components in the variables \deltae and \mprime, the \deltae PDF has, if not stated otherwise, \mprime as a conditional observable. 
The correlation comes from the fact that \mprime is directly related to the \piz momentum. 
This momentum in turn has a large impact on the \deltae resolution of the detector.
The total PDF for each event category,
\begin{equation}
    \mathcal{P}(\mprime, \thetaprime, \deltae, \mucs) = \mathcal{P}(\mprime, \thetaprime)\cdot \mathcal{P}(\deltae | \mprime) \cdot \mathcal{P}(\mucs),
    \label{eq:4d_PDF}
\end{equation}
factorizes in PDFs in the Dalitz plot variables, the PDF in \deltae, given \mprime and the PDF in \mucs. 
We perform the fit using the \texttt{zfit} framework~\cite{Eschle2025-ka}.
For both channels we consider the same event categories. 
These include the signal components, \qqbar and \BBbar backgrounds as well as background decays via \D mesons.
We discuss the categories and their modeling in the fit variables in the following. 

The signal distribution in the squared Dalitz plot variables is decomposed into a PDF for correctly reconstructed signal events called ``truth-matched'' (TM) events and a PDF for incorrectly reconstructed signal events called ``self-cross-feed'' (SCF) events. The total signal PDF reads
\begin{equation}\label{equ:sig_pdf}
\mathcal{P}_{\text{sig}}(\mprime, \thetaprime) = (1-\overline{f}_{\text{SCF}}) \mathcal{P}_{\text{TM}}(\mprime, \thetaprime) + \overline{f}_{\text{SCF}} \mathcal{P}_{\text{SCF}}(\mprime, \thetaprime),
\end{equation}
where $\overline{f}_{\text{SCF}}$ is the averaged SCF fraction of all signal events over the Dalitz plane.
The PDF for TM events is built from the absolute square of the amplitude in eq.~\ref{eq:signalAmplitude} and reads
\begin{equation}
\mathcal{P}_{\text{TM}}(\mprime, \thetaprime) = (1-f_{\text{SCF}}(\mprime, \thetaprime)) \eta(\mprime, \thetaprime) |J(\mprime, \thetaprime)| \frac{|\mathcal{A}(\mprime, \thetaprime)|^2}{N_{\text{TM}}}.
\label{pdf: TM pdf}
\end{equation}
Here, $N_\mathrm{TM}$ is a normalization constant, $|J(\mprime, \thetaprime)|$ is the determinant of the Jacobian for the transformation from standard to square Dalitz plot variables, $\eta(\mprime, \thetaprime)$ is the total signal acceptance modeled over the Dalitz plane and $f_{\text{SCF}}(\mprime, \thetaprime)$ is the SCF fraction modeled over the Dalitz plane.
The detector resolution of $5 \mevcc$ for TM events is much smaller than the widths of the resonances considered in Table \ref{tab: amplitude model} and hence neglected in eq.~\eqref{pdf: TM pdf}.
SCF events come mostly from false \piz candidates that are not reconstructed from the correct pair of photons and have hence a non-negligible resolution.
The PDF for SCF events reads
\begin{equation}
\begin{aligned}
\mathcal{P}_{\text{SCF}}(\mprime, \thetaprime) &=  f_{\text{SCF}}(\mprime_\mathrm{gen}, \thetaprime_\mathrm{gen}) \eta(\mprime_\mathrm{gen}, \thetaprime_\mathrm{gen}) |J(\mprime_\mathrm{gen}, \thetaprime_\mathrm{gen})| \\
& \frac{|\mathcal{A}(\mprime_\mathrm{gen}, \thetaprime_\mathrm{gen})|^2}{N_{\text{SCF}}} \circledast R_{\text{SCF}}(\mprime, \thetaprime; \mprime_\mathrm{gen}, \thetaprime_\mathrm{gen}).
\end{aligned}
\label{pdf: SCF pdf}
\end{equation}
Here, $N_\mathrm{SCF}$ is a normalization constant, $\mprime_\mathrm{gen}$ and $\thetaprime_\mathrm{gen}$ are the generator-level Dalitz plot variables without resolution effects, $R_\mathrm{SCF}(\mprime, \thetaprime; \mprime_\mathrm{gen}, \thetaprime_\mathrm{gen})$ is the resolution function for SCF events and $f_{\text{SCF}}(\mprime_\mathrm{gen}, \thetaprime_\mathrm{gen})$, $\eta(\mprime_\mathrm{gen}, \thetaprime_\mathrm{gen})$ and $|J(\mprime_\mathrm{gen}, \thetaprime_\mathrm{gen})|$ are the same as in eq.~\eqref{pdf: TM pdf}.
%
%
%
%
%
%
We determine the normalization constants such that
\begin{equation}
\begin{aligned}
1 &= \int_0^1\int_0^1 \mathcal{P}_{\text{TM/SCF}}(\mprime, \thetaprime) d\mprime d\thetaprime.
\end{aligned}
\label{eq: normalization}
\end{equation}

\begin{figure}
    \centering
        \includegraphics[width=0.7\textwidth]{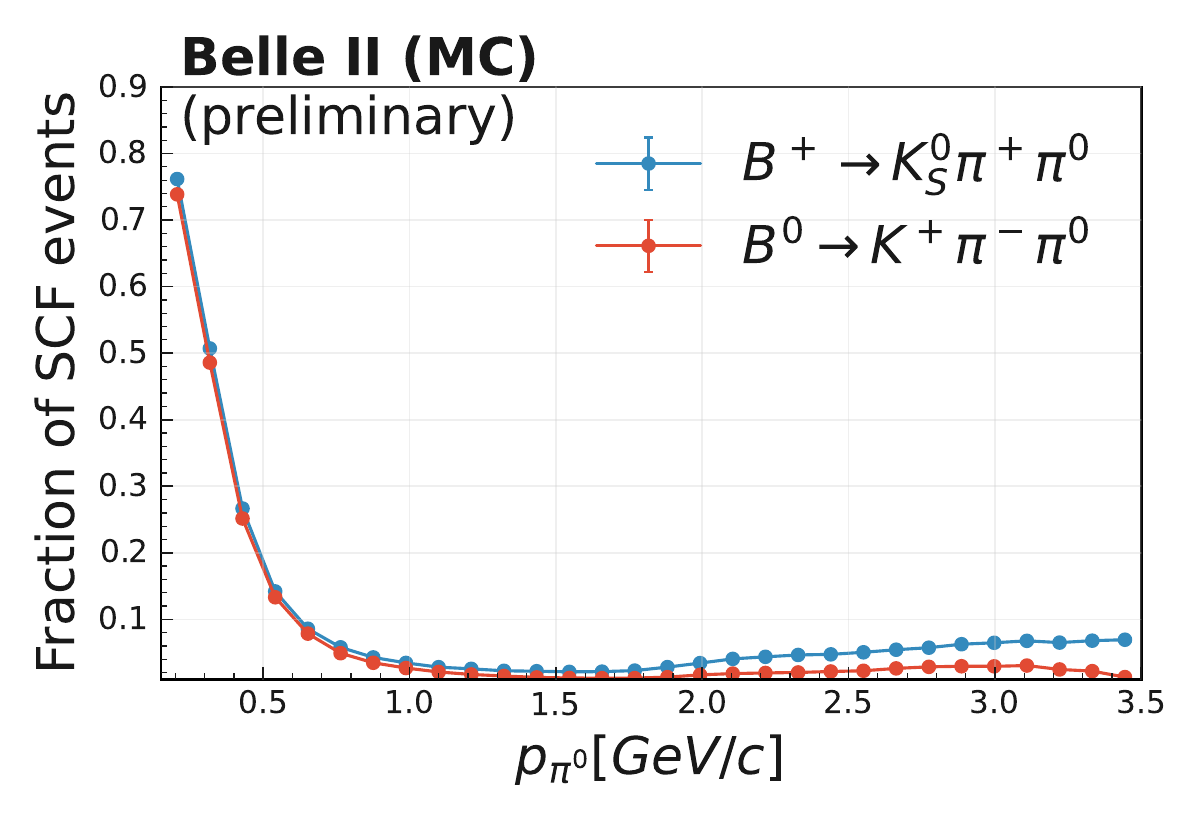}  
    \caption{Fraction of SCF events as a function of the \piz momentum for \signalBp (blue) and \signalBz (red) events.}
    \label{fig:SCF_per_piz_mom}
\end{figure}

We extract the acceptance and SCF fraction from simulated events distributed uniformly in the Dalitz plane. 
The acceptance is the fraction of all signal events generated at a specific point in the Dalitz plane that are reconstructed.
The SCF fraction is defined as the fraction of accepted signal candidates that are not truth matched at a specific point in the Dalitz plane.
We parameterize the acceptance and SCF fraction using 50 by 50 bin histograms in the square Dalitz plane. We interpolate linearly between the bin centers of the histograms.
In addition, we set both parameterizations to zero if the Dalitz plot position lies within the \D veto region.
The acceptance for each channel has a fairly uniform distribution in the Dalitz plane, with the exception of events with final-state particles at low momentum. 
We show the acceptance and SCF fraction as a function of the square Dalitz plot variables as determined on simulation in the Appendix (Fig.~\ref{fig:acc_scf}).
In particular, the acceptance is low for small values of $m'$ due to the requirements on the photon energies for low \piz momenta.
In contrast, the SCF fraction is large for low \piz momenta as the dominant source of SCF events comes from false low-energy photons that are wrongly paired with a correctly reconstructed photon to form a false $\pi^0$ candidate. 
We show the fraction of SCF events among all signal events as a function of the \piz momentum for \signalBp and \signalBz events in Fig.~\ref{fig:SCF_per_piz_mom}. In both channels it is larger at low \piz momenta, where the \piz reconstruction is less efficient and the probability of forming a \piz candidate from two incorrect photons is higher. It then decreases with increasing \piz momentum. For \signalBp events, the fraction of SCF events increases again slightly towards higher \piz momenta, due to the \KS reconstruction. At high \piz momentum, the \KS tends to have lower momentum, resulting in a lower reconstruction efficiency and an increased probability of forming \KS candidates from incorrect pion combinations.

The averaged SCF fraction is defined as 
\begin{equation}
\overline{f}_{\text{SCF}} = \frac{\int_0^1\int_0^1 f_{\text{SCF}}(\mprime, \thetaprime) \eta(\mprime, \thetaprime) |J(\mprime, \thetaprime)| |\mathcal{A}(\mprime, \thetaprime)|^2\ d\mprime d\thetaprime}{\int_0^1\int_0^1 \eta(\mprime, \thetaprime) |J(\mprime, \thetaprime)| |\mathcal{A}(\mprime, \thetaprime)|^2\ d\mprime d\thetaprime}.
\label{eq: averaged SCF fraction}
\end{equation}
We parameterize the resolution function $R_{\text{SCF}}(\mprime, \thetaprime; \mprime_\mathrm{gen}, \thetaprime_\mathrm{gen})$ of the SCF component by a four dimensional histogram using 35 bins in each dimension, determined from simulation.
The histogram is normalized such that

\begin{equation}
\int_0^1\int_0^1 R_{\text{SCF}}(\mprime, \thetaprime; \mprime_\mathrm{gen}, \thetaprime_\mathrm{gen})\ d\mprime d\thetaprime = 1 \quad  \forall  (\mprime_\mathrm{gen}, \thetaprime_\mathrm{gen}).
\end{equation}

We parameterize the \deltae distribution of the TM signal component with a \text{Johnson's $S_U$} function~\cite{Johnson1949} with different parameters in \mprime bins with bin edges [0.00, 0.10, 0.20, 0.26, 0.32, 0.38, 0.44, 0.50, 0.56, 0.62, 0.68, 0.74, 0.80, 0.90, 1.00]. 
We use the same binning for all \deltae PDFs that depend on \mprime.
The \mucs distribution of the TM signal component is flat by construction.

The \deltae distribution of the SCF signal component also follows a \text{Johnson's $S_U$} distribution which we model in bins of \mprime.
The width of the resulting PDFs is larger than for the TM case due to energy shifts from the incorrect reconstruction.
We model the SCF signal \mucs shape using a third-order polynomial.

As mentioned previously, a veto removes the most common \D meson decay modes. There are a small number of events containing a \D meson amongst their decay products that are outside the veto window or decay to a mass system where no veto is applied.
We consider three categories of decay via \D resonances.
First, in the \signalBp channel we consider \decay{\Bzb}{\Dp[\KS\pip]\rho^-[\pim\piz]} decays in which the charged pion coming from the $\rho^-$ is disregarded in the reconstruction of the \B meson.
Secondly, in the \signalBp channel we consider {\decay{\Bb}{\Dz[\KS\piz]X}\xspace} decays.
Due to the \D meson veto, the number of these decays is heavily reduced. 
The remaining events come mainly from mis-reconstructed \B mesons.
We consider {\decay{\B}{\Dzb[K^+\pim]X}\xspace} decays in the \signalBz channel.
These decays are also heavily reduced due to the \D meson veto.
We model each of these contributions in the Dalitz plane using a double-sided Crystal Ball (dCB) shape in the combined mass system of the \D meson decay products. 
We then correct this shape for acceptance effects.
The full PDF for the $D$ background reads
\begin{equation}
\begin{aligned}
\mathcal{P}_{D}(\mprime,\thetaprime) = (1-f_{\text{SCF}}(\mprime, \thetaprime)) \,\eta(\mprime, \thetaprime) \,|J(\mprime, \thetaprime)| \,\text{dCB}(\mathcal{T}(\mprime, \thetaprime)), 
\end{aligned}
\label{pdf: D pdf}
\end{equation}
where $\mathcal{T}(\mprime, \thetaprime) = m_{ij}$ and $m_{ij}$ is the invariant mass of the system of the decay products of the \D resonance.
In \deltae we use an exponential without \mprime dependence for {\decay{\Bb}{\Dz[\KS\piz]X}\xspace} and {\decay{\B}{\Dzb[K^+\pim]X}\xspace} decays.
For the \decay{\Bzb}{\Dp[\KS\pip]\rho^-[\pim\piz]} decays we use a Gaussian PDF which is not \mprime-dependent in \deltae.
For the \mucs distribution we use a first-order polynomial for all contributions.

We extract the continuum background distribution in the Dalitz plane from data using an $M_{bc}$ sideband defined as $5.24 < M_{bc} < 5.27\gevcc$.
This sample contains about $25\%$ \BBbar events and minor contributions from other sources.
We subtract these non-continuum contributions from the sideband sample using histograms of their simulated distributions.
We parameterize the PDF using a two-dimensional histogram with 50 bins in each dimension, apply a linear interpolation between the bin centers and apply the \D veto.
Due to the different $M_{bc}$ window, the decay kinematics of the side-band \qqbar events differ from those of the events in the signal region.
We correct for this effect by reweighting the side-band data using simulated \qqbar samples in the signal and sideband region.
We validate this procedure by splitting $M_{bc}$ sideband data into lower- and higher-$M_{bc}$ regions with the same data size and reweighting the lower $M_{bc}$ data to match the distribution of the higher $M_{bc}$ data using the simulated data for the corresponding $M_{bc}$ regions.
We then compare the reweighted distribution with the actual distribution in data and observe no significant mis-modeling.

We model the \deltae shape of the continuum background using an \mprime-dependent first-order polynomial. The \mucs shape is parametrized by a  modified exponential

\begin{equation}
\mathcal{P}_{\qqbar}(\mucs) = \frac{1}{N}e^{(a \mucs + b {\mucs}^{2} + c {\mucs}^{3})}
\label{pdf: qq mucs pdf}
\end{equation}
where $N$ is the normalization which is determined numerically within the \texttt{zfit} framework.

The remaining background events come from mis-reconstructed \BBbar events. 
Since there are no sidebands which are sufficiently large and pure in \BBbar events, we extract the \BBbar model in \mprime and \thetaprime as a two-dimensional histogram directly from simulated data. The histogram has 50 bins per dimension, is linearly interpolated between the bin centers and includes the \D veto.
In \deltae we use different modeling approaches for the \BBbar background events in \signalBp and \signalBz, as they originate from different \B decay channels leading to different \deltae distributions.
In the \signalBp channel we use the sum of an exponential and a constant in \deltae that depends on \mprime.
In the \signalBz we model the \BBbar background using an \mprime-dependent sum of a constant and a Gaussian. 
In \mucs we use a third-order polynomial for both channels.

We fix the parameters for all PDF components to the fit results obtained on simulated samples, except for the parameters of the \qqbar PDFs in \deltae and \mucs.
For the signal \deltae and \mucs shape, we use three parameters to correct for data-simulation differences.
In the fit in real data, we allow for a shift of the \deltae peak position, as well as a scale factor on the width. For the \mucs shape, we extract a tilt factor, i.e. we allow the slope to differ from the nominal value of $0$
\begin{equation}
    0 \to 0 + \Delta_{t}.
\end{equation}
We determine these parameters from fits to control samples.
For \signalBp we use the channel \controlBp, while for \signalBz we use \controlBz.
The shape of \deltae is mainly determined by the kinematics of the neutral pion, whose distribution is different in the signal and control samples for both signal channels. 
The \piz in the signal channel has on average a higher momentum since it is prompt. 
To account for this kinematic difference, we reweight the \piz momentum distribution of the control sample to match that of the signal sample before extracting the correction factors.

After constructing the normalized four-dimensional PDFs in equation~\ref{eq:4d_PDF} we extend each component to include a yield parameter. 
The yields of the background components for the two $B$ flavors are free parameters. However, we only have a single free total signal yield $N_{sig}$ which is related to the yields of the individual signal components via the average SCF fraction defined in eq.~\eqref{eq: averaged SCF fraction} and the inclusive \CP asymmetry defined in eq.~\eqref{eq: inclusive ACP} by
\begin{equation}
    N_{TM^{B/\overline{B}}} = (1-\overline{f}_{\text{SCF}})\frac{N_{sig}}{2}(1\mp\ACP_{\text{inc}}), 
\end{equation}
\begin{equation}
    N_{SCF^{B/\overline{B}}} = \overline{f}_{\text{SCF}}\frac{N_{sig}}{2}(1\mp\ACP_{\text{inc}}).
\end{equation}

We construct a total PDF which is the sum of the extended PDFs of the individual components.
To ensure the fit reliably finds the global minimum negative log likelihood, we perform 30 fit attempts with random start-parameter values. 
We choose the fit attempt with the lowest negative log likelihood.
Simulations indicate that about $25\,\%$ of fit attempts find the global minimum, where we assume that the lowest minimum found in 100 fit attempts is the global minimum.

\section{Efficiency corrections}
\label{sec:EfficiencyCorrections}

We correct for imperfections in the simulation of the reconstruction efficiencies of the \piz and \KS particles, the continuum suppression efficiency and the PID selection efficiency~\cite{Belle-II:2025tpe} using multiplicative factors derived from large samples of real and simulated data in control channels.

Due to the mis-modeling of ECL variables, reconstruction efficiencies can differ between simulated and real data. 
To adjust for these differences, weights are determined in bins of the \piz momentum and polar angle $\cos(\theta)$. 
The weights are extracted from a sample of $\tau\to h\piz\nu$ decays, where $h$ can be either a kaon or a pion.

Differences between real and simulated data are also determined for the \KS reconstruction efficiency. 
Weights are applied as a function of momentum and polar angle $\cos(\theta)$ and of the \KS decay distance. 
The weights are calculated by comparing the number of \KS candidates in data and simulation using a sample of \Dstarp-tagged \decay{\Dz}{\KS\pip\pim} decays binned in the aforementioned variables.

The PID combines information from several sub-detectors. Mis-modeling of particle interactions or of individual detector responses can result in different efficiencies in data and simulation. These differences have a strong dependence on the momentum and polar angle of the corresponding track. 
We determine correction weights in bins of momentum and polar angle as explained in \cite{Belle-II:2025tpe}.

We train the continuum suppression BDT on simulated data. 
Due to imperfections in our simulations, the efficiency resulting from imposing a uniform BDT requirement across the Dalitz plane might be different in simulated and real data. 
We extract the efficiency in control samples by fitting for signal yields in the subsamples that pass or fail the BDT requirement. The data over simulation ratio of these control sample efficiencies is $0.993\pm0.011$ in the \controlBp sample and $0.999\pm0.012$ in the \controlBz sample; we use these factors to correct the branching fractions for \signalBp and \signalBz, respectively.

\section{Resonance selection}
\label{sec:ResonanceSelection}

Not all resonances listed in Table~\ref{tab: amplitude model} may contribute significantly to our data. Including all listed resonances in the fit to data may lead to overfitting (having more parameters than can be determined by the available data),
as well as fit instabilities arising from spurious local minima and nonphysically large interference effects.
To prevent overfitting, we select a set of resonances that significantly contribute to the data from the pool of resonances listed in Table~\ref{tab: amplitude model} in two steps.
First, we perform a fit to data in which we include all the resonances listed in Table \ref{tab: amplitude model}. Following Ref.~\cite{Guegan2015a}, we add an additional regularization term to the negative log-likelihood (NLL) for each resonance in the flavor and anti-flavor channels.
The adjusted NLL reads
\begin{equation}
\label{eq:NLL_inclCauchy}
    \mathrm{NLL'} = \mathrm{NLL} + \sum_r \ln{\left(1+\frac{|c_r|^2}{\Lambda^2}\right)} + \sum_r \ln{\left(1+\frac{|\Bar{c}_r|^2}{\Lambda^2}\right)}.
\end{equation}
We choose this Cauchy regularization term~\cite{Bicker2015,Kaspar:2019qpf}, since it suppresses insignificant resonances with small $|c_r|$, while it has a small gradient for high values of $|c_r|$, which ensures that no large bias is introduced for contributing resonances.
The regularization of the resonance depends only on the magnitude $|c_r|$ and on a common, tunable suppression parameter $\Lambda$.

We perform 20 attempted fits with random initial parameters using $\Lambda=0.03$.
The value of $\Lambda$ was tuned on simulated data to offer a balance between providing sufficient suppression of non-significant resonances and limiting the fit bias for contributing resonances.
We set the initial values of the coupling parameters of the well-known and expected resonances $K^{*+}(892)$, $K^{*-}(892)$ and $\rho^+(770)$ to random values near their expected couplings to ensure stable fits; all other coupling parameters are given random initial values close to zero.
In order to exclude fits that do not describe the data, we select fits that satisfy $\mathrm{NLL'} < \mathrm{NLL_{min}'} + 4$, where $\mathrm{NLL_{min}'}$ is the lowest $\mathrm{NLL'}$ value found. 
We sum the resonance strengths $|c_r| + |\Bar{c}_r|$ from the flavor and anti-flavor channels for each resonance and calculate the average over the coupling strengths of all accepted fits.
This procedure avoids revealing the values of the \CP asymmetries and branching ratios during the resonance selection procedure.
We then order the resonances by strength in descending order and choose a selection threshold between the two consecutive resonances with the highest ratio between their resulting strengths, selecting all resonances above the threshold.
We show the resulting resonance strengths and the chosen thresholds in the Appendix (Fig.~\ref{fig:res_sel}).

In a second step, we further refine the resonance set found in the first step by performing likelihood ratio tests (LRTs).
To this end, we create a large number of alternative resonance sets by removing each selected resonance individually. In addition, we create new sets by adding individual resonances from the set of initially non-selected resonances.
LRTs have the advantage over the regularization technique that they can test these different resonance set hypotheses against each other without biasing the fit. The LRT approach cannot be used for the full resonance selection, since the number of possible binary comparisons that have to be tested is too large.
We calculate the significance of adding or removing a resonance using Wilks's theorem~\cite{Wilks1938-xy}, assuming $\chi^2$ statistics with 4 degrees of freedom.
A resonance is added to the selected set if the improvement in the fit
from including the resonance has a significance exceeding $2\sigma$.
Conversely, a resonance is removed if its inclusion does not improve
the fit with a significance exceeding $2\sigma$.
We iteratively repeat this process starting from the most significant inclusion or exclusion until no change condition is met.
The resonance selection procedure is validated using different signal models on simulated data and yields stable results. 

The final selected resonance sets from the selection on data are:
\begin{itemize}
    \item \signalBp: $K^*(892)^+$, $K^*(892)^0$, $(K\pi)^{*+}_0$, $(K\pi)^{*0}_0$, $\rho(770)^+$, non-resonant, $\rho(1450)^+$, $K_0^*(1950)^0$, $K_2^*(1430)^0$
    \item \signalBz: $K^*(892)^+$, $K^*(892)^0$, $(K\pi)^{*+}_0$, $(K\pi)^{*0}_0$, $\rho(770)^+$, non-resonant, $\rho(1450)^+$, $\rho_3(1690)^+$, $K_0^*(1950)^+$, $K_2^*(1430)^+$, $K_2^*(1980)^+$, $K_2^*(1980)^0$, $K_3^*(1780)^+$
\end{itemize}

This resonance selection method is novel at \B factories.
It allows for a data-driven and objective selection of which resonances to include in the fit prior to the determination of the physical parameters of interest.
This method constitutes a substantial improvement over previous analyses of these channels in which resonance sets have been chosen ``ad hoc''~\cite{PhysRevD.96.072001, PhysRevD.83.112010}.

\section{Uncertainties}
\label{sec:SystematicUncertainties}


We list the statistical and systematic sources of uncertainty on the $I_{\Kstar\pi}$ value in Table~\ref{tab:IKstpi_unc}.
The corresponding individual branching fractions and \CP asymmetries of the selected resonances are listed in the Appendix in Tables~\ref{tab:Bp_unc_br} and \ref{tab:Bp_unc_ACP} for \signalBp and in Tables~\ref{tab:B0_unc_br} and \ref{tab:B0_unc_ACP} for \signalBz.
In the following we explain how each source of uncertainty is evaluated.

\subsection[Uncertainties affecting \texorpdfstring{\BR}{BR} values]{Uncertainties affecting \texorpdfstring{\boldmath{\BR}}{BR} values}

The sources of uncertainty listed below scale the measured branching fractions with different strengths for \signalBp and \signalBz. These uncertainties therefore cancel for the \ACP values, but do not always cancel for $I_{\Kstar\pi}$.

The total number of produced \FourS resonance decays is measured to be $(387.1\pm 5.6)\times 10^6$, with an uncertainty of $1.4\%$~\cite{HeavyFlavorAveragingGroupHFLAV:2024ctg:19210609}. This introduces a global scale uncertainty for all measured branching fractions. This global factor cancels for direct \CP violation and in $I_{\Kstar\pi}$.

The uncertainty on $f^{+-/00}$ translates into a relative uncertainty on branching fractions of $1.6\%$ for \Bz decays and $2.1\%$ for \Bp decays, which we take as systematic uncertainties.

Uncertainties on efficiency corrections directly impact the measured branching fractions, while canceling out for \ACP. We determine the effect on $I_{\Kstar\pi}$ by assuming the efficiency correction uncertainties to be uncorrelated.

For tracking, we determine the efficiency and its uncertainty using \decay{\epem}{\taup\taum} events, where one tau decays leptonically ($\decay{\tau}{l^{\pm}\neul\neutb}$, $l=e,\ \Pmu$) while the other decays hadronically to three charged pions (\decay{\tau}{3\pi^{\pm}\neut + n\piz}). 
The lepton and two of the charged pions are used to tag these \Ptau-pair events. The existence of the third pion can be inferred from charge conservation. 
The efficiency is determined by checking whether the last track is reconstructed or not. 
This procedure gives a systematic uncertainty of $0.24\%$ per charged track, which we use to calculate the uncertainty on the measured branching fractions.

Based on studies of the \controlBp and \controlBz channels, we quote $1.1\%$ and $1.2\%$ uncertainty, respectively, on the continuum suppression efficiency, and take these as systematic uncertainties on the \signalBp and \signalBz branching fractions.

\subsection[Uncertainties affecting \texorpdfstring{\BR}{BR} and \texorpdfstring{\ACP}{ACP} values]{Uncertainties affecting \texorpdfstring{\boldmath{\BR}}{BR} and \texorpdfstring{\ACP}{ACP} values}

We consider effects that change both measured branching fractions and \ACP values, which impact the determination of $I_{\Kstar\pi}$.

Due to the large number of fit parameters, \ie~resonance couplings and signal and background yields, and their nonlinear contribution to both the likelihood function and the calculation of the branching fractions and \ACP values, linear uncertainty estimation is not reliable.
We evaluate the statistical uncertainty by resampling the \signalBp and \signalBz data with replacement 300 times each, using a Poisson fluctuated total yield (\ie~bootstrapping~\cite{Bootstrap}). We fit a Gaussian distribution to each resulting parameter distribution and assign the resulting standard deviation as uncertainty.

We propagate the uncertainties on the simulation corrections for PID, \piz, and \KS reconstruction to our results and assign them as systematic uncertainties. While these are also efficiency corrections, they differ depending on the final-state particle four-momenta. Hence they change the distributions in the Dalitz plane leading to potential uncertainties in \ACP as well as the resulting value of $I_{\Kstar\pi}$.

To account for the statistical uncertainties of the corrections, we produce 100 sets of alternative corrections by fluctuating the PID, \piz and \KS weights (see Sec.~\ref{sec:EfficiencyCorrections}) independently within their statistical uncertainties.  
Each set of weights is applied to simulated data to model the component distributions used in the fit, and the resulting alternative model is used to fit the real data.
The resulting distributions of branching fraction, \ACP and $I_{\Kstar\pi}$ values are fitted to a Gaussian.  When the mean of the Gaussian differs by less than its standard deviation from the nominal fit result, we assign the width of the Gaussian as the systematic uncertainty;  otherwise, we assign the difference in mean as the uncertainty. 
To account for the systematic uncertainties on the nominal weights, we shift the weights up and down by their uncertainty, create new fit components from simulated data, produce corresponding fit models and fit these to the real data. 
For each up/down pair of shifted weights, the larger difference with respect to the nominal fit is taken as the systematic uncertainty.
Finally, we combine the results from the statistical and systematic uncertainties of the weights quadratically to form the final systematic uncertainty on the efficiency corrections. By calculating $I_{\Kstar\pi}$ directly from the fit results using the varied acceptance weights, we account for all correlations of input values and 
assess their impact on the uncertainty on $I_{\Kstar\pi}$.
The same holds for the following determinations of systematic uncertainties on $I_{\Kstar\pi}$.

Before performing the full fit simultaneously on both flavor states, we separate the two data samples using the charge of the pion. 
This flavor assignment can be wrong if, for example, the kaon in the \signalBz decay is identified as the pion of the decay.
To estimate the uncertainty related to this effect we perform the fit to the full simulated signal sample of each decay channel once using the flavor assignment from the reconstructed pion charge and once using the true pion charge from the simulation. We take the differences between the physics parameters resulting from these two fits as a systematic uncertainty.

We estimate the internal bias of the fitting procedure described above by performing so-called \textit{ensemble tests}. 
We generate 100 datasets of the same size as the real data for each channel. 
The datasets are generated from the individual signal and background PDFs where we fluctuate the number of events according to Poisson statistics around the expected number of events determined from one fit to simulated data. 
We extract the physics parameters of interest including $I_{\Kstar\pi}$ using the fit described above for each dataset and determine differences to the generated values normalized by the obtained statistical uncertainty. We assign the obtained differences as systematic uncertainties.
We repeat the procedure described for the acceptance correction and apply the uncertainties analogously.

We assign an uncertainty related to the finite size of the simulated sample used to model the \qqbar and \BBbar components in the Dalitz plane. 
We create 50 PDFs where we randomly resample each bin of the original histograms within their Poisson uncertainties. 
We perform the fit on each of the fluctuated PDFs and assign the widths of the resulting distributions of the physics parameters as systematic uncertainties.

The \BBbar PDF in the Dalitz plane is extracted from simulation.
We check for potential mismodeling in a \deltae sideband with the selection $-0.25 <\deltae <-0.15\,\gev$. 
This sideband contains about $35\%$ \BBbar events. 
We remove the other components by using simulation to subtract the distributions of signal decays and decays via \D resonances, and using a reweighted distribution from an $M_{bc}$ sideband within the described \deltae region to subtract \qqbar events. 
We compare the resulting Dalitz plot distribution in real data with simulated data and construct a two-dimensional correction map with 10 bins in each dimension for the observed mismodeling.
We calculate the systematic uncertainty related to the mismodeling by comparing the results of the nominal fit with the results from a fit in which we rescale the \BBbar Dalitz plot PDF with the correction map.

To assess an uncertainty related to the resonance selection, we repeat the procedure with the LRT decision cutoff changed to $1.6 \sigma$ and $2.8 \sigma$. We do not use a symmetric window as lowering the decision threshold too much destabilizes the selection procedure due to statistical fluctuations. 
The chosen cutoff values are motivated from studies on simulated data, for which these values yielded sensible results. 
We fit the data using the respective selected resonance sets and calculate the difference to the nominal result.
We assign the maximal difference of the variations from the nominal result for each observable as the systematic uncertainty.

The resonance parameters (masses, width and $R$ parameters of barrier factors) in our amplitude model are fixed to the values listed in Table \ref{tab: amplitude model}. 
In order to evaluate the related uncertainties, we perform 100 tests. 
We randomly fluctuate these parameters within their measured uncertainties (see Table~\ref{tab: amplitude model}) and simulate samples from the fluctuated models.
We assume all independent parameters to be uncorrelated, and treat as fully correlated changes in single parameters that enter different resonances.
We fit the resulting samples using the fluctuated and the nominal models and calculate the difference between the respective results on the same sample.
We treat the resulting difference distributions as described above.
To estimate the systematic uncertainty from our choice of the lineshape parameterization of the $S$-wave $K\pi$ resonances, we exchange it for a LASS parametrization~\cite{LASS_lineshape} and take the difference in the fit results as systematic uncertainty.
We combine the two lineshape-related uncertainties in quadrature. 

\subsection{Discussion of uncertainties}
The statistical uncertainty on $I_{K^*\pi}$ is about three times larger than the total systematic uncertainty.
We achieve a reduction of approximately $30\%$ of the systematic uncertainty by taking into account correlations among the systematic uncertainties possible only by our combined analysis of both channels. The dominant systematic uncertainty arises from the choice of resonances used in the amplitude model. Without the $0.084$ contribution from the resonance selection the total systematic uncertainty would be $0.069$. Hence, the resonance choice accounts for about one third of the total uncertainty. Our model is directly extracted from data and is cross-checked with alternative models by varying the resonance selection procedure. Future larger datasets might be sensitive to more resonances, i.e., this uncertainty is dependent on the available dataset. Sub-dominant uncertainties arise from the parametrization of the lineshapes, background models, and fit biases.

\begin{table}
    \caption{Summary of uncertainties on $I_{K^*\pi}$.}
    \label{tab:IKstpi_unc}
    \centering
\begin{tabular}{lc}
\hline\hline
Source & $I_{K^*\pi}$ uncertainty \\
\hline
$f^{+-/00}$ uncertainty           & 0.013 \\
Tracking efficiency               & 0.001 \\
Continuum-suppression efficiency  & 0.006 \\
\KS efficiency correction         & 0.004 \\
Kaon efficiency correction        & 0.005 \\
Pion efficiency correction        & 0.007 \\
\piz efficiency correction        & 0.002 \\
Flavor assignment                 & 0.007 \\
Ensemble test                     & 0.035 \\
\qqbar simulated sample size      & 0.004 \\
\BBbar mismodeling                & 0.035 \\
\BBbar simulated sample size      & 0.026 \\
Resonance selection               & 0.084 \\
Lineshape parameters              & 0.036 \\
\hline
Total Systematic & 0.108 \\
\hline
Statistical & 0.343 \\
\hline
Total & 0.360 \\
\hline\hline
\end{tabular}
\end{table}

\section{Results}
\label{sec:Results}

We use results from the nominal fit to determine branching fractions for the specified resonant contributions. We account for the \KS channel using a $50\%$ probability of a \Kz to be a \KS and for the branching fractions~\cite{ParticleDataGroup:2026aaa} of $\KS \to \pip\pim$ $(69.20 \pm 0.05)\%$ and $\piz \to \gamma \gamma$ $(98.823 \pm 0.034)\%$.
For the selected resonances, we use the branching fractions listed in Table~\ref{tab:resonance_branching_fractions}.

\begin{table}[ht]
\caption{Branching fractions of the measured resonances into the $K\pi$ and $\pi\pi$ final states~\cite{ParticleDataGroup:2026aaa}.}
\label{tab:resonance_branching_fractions}
\centering
\begin{tabular}{cc}
\hline
Decay                      & \BR                \\ 
\hline\hline
$(K\pi)^{*}_0 \to K\pi$    & $100\%$            \\
$K_0^*(1950) \to K\pi$     & $100\%$            \\
$K^*(892) \to K\pi$        & $100\%$            \\
$K_2^*(1430) \to K\pi$     & $(49.9 \pm 1.2)\%$ \\
$K_2^*(1980) \to K\pi$     & unknown            \\
$K_3^*(1780) \to K\pi$     & $(18.8 \pm 1.0)\%$ \\
$\rho(770) \to \pi \pi$    & $100\%$ \\
$\rho(1450) \to \pi \pi$   & unknown            \\
$\rho_3(1690) \to \pi \pi$ & $(23.6 \pm 1.3)\%$ \\
\hline\hline
\end{tabular}
\end{table}

Finally, we correct for the branching fraction into the observed charge combination using Clebsch-Gordan isospin coefficients. 
Where the branching fraction of the intermediate state into the measured final state is unknown, we quote the product branching fraction for the \B decay into the measured final state.
For $K_0^*(1950)$, the RPP only quotes one specific measurement, $K_0^*(1950) \to K^{-}\pip$~\cite{ParticleDataGroup:2026aaa}. 
The result is in line with the expectation from Clebsch-Gordan coefficients so we use them as no result for $K_0^*(1950) \to K^{0}\piz$ is available.
Hence, the sum of the quoted individual branching fractions exceeds the result on the inclusive decay.
We list the fit results using the selected resonance set for both channels in Table~\ref{tab:All_res}. 

\setlength{\tabcolsep}{0.3pt}
\begin{table}[ht]
\caption{Results of branching fractions and direct \CP violation parameters of the {\decay{\Bp}{\Kz\pip\piz}\xspace} and \signalBz decays via the indicated resonance state as well as the inclusive branching fractions and direct \CP violation parameters. We account for the respective branching fractions of the intermediate decays into the $K\pi$ and $\pi\pi$ final states (see Table~\ref{tab:resonance_branching_fractions}). The first uncertainty represents the statistical component, while the second corresponds to the systematic component.}
    \label{tab:All_res}
    \centering
\begin{tabular}{c S S}
\hline\hline
Decay
& \multicolumn{1}{r}{\centering $\mathcal{B}\,[10^{-6}]$\phantom{haha}}
& \multicolumn{1}{r}{\centering $\mathcal{A}_{CP}$}\phantom{hahaha}\\
\hline
{\decay{\Bp}{\Kz\pip\piz}\xspace} & 64.6 \pm 3.3 \pm 4.8 & -0.03 \pm 0.04 \pm 0.02 \\
\hline
$(K\pi)^{*+}_0$                & 22.4 \pm 4.7 \pm 2.1 & 0.50  \pm 0.20 \pm 0.05 \\
$(K\pi)^{*0}_0$                & 36.7 \pm 7.0 \pm 11.2 & 0.08 \pm 0.17 \pm 0.22 \\
$K_0^*(1950)^0$                & 5.1  \pm 3.3 \pm 5.4 & 0.39  \pm 0.40 \pm 0.40 \\
$K^*(892)^+$                 & 10.0 \pm 1.4 \pm 1.1 & -0.11 \pm 0.14 \pm 0.08 \\
$K^*(892)^0$                 & 9.6  \pm 3.0 \pm 1.1 & 0.24  \pm 0.25 \pm 0.06 \\
$K_2^*(1430)^0$                & 18.8 \pm 4.9 \pm 8.1 & -0.23 \pm 0.27 \pm 0.45 \\
$\rho(770)$                  & 13.7 \pm 1.7 \pm 1.8 & 0.13  \pm 0.13 \pm 0.12 \\
$\rho(1450)[\to \pip \piz]$    & 3.1  \pm 1.9 \pm 3.3 & 0.64  \pm 0.51 \pm 0.66 \\
non-resonant                   & 7.5  \pm 1.7 \pm 1.5 & -0.18 \pm 0.18 \pm 0.43 \\
\hline
\signalBz                     & 51.8 \pm 1.8 \pm 2.4 & 0.04 \pm 0.03 \pm 0.01 \\
\hline
$(K\pi)^{*+}_0$               & 24.4 \pm 7.0 \pm 2.1 & -0.03 \pm 0.20 \pm 0.08 \\
$(K\pi)^{*0}_0$               & 19.8 \pm 1.9 \pm 1.5 & 0.08  \pm 0.11 \pm 0.04 \\
$K_0^*(1950)^+$               & 1.6  \pm 1.7 \pm 2.3 & -0.46 \pm 0.47 \pm 0.37 \\
$K^*(892)^+$                & 11.7 \pm 1.4 \pm 0.7 & -0.11 \pm 0.11 \pm 0.03 \\
$K^*(892)^0$                & 4.7  \pm 0.6 \pm 0.2 & -0.32 \pm 0.10 \pm 0.03 \\
$K_2^*(1430)^+$               & 7.5  \pm 2.6 \pm 2.3 & 0.07  \pm 0.43 \pm 0.20 \\
$K_2^*(1980)^+[\to \Kp \piz]$ & 1.7  \pm 1.8 \pm 1.8 & -0.30 \pm 0.51 \pm 0.40 \\
$K_2^*(1980)^0[\to \Kp \pim]$ & 1.5  \pm 0.6 \pm 0.3 & -0.02 \pm 0.40 \pm 0.18 \\
$K_3^*(1780)^+$               & 10.1 \pm 5.5 \pm 2.3 & -0.96 \pm 0.44 \pm 0.10 \\
$\rho(770)$                 & 16.3 \pm 1.3 \pm 0.8 & 0.09  \pm 0.09 \pm 0.02 \\
$\rho(1450)[\to \pip \piz]$   & 5.0  \pm 2.4 \pm 0.7 & -0.92 \pm 0.46 \pm 0.04 \\
$\rho_3(1690)$                & 1.4  \pm 1.6 \pm 0.3 & 0.03  \pm 0.47 \pm 0.20 \\
non-resonant                  & 2.3  \pm 0.9 \pm 0.5 & 0.72  \pm 0.31 \pm 0.25 \\
\hline\hline
\end{tabular}
\end{table}

\begin{figure}[h!]
    \centering
        \includegraphics[width=0.48\textwidth]{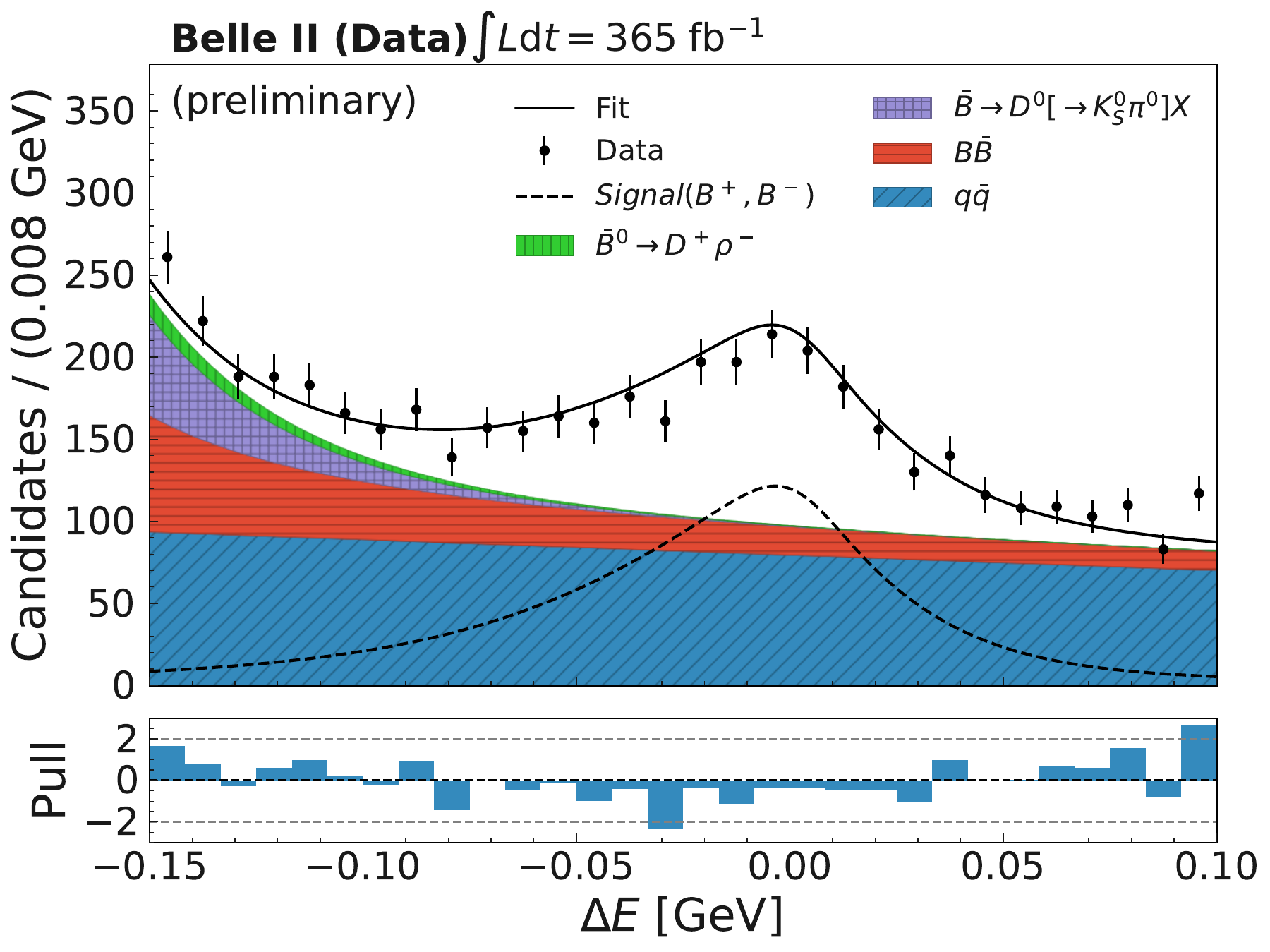}
        \includegraphics[width=0.48\textwidth]{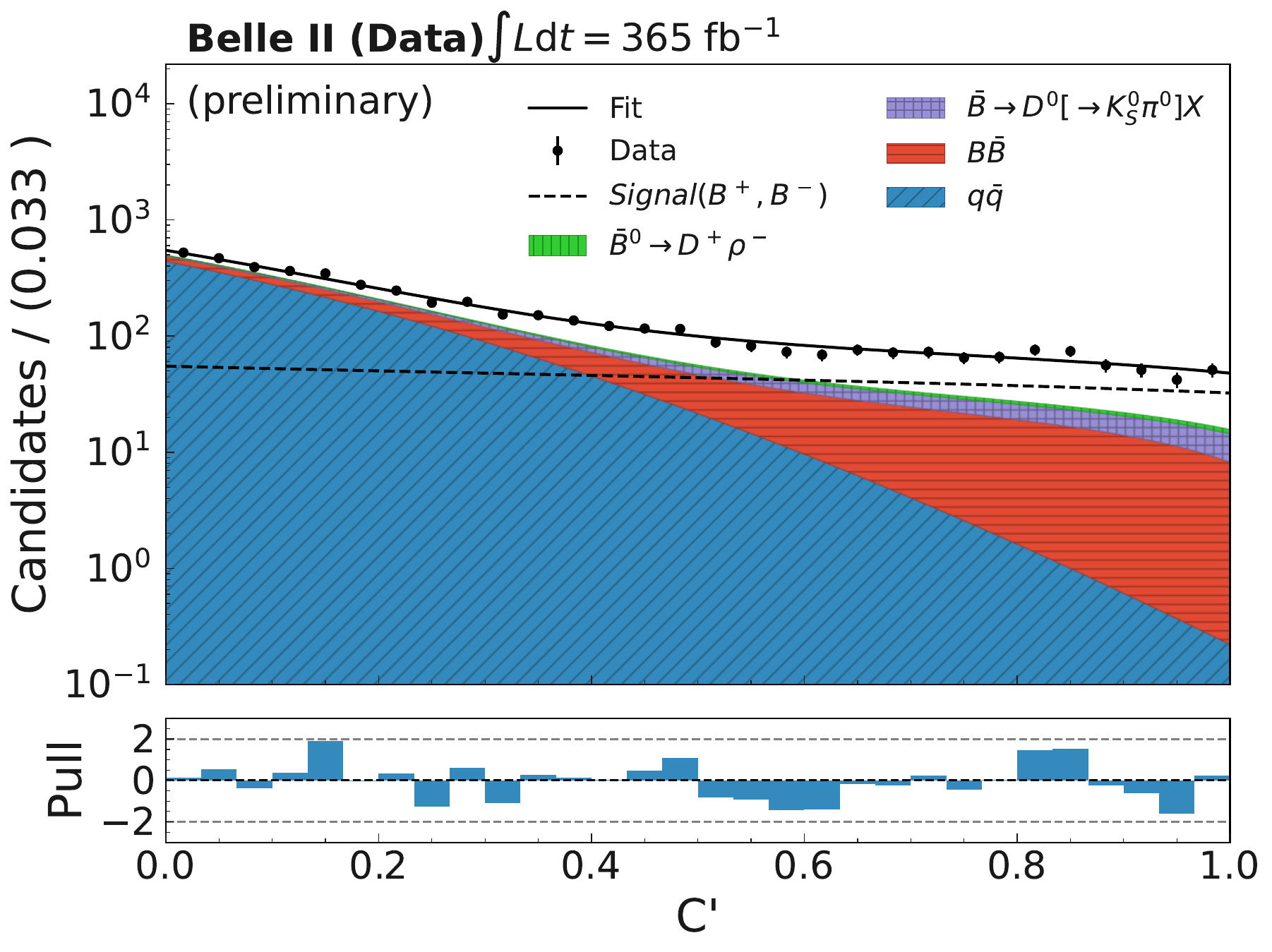}
        \includegraphics[width=0.48\textwidth]{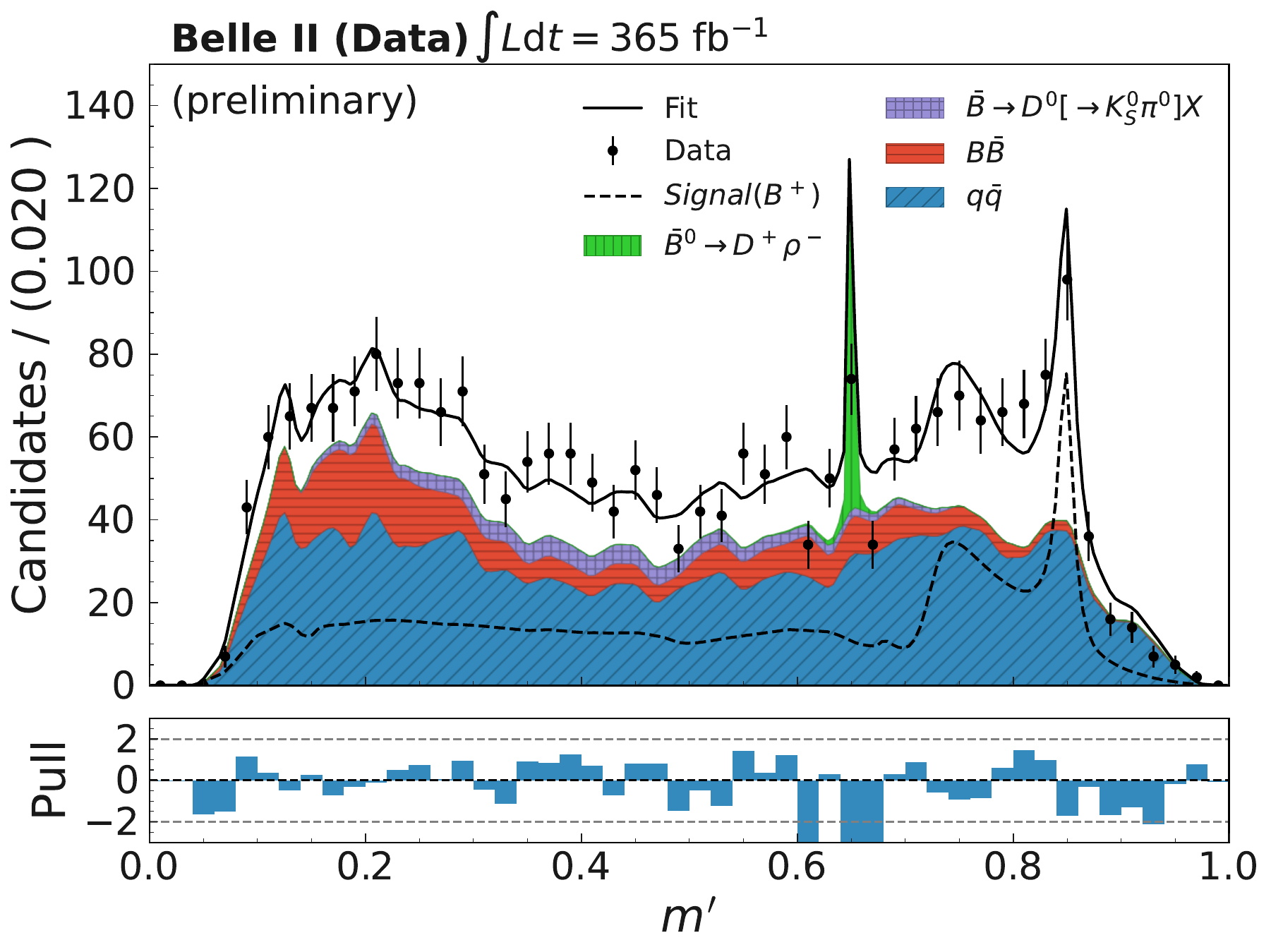}
        \includegraphics[width=0.48\textwidth]{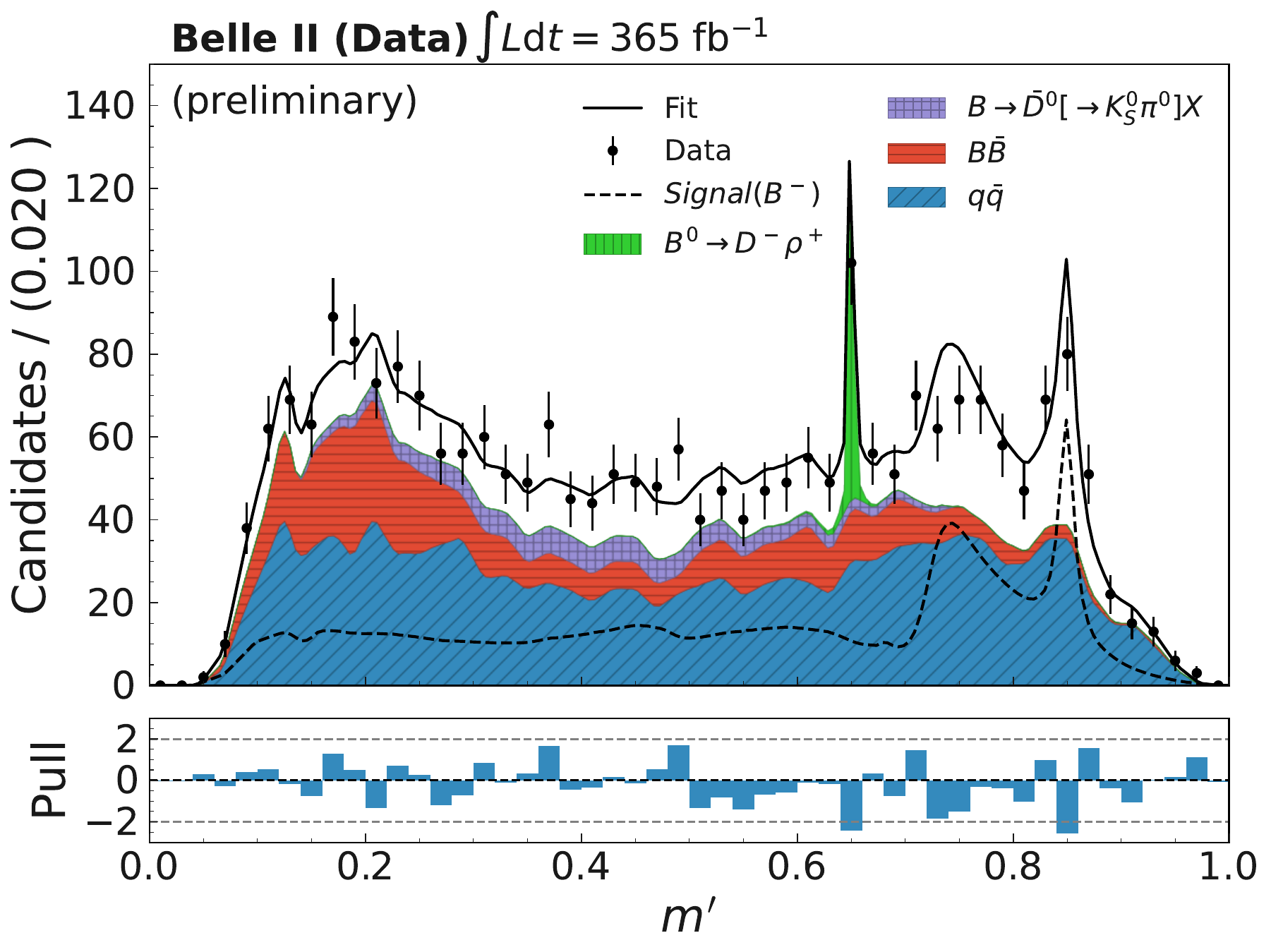}
        \includegraphics[width=0.48\textwidth]{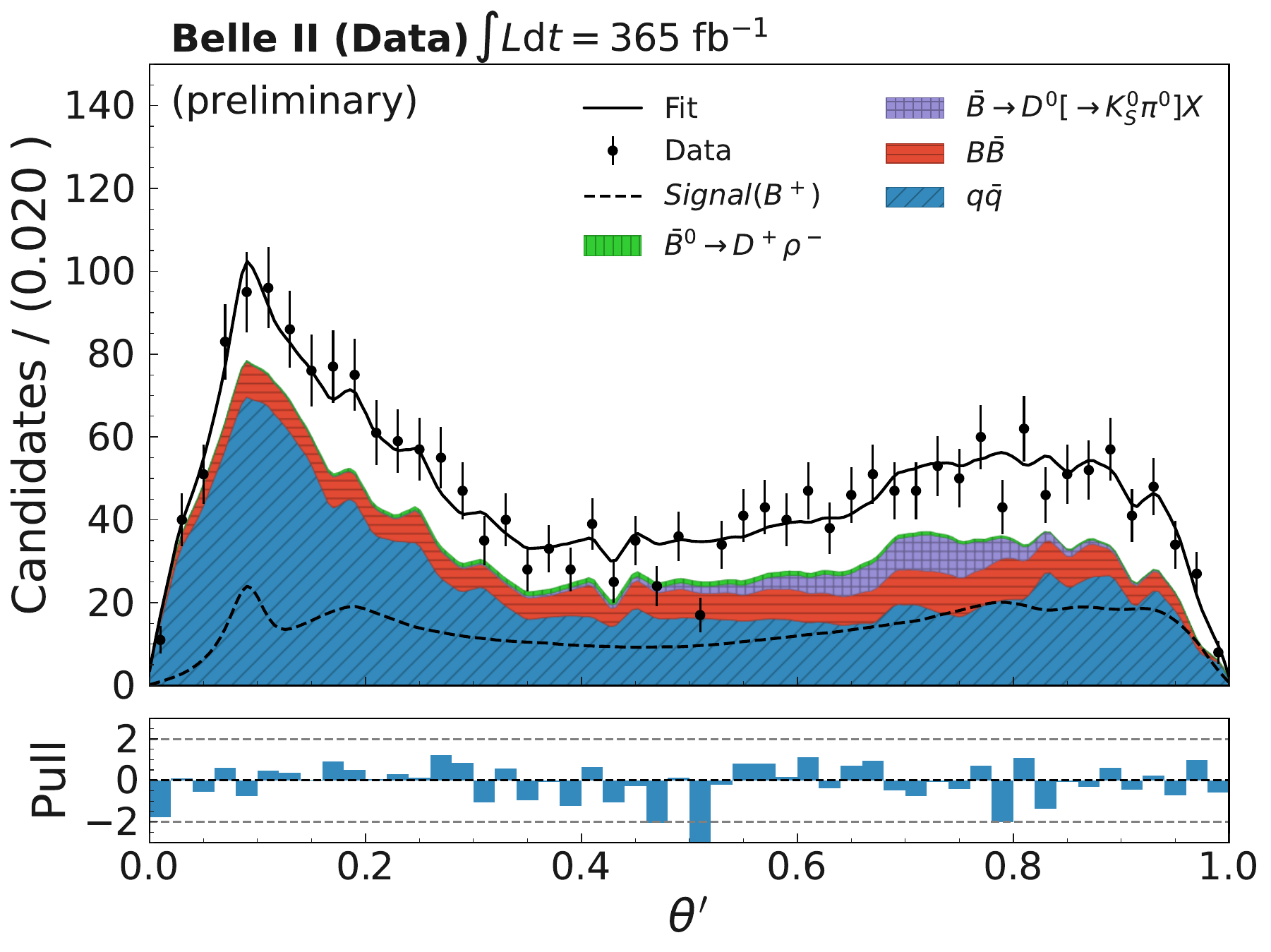}
        \includegraphics[width=0.48\textwidth]{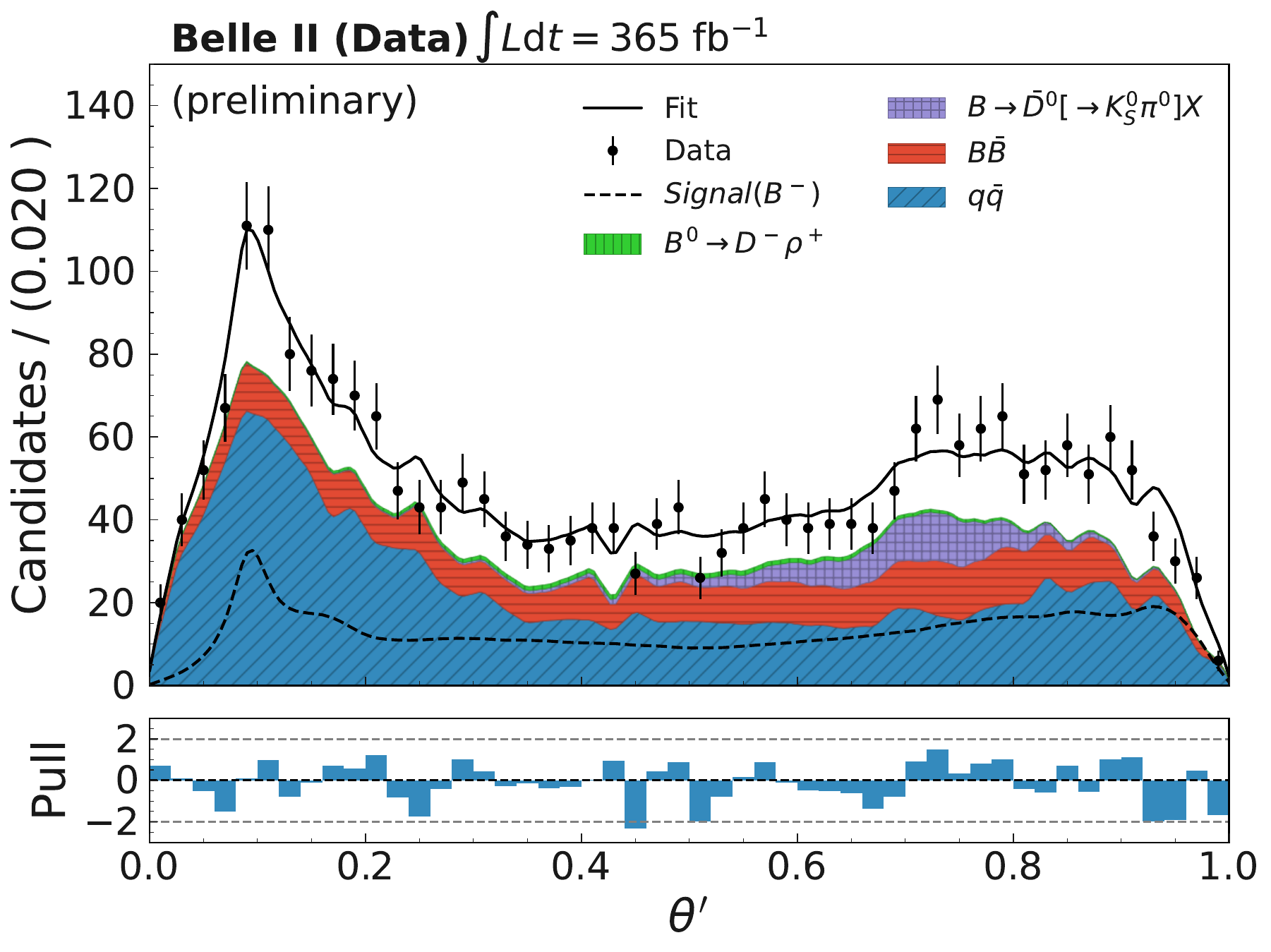}
    \caption{The \signalBp distributions in real data (data points) of \deltae (top left) and the transformed continuum suppression output \mucs (top right) are shown summed over both flavor states.  Individual flavor state distributions in \mprime (middle) and \thetaprime (bottom) are shown for \signalBp (left) and \antisignalBp (right). The fit projections are overlaid. The total model is shown as a black line, the signal component as a dashed black line, the continuum and \BBbar backgrounds as blue and red shaded areas, respectively. The backgrounds via \D resonances are shown as green and purple shaded areas for \decay{\Bzb}{\Dp[\KS\pip]\rho^-[\pim\piz]} and {\decay{\Bb}{\Dz[\KS\piz]X}\xspace} decays, respectively. The bottom panel in each plot shows the corresponding pulls, \ie\xspace the difference between the data points and the total model curve divided by the data uncertainty.}
    \label{fig:data_plot_Bp}
\end{figure}

\begin{figure}[h!]
    \centering
        \includegraphics[width=0.48\textwidth]{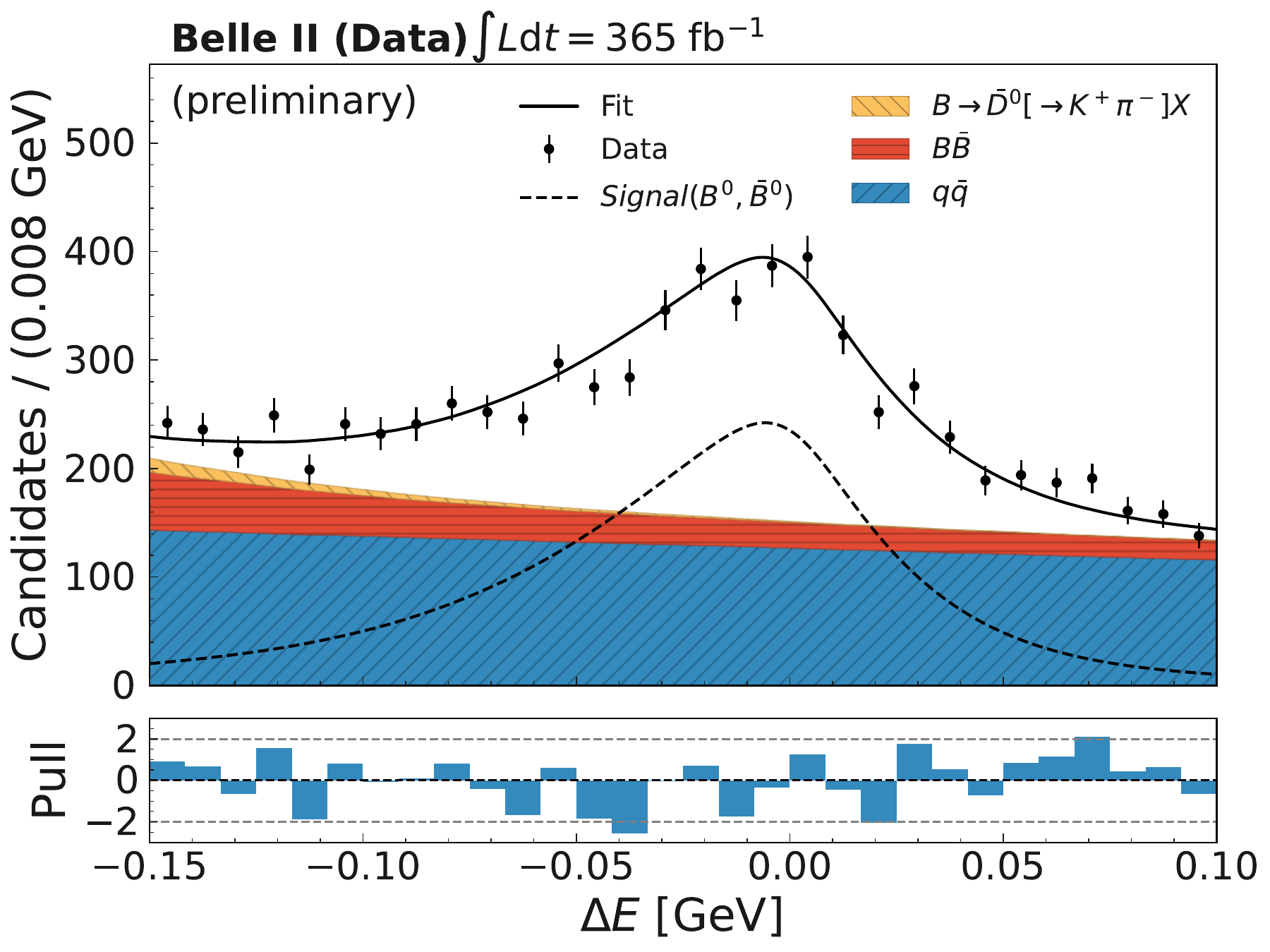}
        \includegraphics[width=0.48\textwidth]{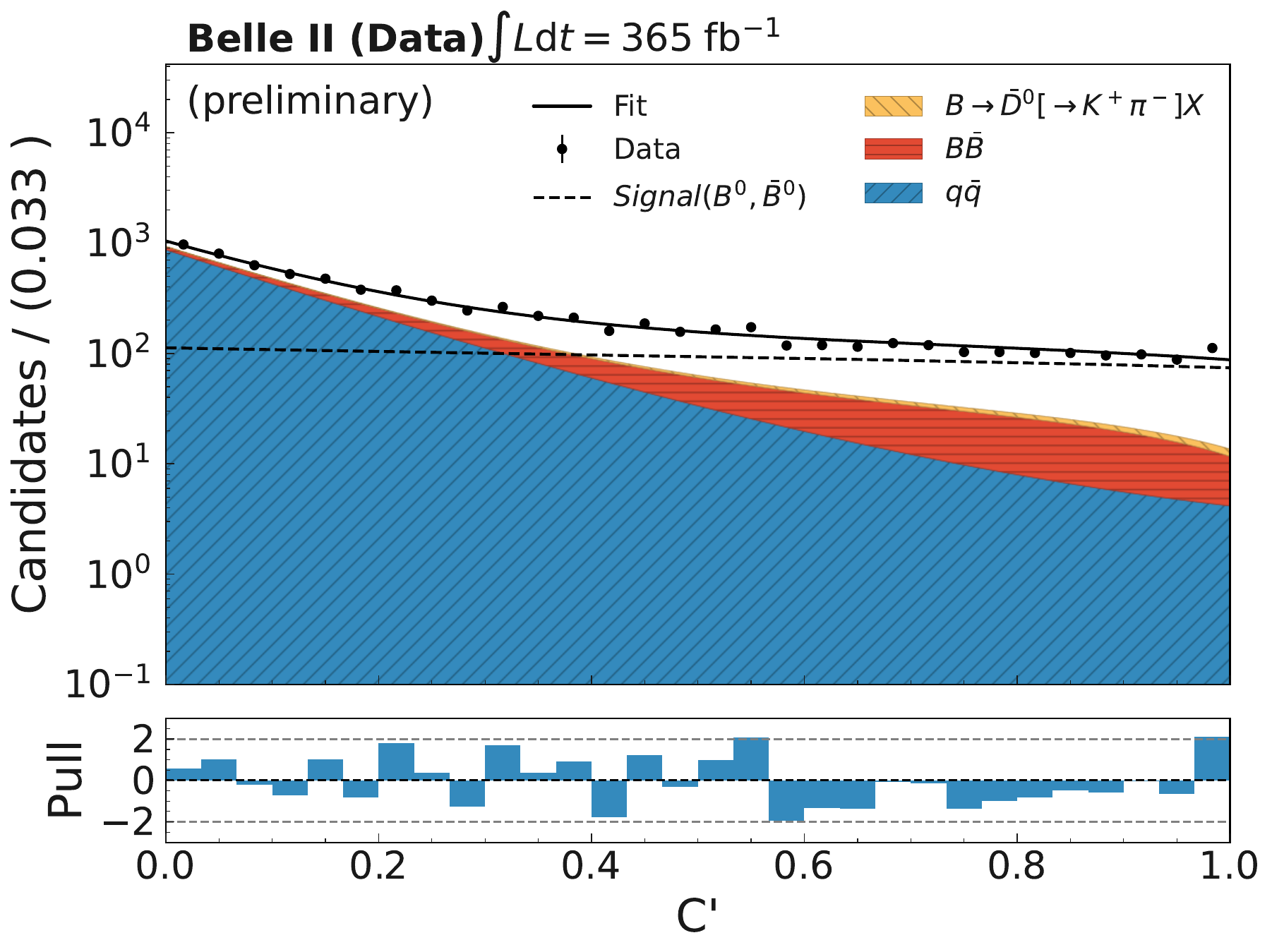}
        \includegraphics[width=0.48\textwidth]{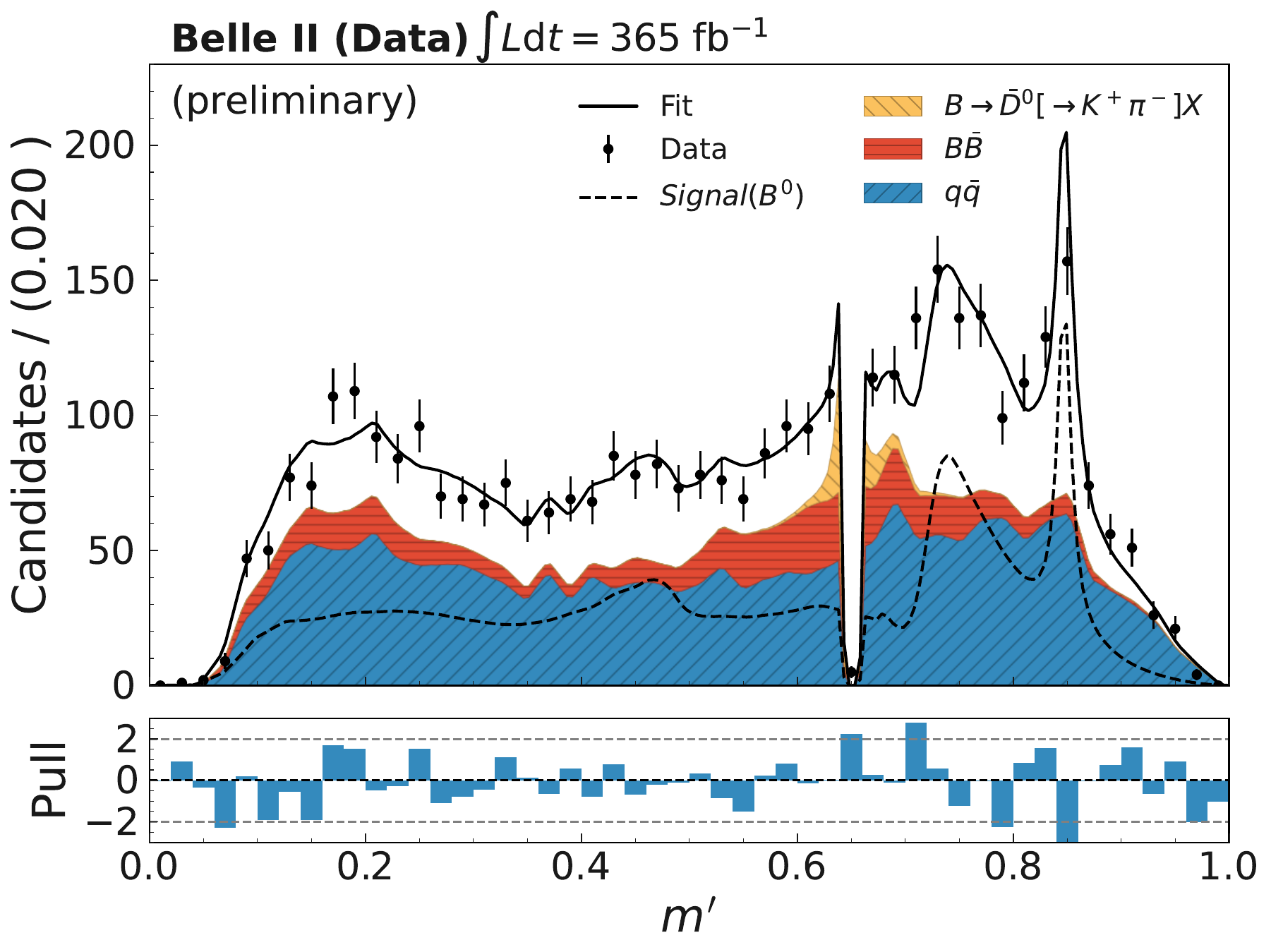}
        \includegraphics[width=0.48\textwidth]{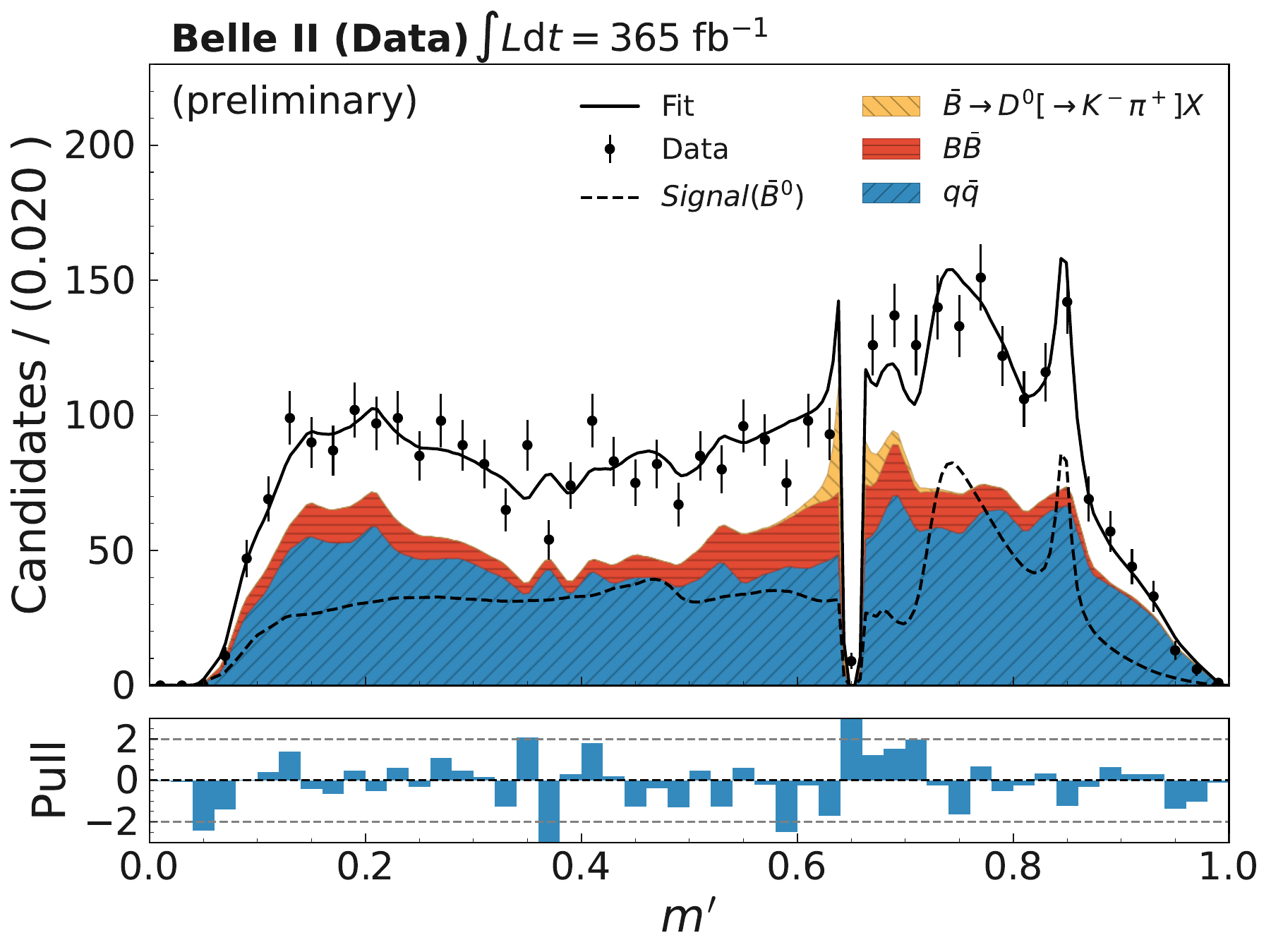}
        \includegraphics[width=0.48\textwidth]{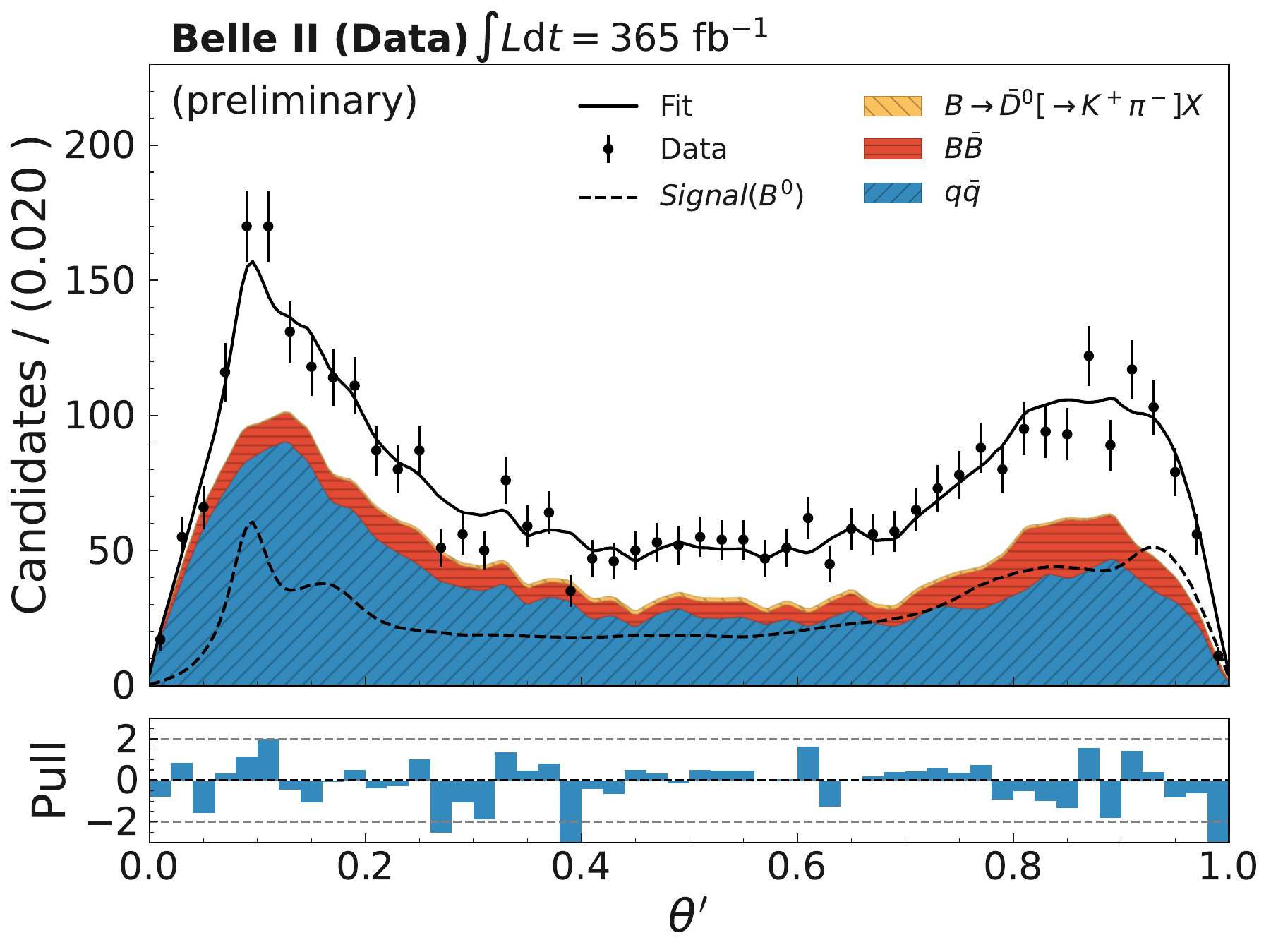}
        \includegraphics[width=0.48\textwidth]{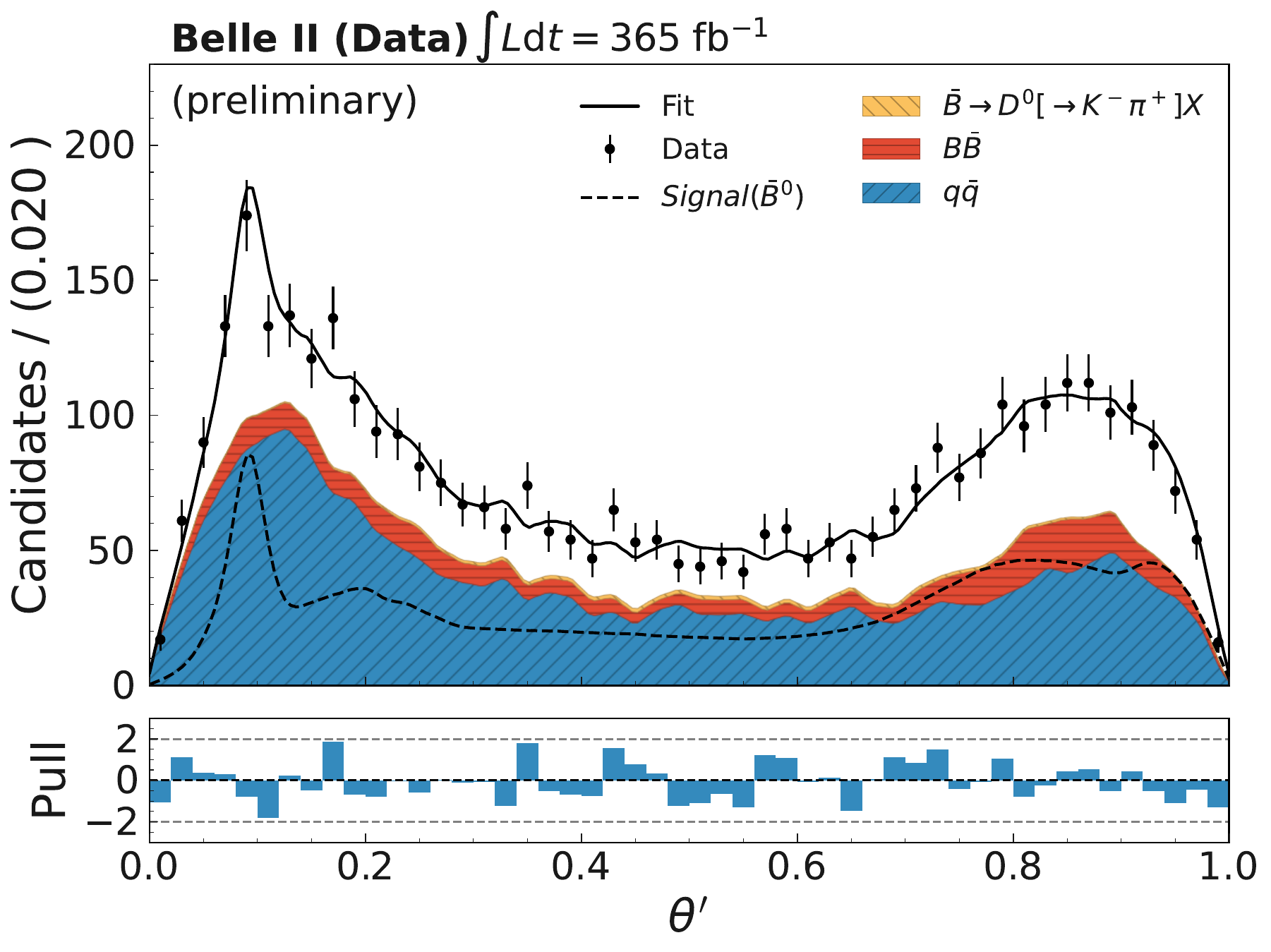}
    \caption{The \signalBz distributions in real data (data points) of \deltae (top left) and the transformed continuum suppression output \mucs (top right) shown summed over both flavor states.  The distributions of individual flavor states in \mprime (middle) and \thetaprime (bottom) are shown for \signalBz (left) and \antisignalBz (right). The fit projections are overlaid. The total model is shown as a black line, the signal component as a dashed black line, the continuum and \BBbar backgrounds as blue and red shaded areas, respectively. The {\decay{\B}{\Dzb[K^+\pim]X}\xspace} decays are shown as an orange shaded area. The bottom panel in each plot shows the corresponding pulls, \ie\xspace the difference between the data points and the total model curve divided by the data uncertainty.}
    \label{fig:data_plot_B0}
\end{figure}

We show the corresponding fit projections for \signalBp in Fig.~\ref{fig:data_plot_Bp} and for \signalBz in Fig.~\ref{fig:data_plot_B0}. In both decays we observe good agreement between data and our fit model in \deltae and \mucs and therefore a good description and differentiation of signal and background events. Furthermore, the fit model is able to describe the data projections in the square Dalitz plot variables \mprime and \thetaprime suggesting that the amplitude model provides an adequate description of the data. The complexity of the amplitude model is illustrated by the shape of the signal component. We show the fit projections in the invariant masses of the final-state particles in the Appendix in Figs.~\ref{fig:data_plot_masses_Bp} and \ref{fig:data_plot_masses_B0} for the \signalBp and \signalBz decays, respectively.

The RPP does not list an inclusive branching-fraction measurement of the \signalBp decay. Our result is more precise than the previous result from \babar for both the branching fraction and \ACP value~\cite{PhysRevD.96.072001}.
Our measurement of the inclusive \signalBz decay is more precise than the current RPP average for both the branching fraction and \ACP value~\cite{ParticleDataGroup:2026aaa}. 

Our estimate for the inclusive branching fraction for {\decay{\Bp}{\Kz\pip\piz}\xspace} is about $2.0$ times larger than the \babar result~\cite{PhysRevD.96.072001} corresponding to a deviation of $3.7 \sigma$ including statistical and systematic uncertainties.
Our estimate for the inclusive branching fraction for \signalBz is about $1.4$ times larger than the current world average~\cite{ParticleDataGroup:2026aaa} corresponding to a deviation of $3.2 \sigma$ including statistical and systematic uncertainties.
As the dominant source of uncertainty comes from the choice of resonance sets, we test the impact of using different sets by repeating the fit with the resonance sets used in the previous \babar analyses~\cite{PhysRevD.96.072001, PhysRevD.83.112010}.
For \signalBp, we measure a smaller central value, $52.0\!\times\!10^{-6}$, for the inclusive branching fraction. Assuming the same uncertainties, the new central value is compatible with the \babar result at $2.3 \sigma$.
For \signalBz, the test yields a similar central value, $50.8\!\times\!10^{-6}$, for the inclusive branching fraction, which shifts the difference to the current world average to $3.0 \sigma$, again assuming the same uncertainties.
The newly developed resonance selection method applied in our analysis provides an objective, standardized and transparent procedure and represents an improvement over previous approaches.

The inclusive \CP asymmetry in \signalBp is compatible with the \babar result. The value is not reported in the \signalBz \babar analysis; however, it is compatible with the value obtained in an older \babar analysis~\cite{BaBar_ACP_old}.

Our analysis yields the first measurement of branching fractions and \CP asymmetries for several decays.
In \signalBp, we find evidence for the non-resonant {\decay{\Bp}{\Kz\pip\piz}\xspace} decay at the $3.2 \sigma$ level and measure a \CP asymmetry which does not significantly differ from zero. In $\decay{\Bp}{K^*(892)^+ \piz}$ we find no signs of \CP violation, while \babar reported evidence~\cite{PhysRevD.96.072001}. Both measurements are compatible at a level of $2.2 \sigma$.
In \signalBz, we provide the first measurements of $\Bz \to K_2^*(1980)^0[\to \Kp \pim] \piz$, $\Bz \to K_3^*(1780)^+ \pim$ and $\Bz \to \rho_3(1690)^- \Kp$ with the respective significances of $2.2 \sigma$, $1.7 \sigma$ and $0.9 \sigma$ for their branching fractions. We find evidence for \CP violation in $\decay{\Bz}{K^*(892)^0 \piz}$ at a level of $3.1 \sigma$ which is consistent with a previous \babar determination~\cite{PhysRevD.83.112010}.
The precision of the remaining results is comparable to the current averages, and includes multiple world-leading results~\cite{ParticleDataGroup:2026aaa}.
Using the measured couplings and the modeling of the resonances, we show the resulting distribution of signal events in the Dalitz plane for the \signalBp and \signalBz decay in the Appendix in Fig.~\ref{fig:sig_dist}.

We combine our results on the $K^*(892)$ resonances to obtain 
\begin{equation}
   I_{\Kstar\pi} = 0.50 \pm 0.34 \pm 0.11.
\end{equation}
This is the first $I_{\Kstar\pi}$ determination where all four $\B \to K^*\pi$ channels are measured in the same analysis.
At $1.4 \sigma$ from zero, the result provides no evidence for physics beyond the Standard Model.
The total uncertainty is dominated by the statistical uncertainty. The measured asymmetries are the dominant sources of the uncertainty, with $\ACP_{K^{*+}\piz}$ providing the largest individual contribution.
The total uncertainties on the \BR~and \ACP input parameters to $I_{\Kstar\pi}$ include substantial contributions from systematic uncertainties. The ability to fully account for correlations between input parameter uncertainties and cancellation effects in the calculation of the $I_{\Kstar\pi}$ is a key advantage of measuring the full set of inputs in a single analysis, resulting in a systematic uncertainty reduction of approximately $30\%$ compared to treating the inputs individually.

\section{Conclusion}
\label{sec:Conclusion}
We present the world's first self-consistent determination of the $\Kstar\pi$ isospin sum-rule based on a single simultaneous Dalitz plot analysis of \signalBp and \signalBz decays taking into account correlations among both channels. 
We measure 
\begin{equation}
   I_{\Kstar\pi} = 0.50 \pm 0.34 \pm 0.11 ,
\end{equation}
which is consistent with the SM prediction of zero, providing no indication for contributions from physics beyond the SM in $B\to K^*\pi$ decays.
Additionally, we report the inclusive branching fractions and \CP asymmetries of the two decay channels. 
We employ a data-driven resonance-selection procedure based on regularization techniques and likelihood-ratio tests to identify the components that contribute significantly to the total decay rate.
We report the branching fraction and \CP asymmetry values of eight resonances and the non-resonant component in \signalBp decays.
In the \signalBz decays, we report the branching fraction and \CP asymmetry values of twelve resonances and the non-resonant component.
These results include evidence for the non-resonant \signalBp decay as well as the first measurements of $\Bz \to K_2^*(1980)^0[\to \Kp \pim] \piz$, $\Bz \to K_3^*(1780)^+ \pim$ and $\Bz \to \rho_3(1690)^- \Kp$ decays. Furthermore, we find evidence for \CP violation in the $\decay{\Bz}{K^*(892)^0 \piz}$ decay.

The precision of the individual results is currently limited by both statistical and systematic uncertainties. The latter are dominated by resonance selection.
This motivates better understanding of contributing resonances and improved resonance selection methods.
Accounting for correlations between systematic uncertainties across the four channels reduces the systematic uncertainty on $I_{\Kstar\pi}$ by approximately $30\%$. In either case, its systematic uncertainty is small compared to the statistical uncertainty.
The Standard Model predictions are consistent with our measurement within the current precision. It remains to be shown whether future measurements on larger datasets will reveal any significant deviations.


\section{Appendix}
\label{sec:Appendix}

\begin{figure}[h!]
    \centering
        \includegraphics[width=0.48\textwidth]{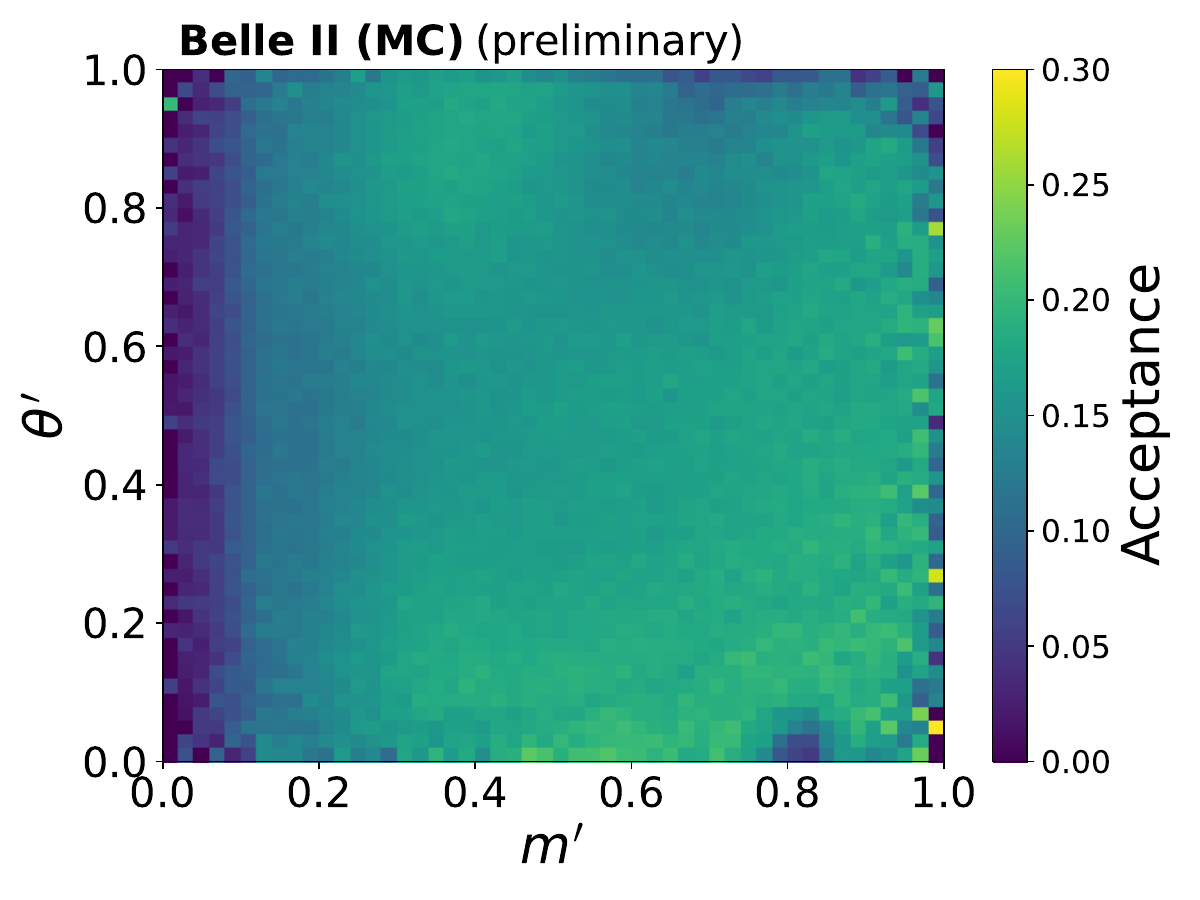}
        \includegraphics[width=0.48\textwidth]{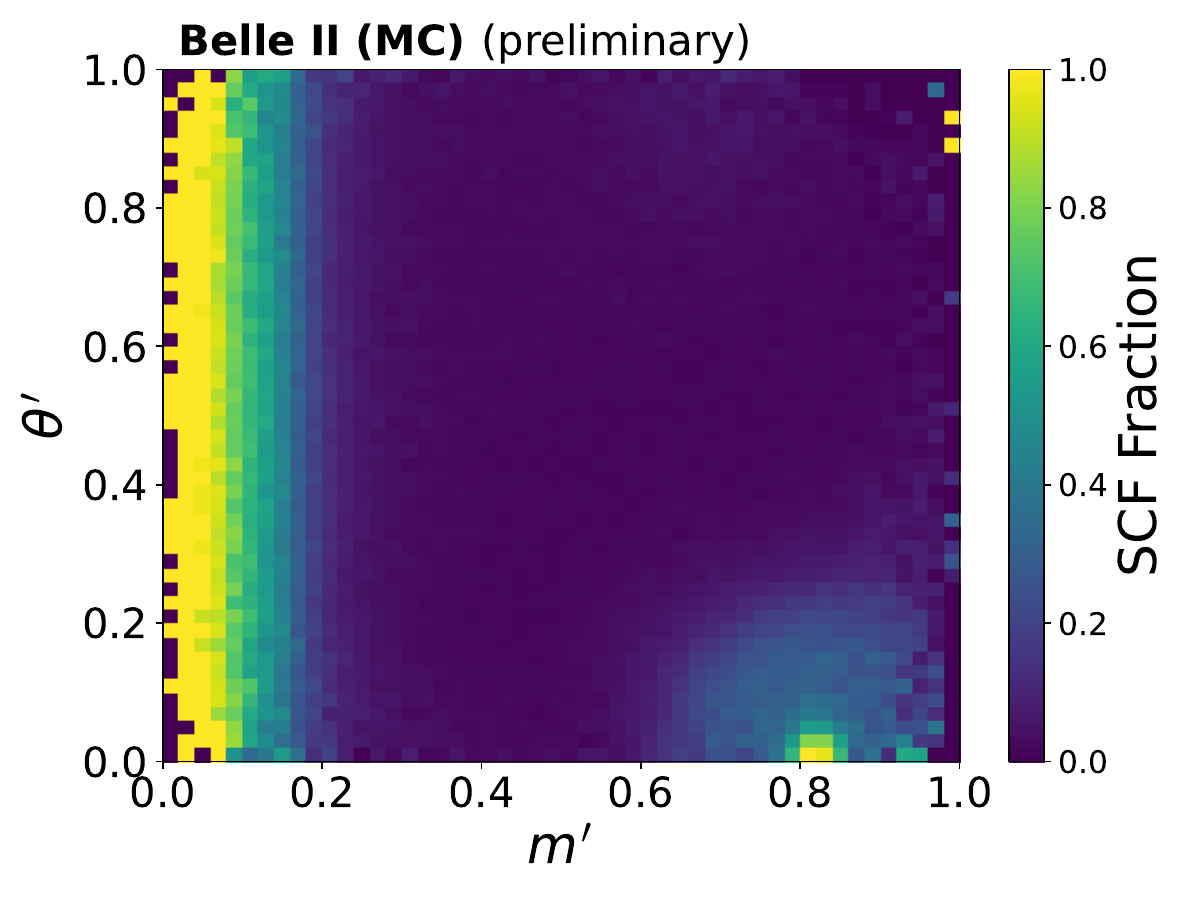}
        \includegraphics[width=0.48\textwidth]{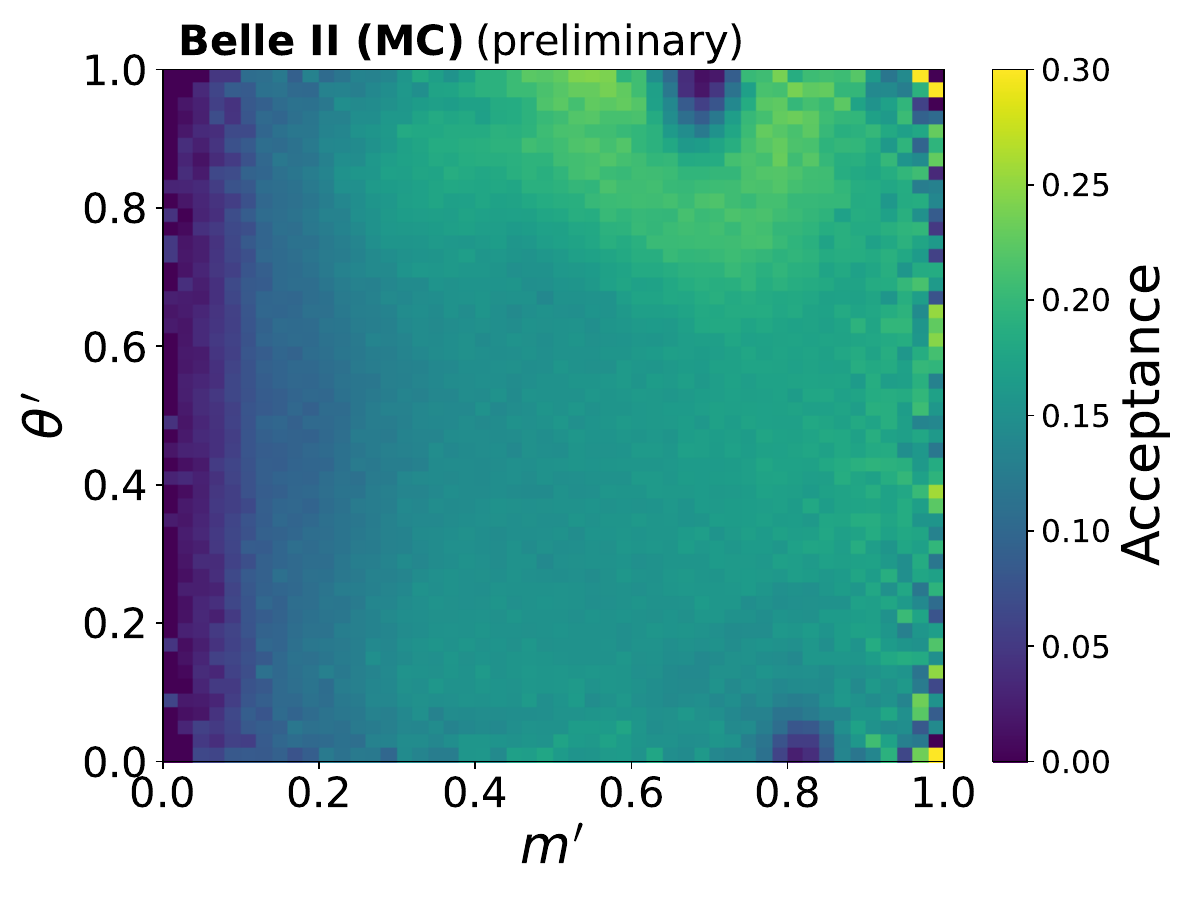}
        \includegraphics[width=0.48\textwidth]{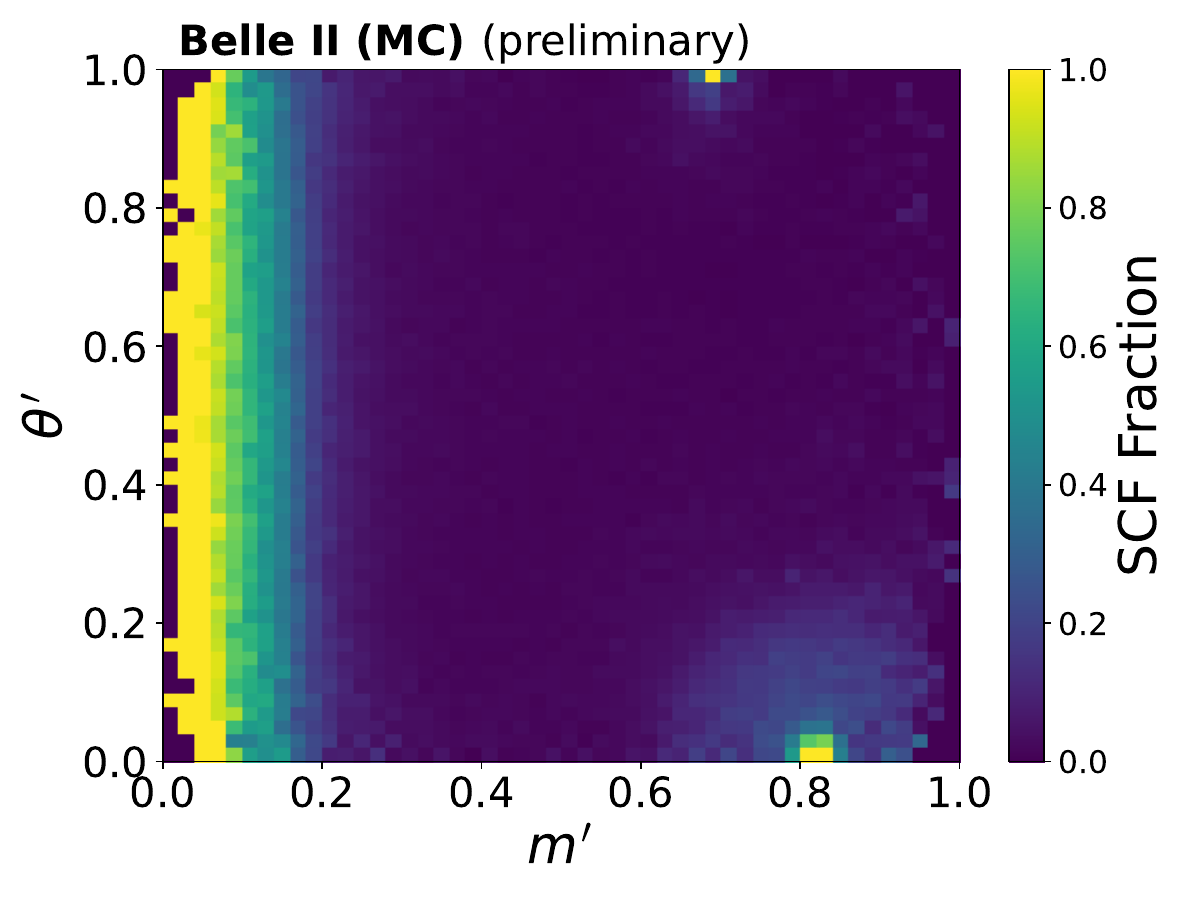}
    \caption{Acceptance (left) and SCF fraction (right) as determined from simulated data for \signalBp (top row) and \signalBz (bottom row).}
    \label{fig:acc_scf}
\end{figure}

\begin{figure}[h!]
    \centering
        \includegraphics[width=\textwidth]{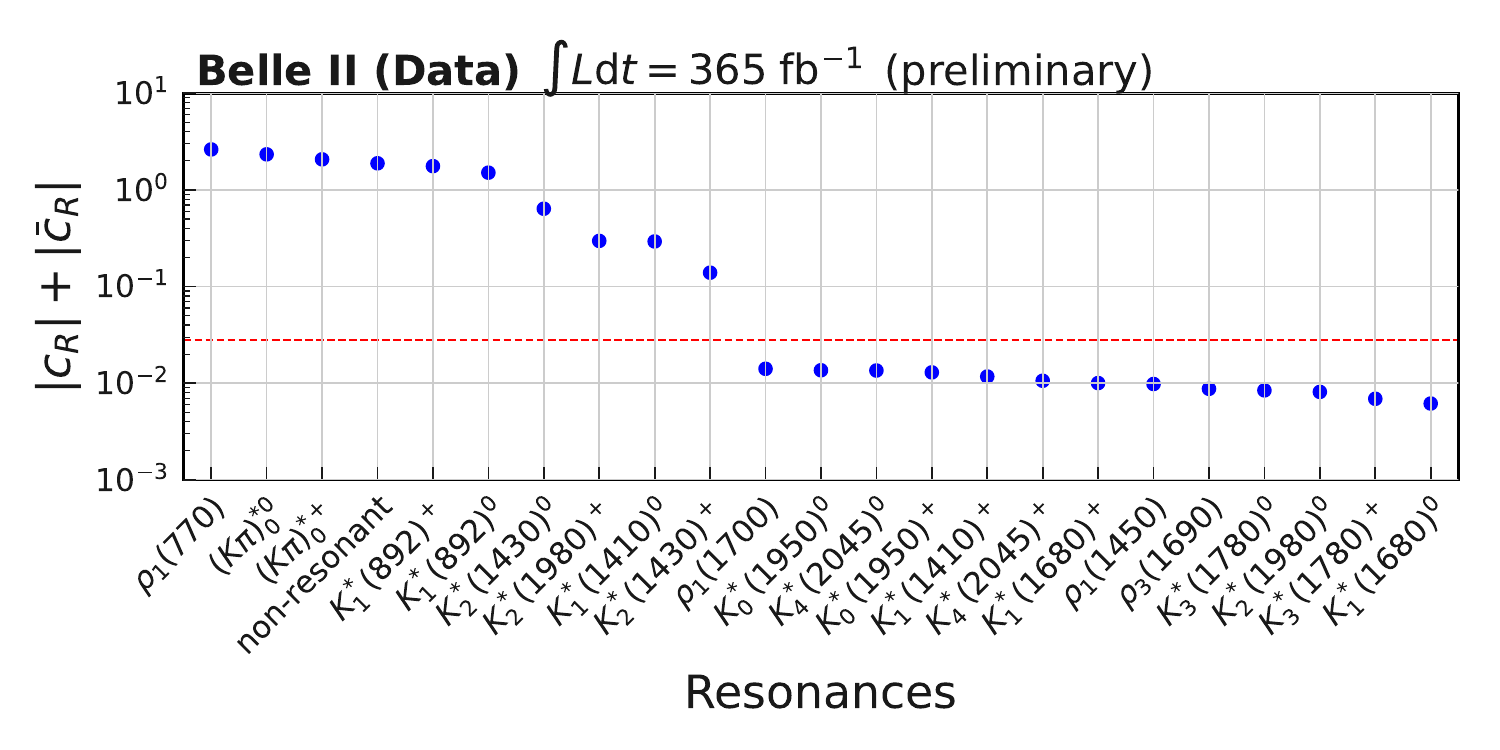}
        \includegraphics[width=\textwidth]{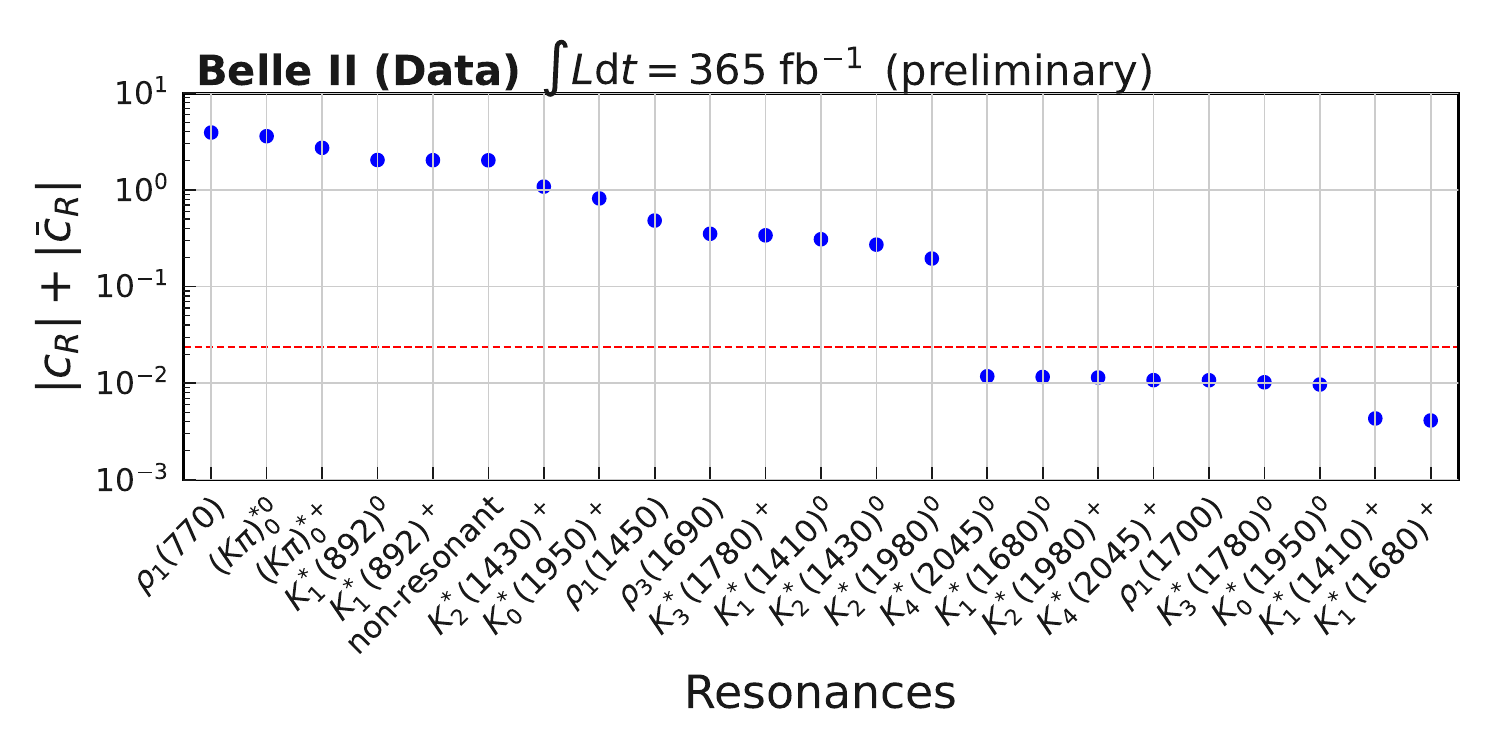}   
    \caption{Averaged resonance strengths over both flavor sides after the resonance selection fits ordered by decreasing strength for \signalBp (top) and \signalBz (bottom). The dotted red line indicates the threshold value for the resonance selection procedure.}
    \label{fig:res_sel}
\end{figure}

\begin{figure}[h!]
    \centering
        \includegraphics[width=0.48\textwidth]{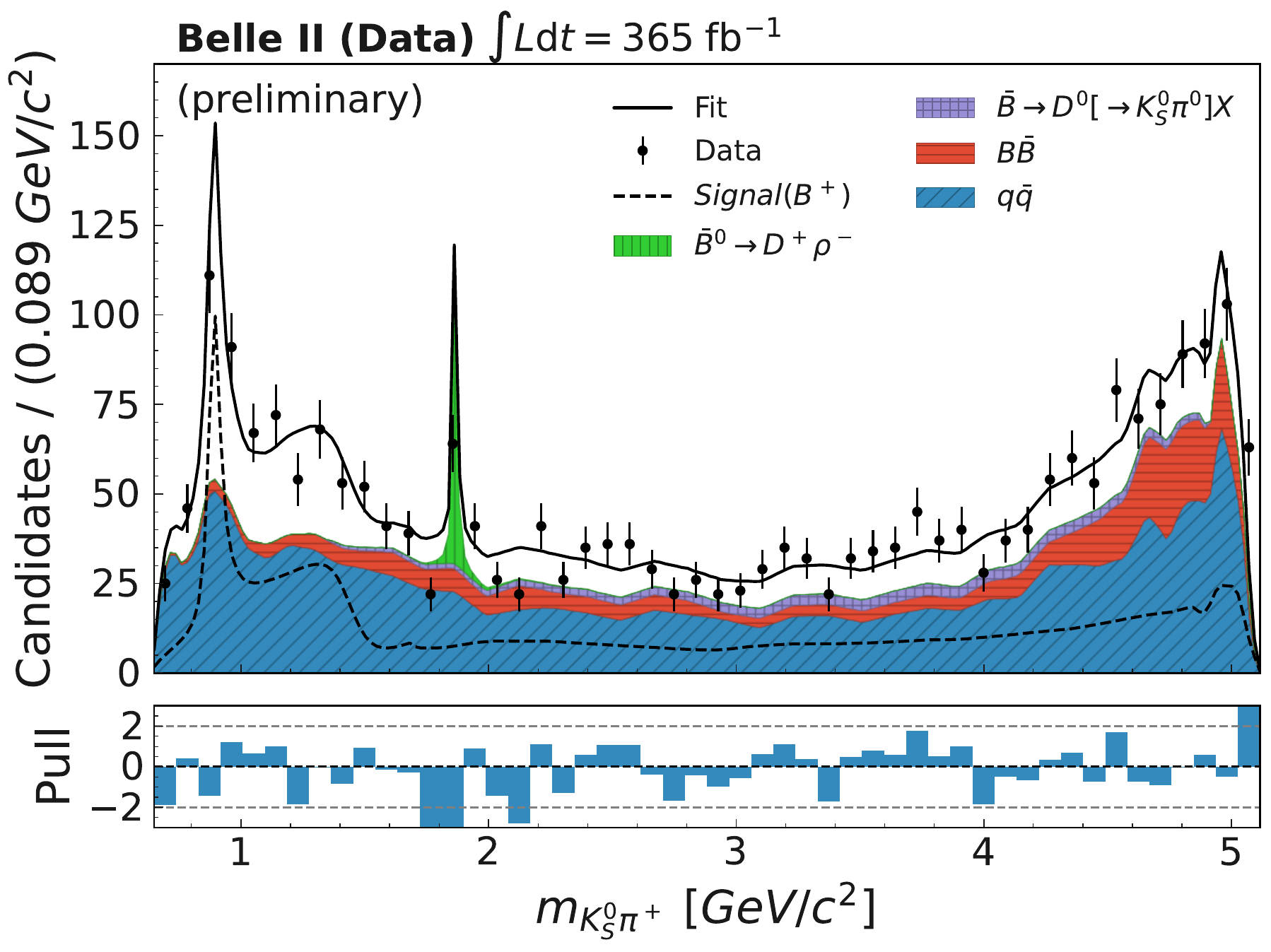}
        \includegraphics[width=0.48\textwidth]{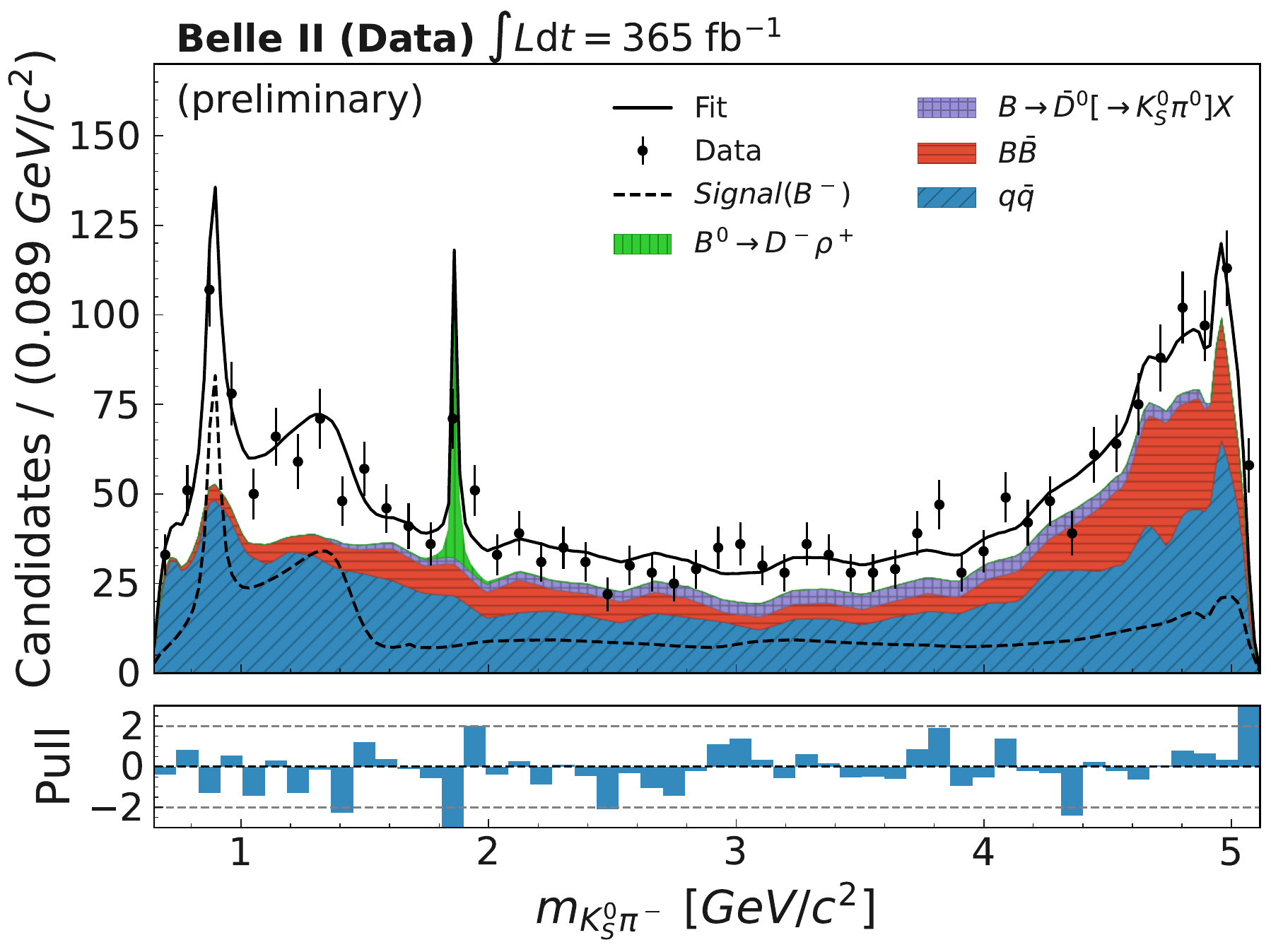}
        \includegraphics[width=0.48\textwidth]{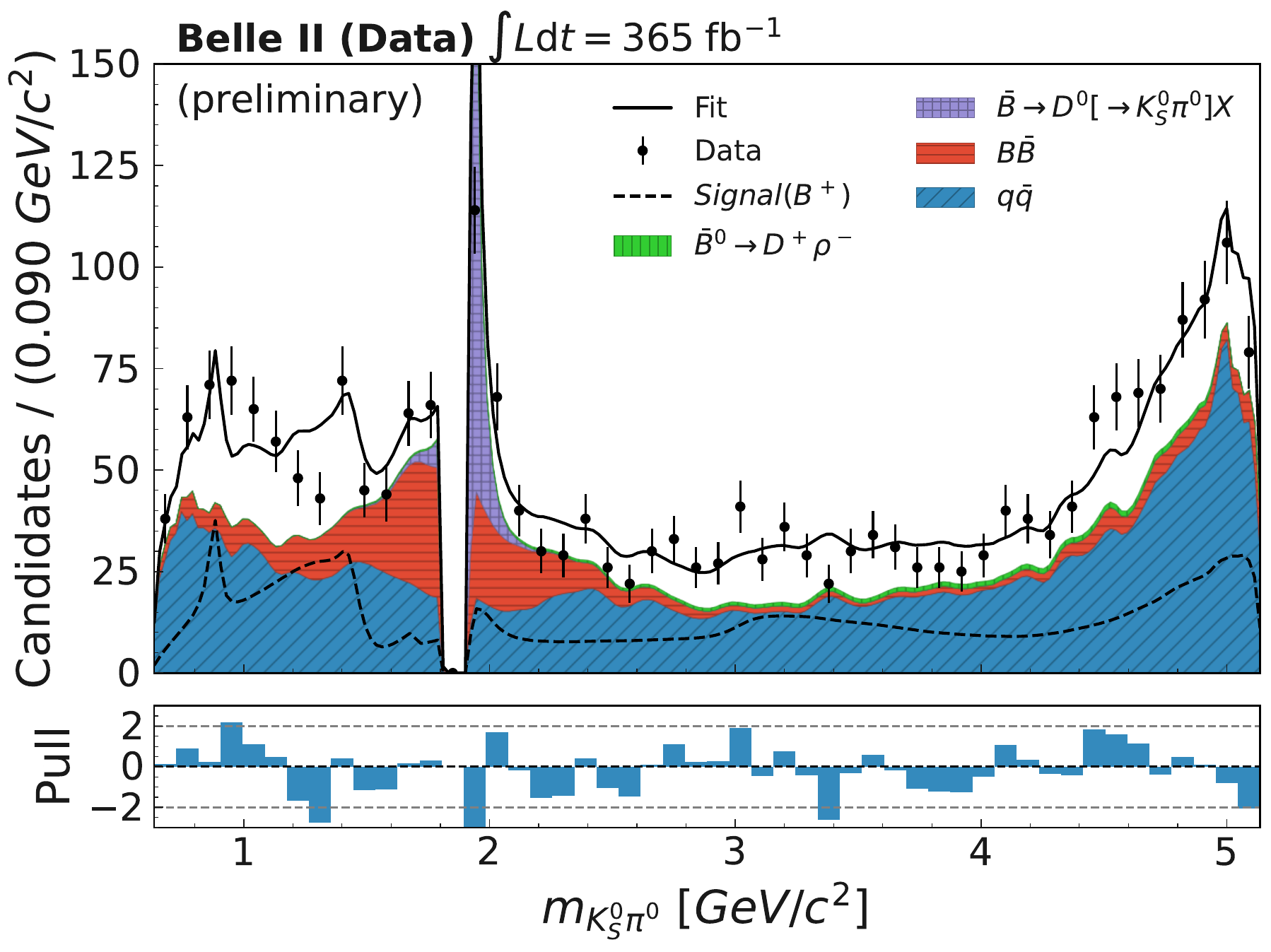}
        \includegraphics[width=0.48\textwidth]{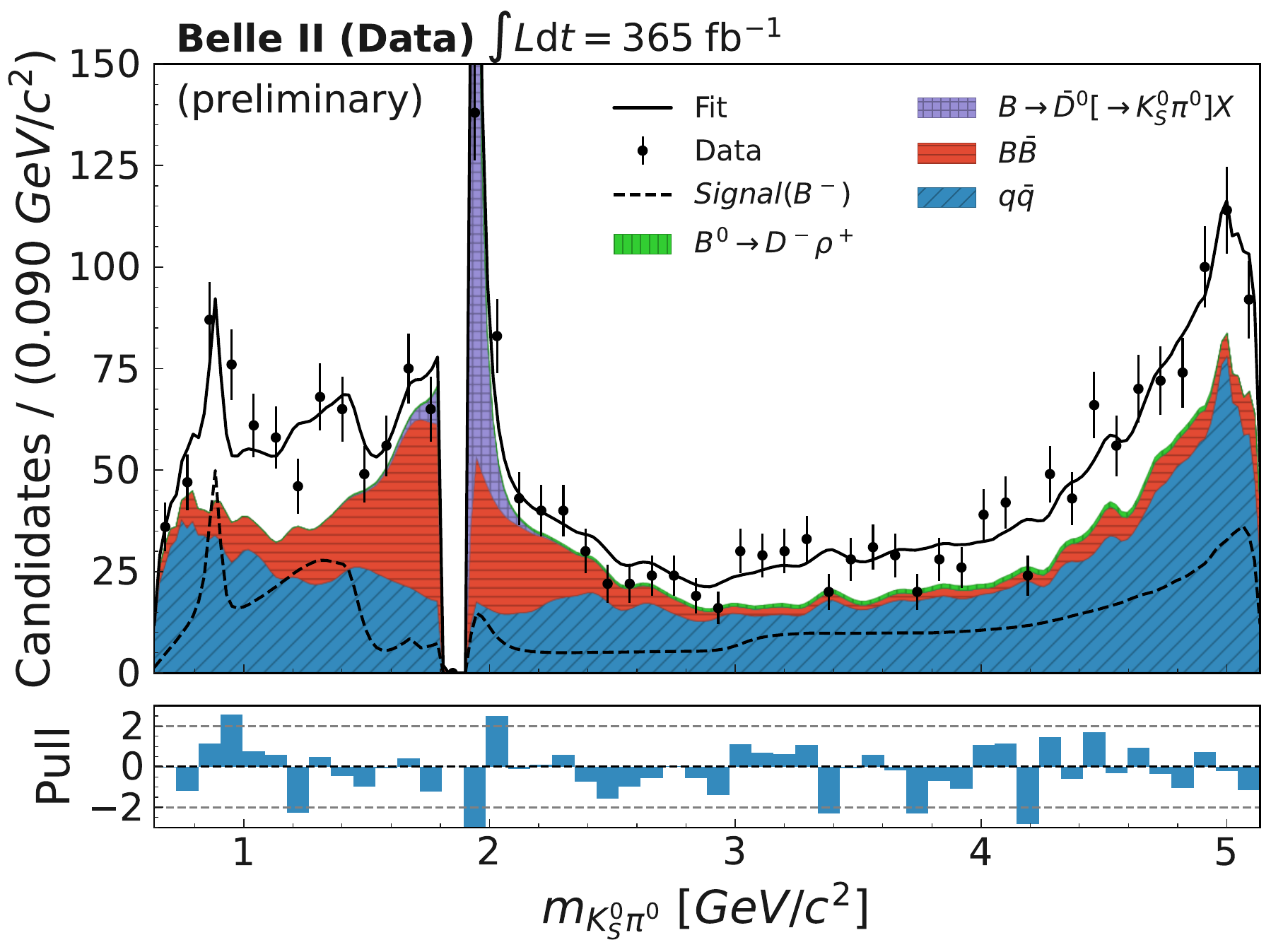}        \includegraphics[width=0.48\textwidth]{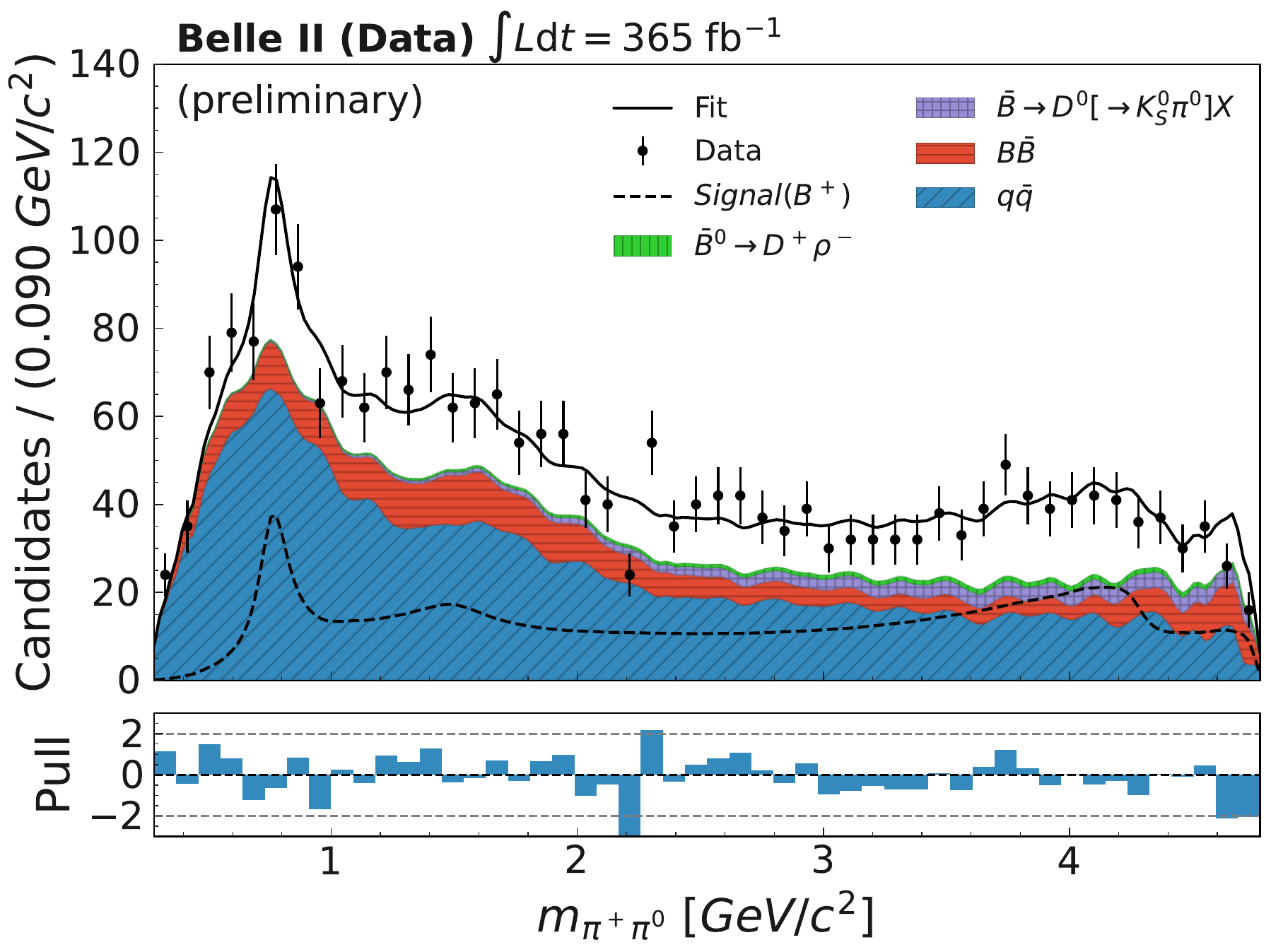}
        \includegraphics[width=0.48\textwidth]{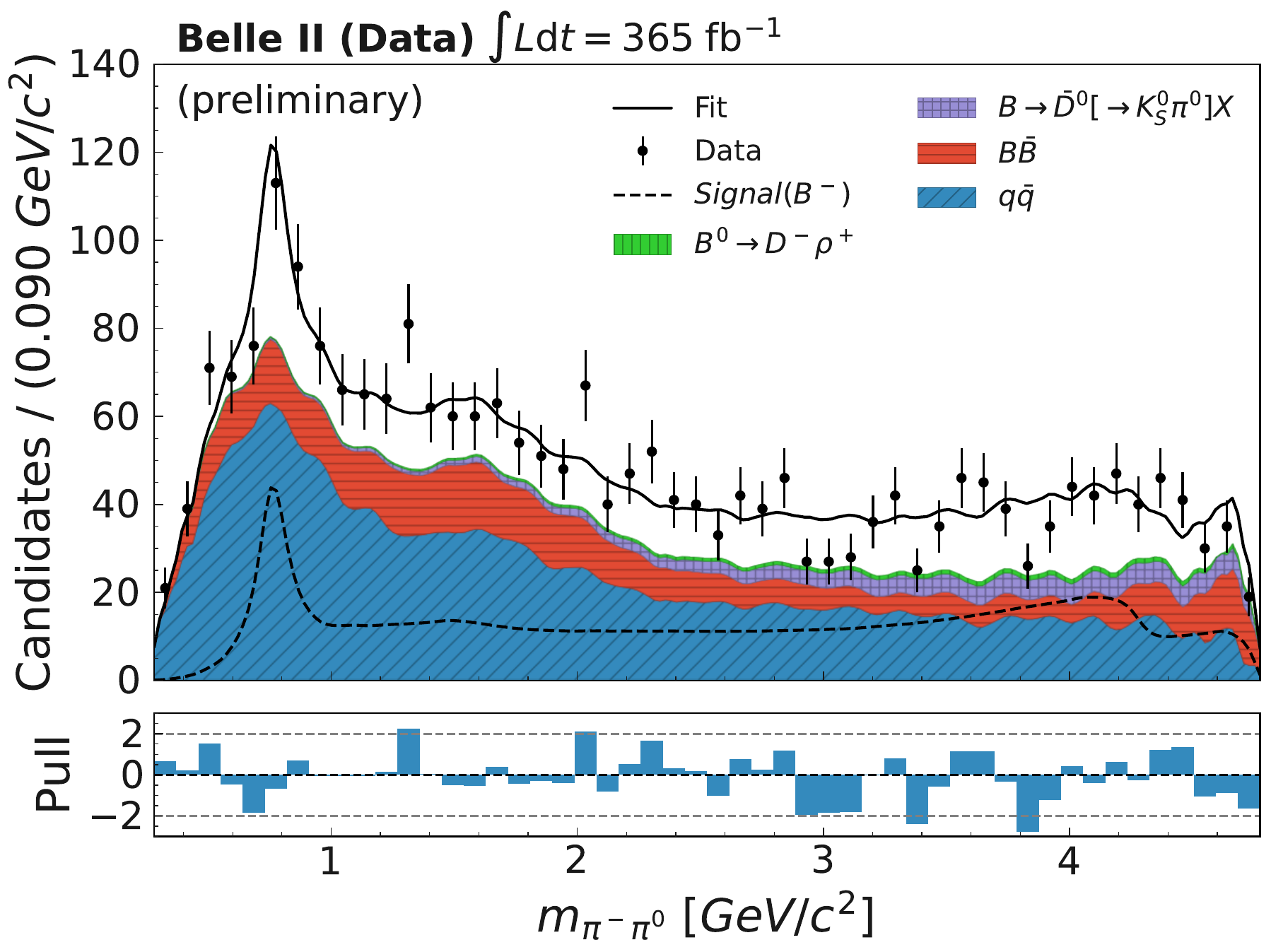}
    \caption{\signalBp individual flavor state distributions in real data (data points) of $m_{\KS\pi}$ (top), $m_{\KS\piz}$ (middle) and $m_{\pi\piz}$ (bottom) for \signalBp (left) and \antisignalBp (right). The fit projections are overlaid. The total model is shown as a black line, the signal component as a dashed black line, the continuum and \BBbar backgrounds as blue and red shaded areas, respectively. The backgrounds via \D resonances are shown as green and purple shaded areas for \decay{\Bzb}{\Dp[\KS\pip]\rho^-[\pim\piz]} and {\decay{\Bb}{\Dz[\KS\piz]X}\xspace} decays, respectively. The bottom panel in each plot shows the associated pulls.}
    \label{fig:data_plot_masses_Bp}
\end{figure}

\begin{figure}[h!]
    \centering
        \includegraphics[width=0.48\textwidth]{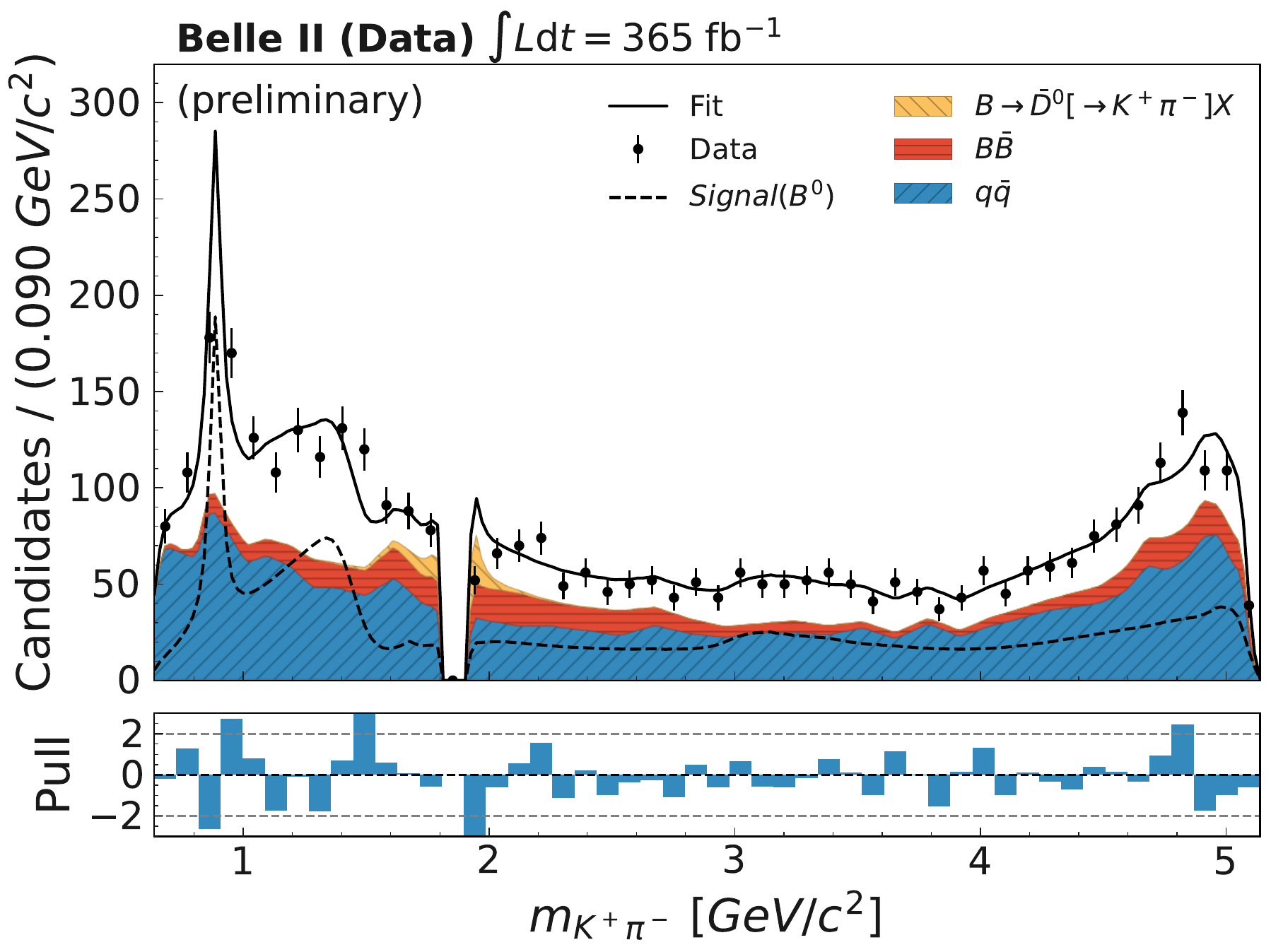}
        \includegraphics[width=0.48\textwidth]{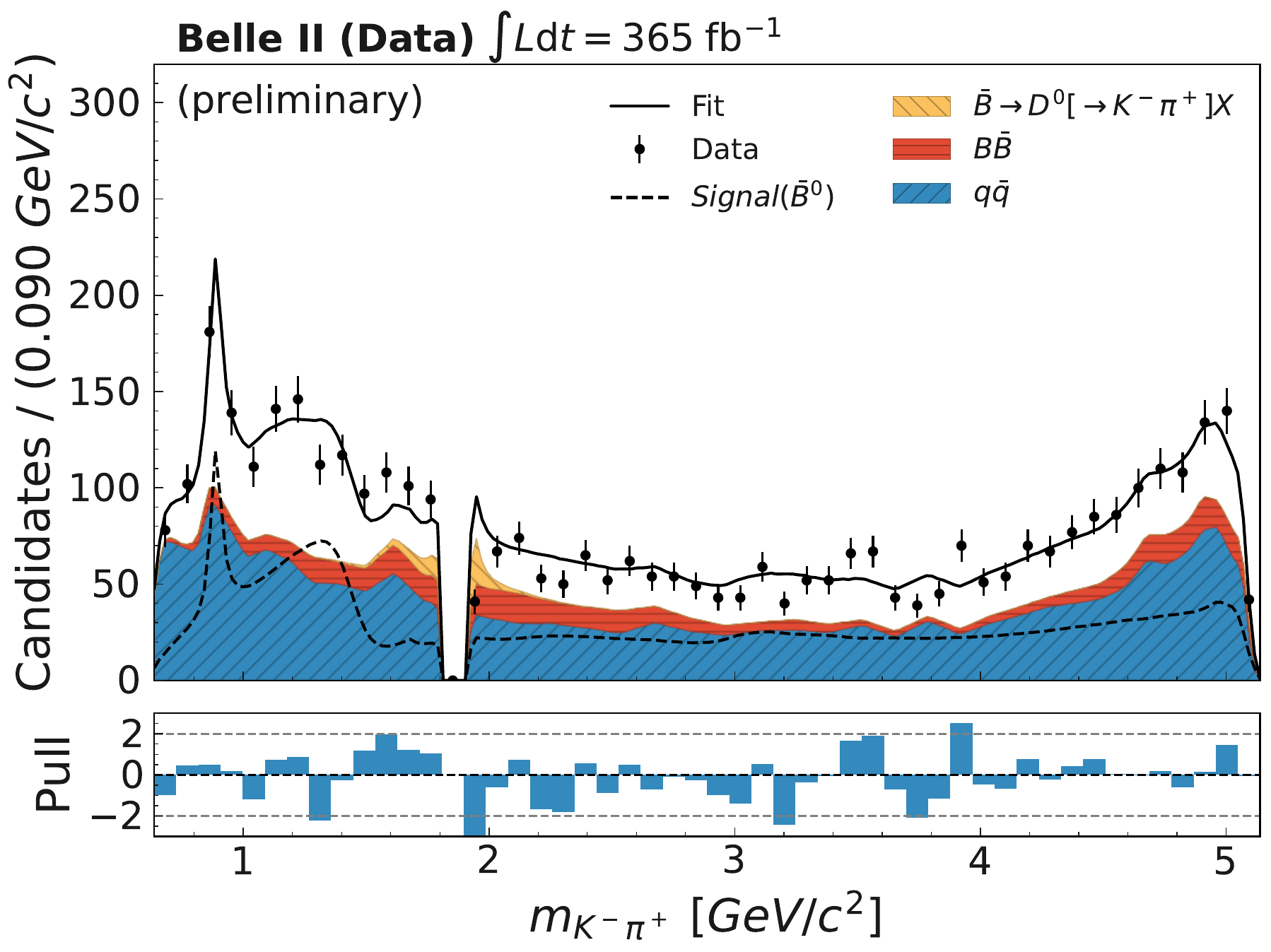}
        \includegraphics[width=0.48\textwidth]{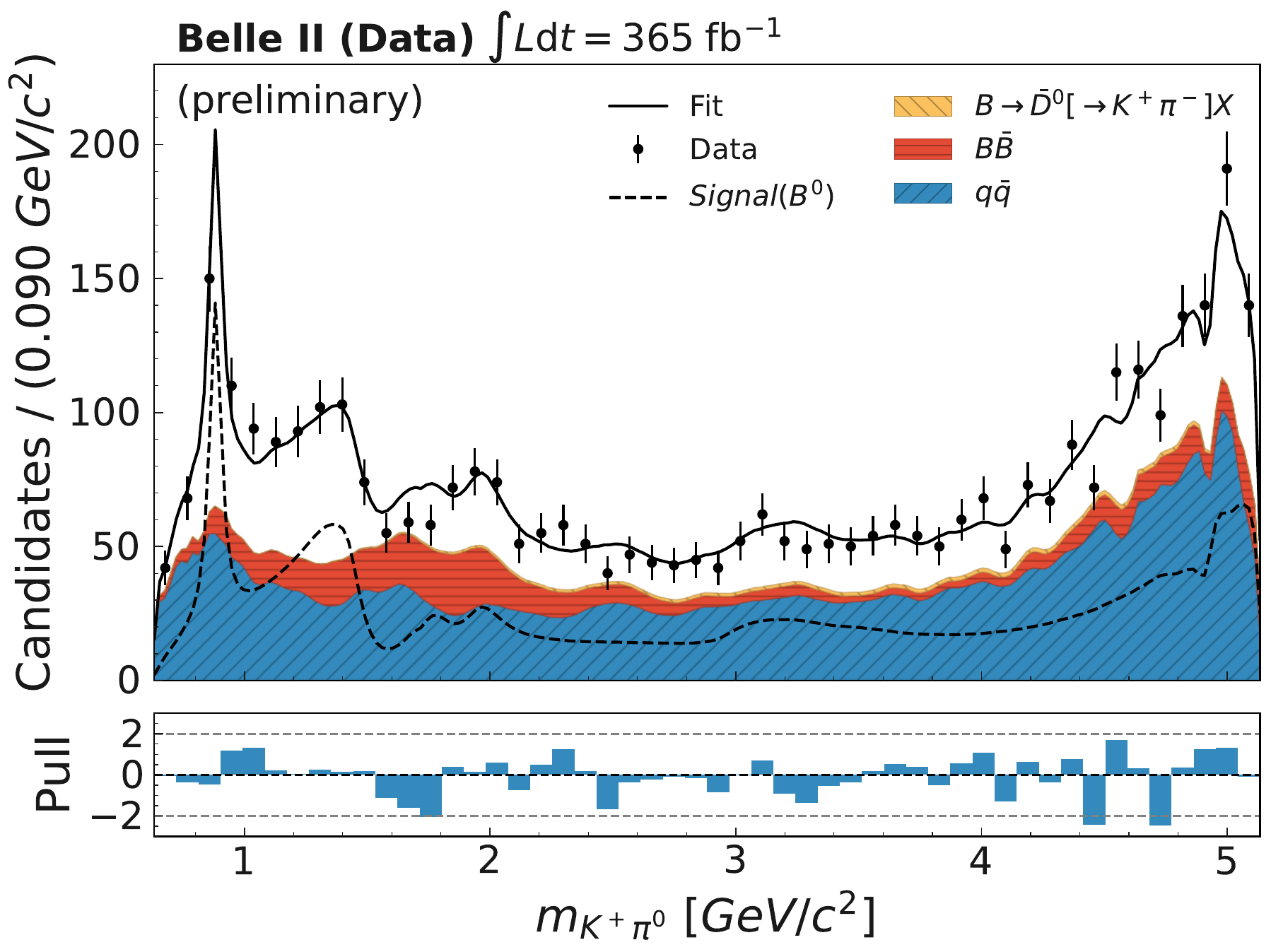}
        \includegraphics[width=0.48\textwidth]{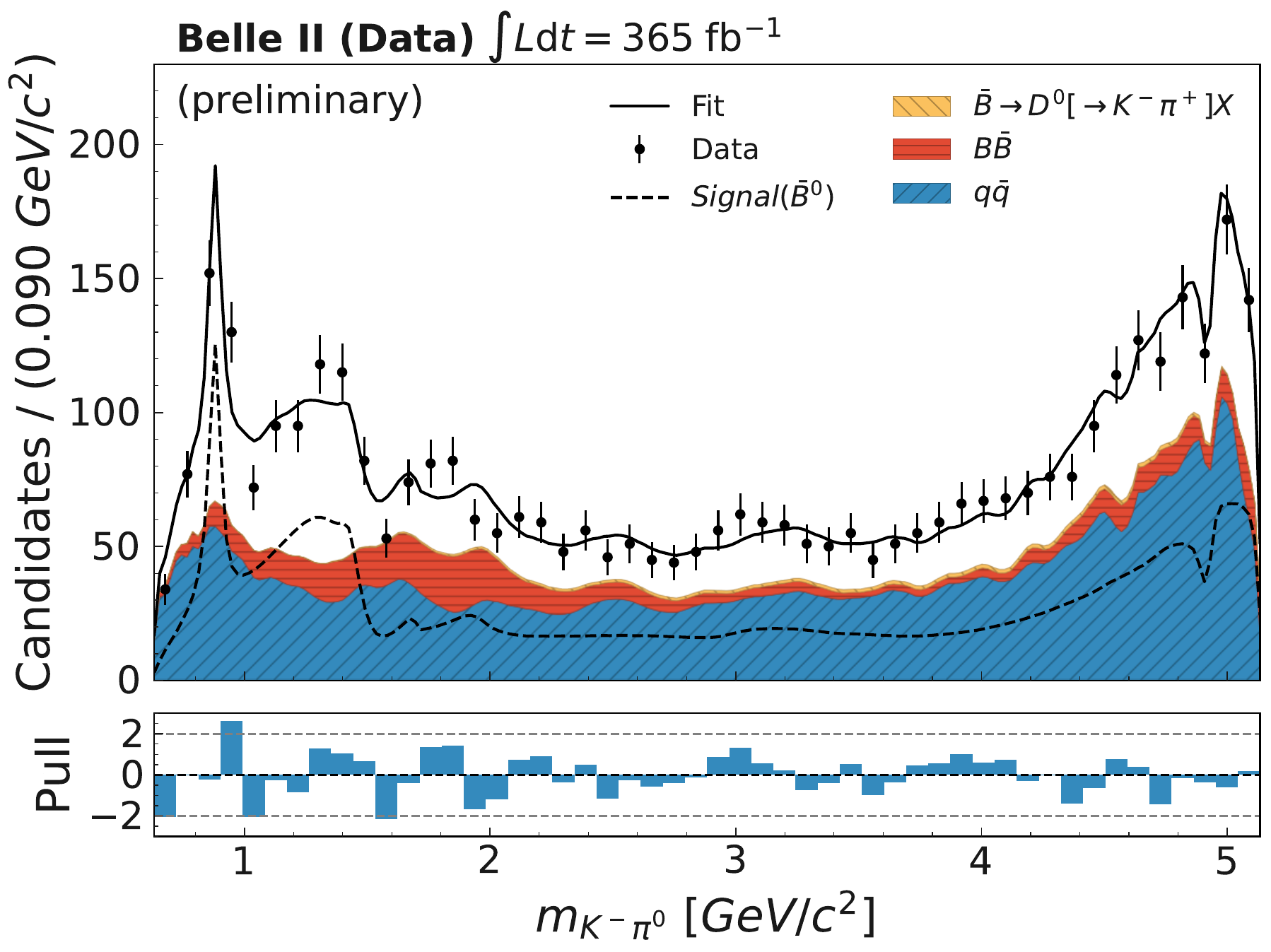}        \includegraphics[width=0.48\textwidth]{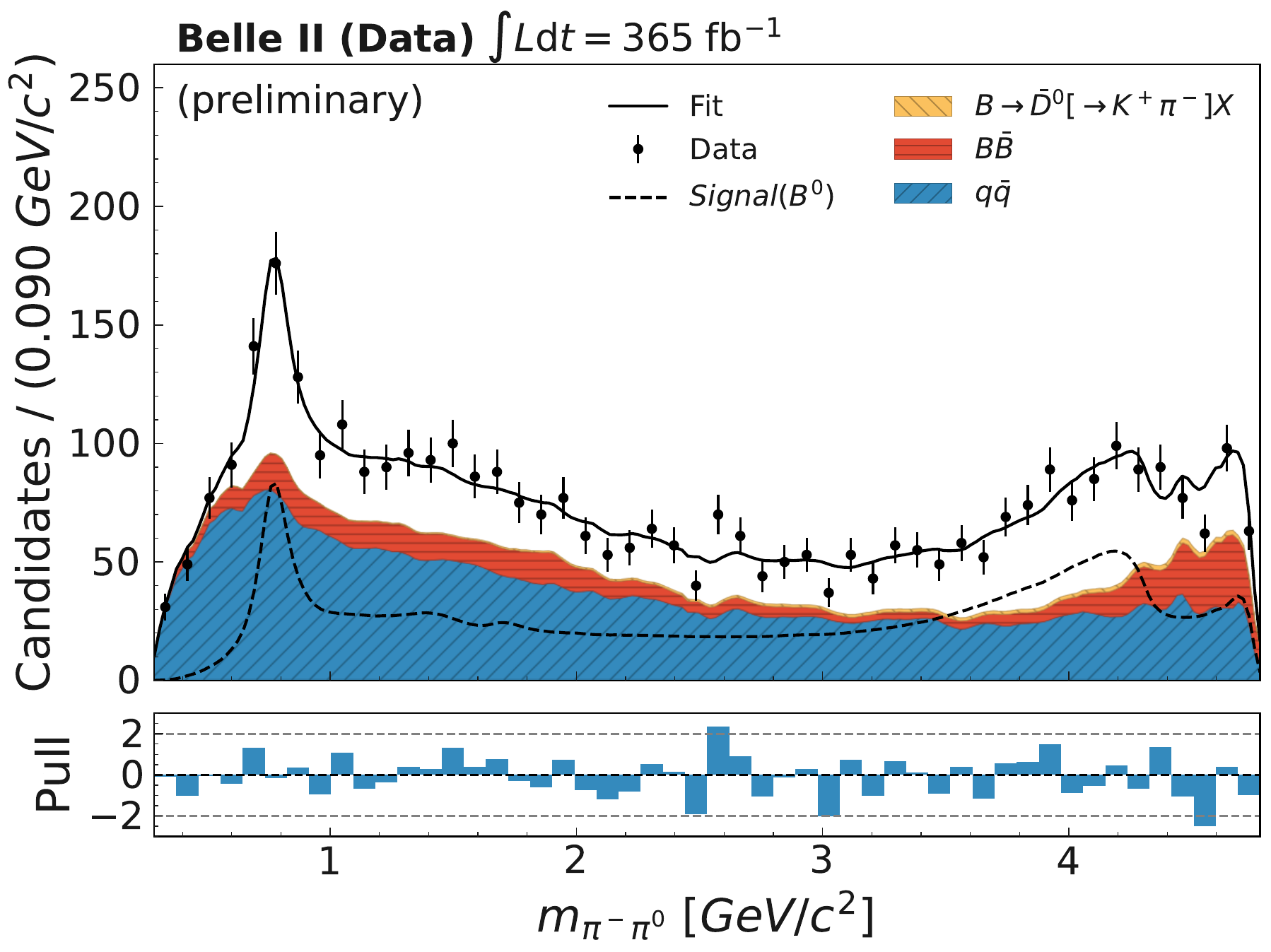}
        \includegraphics[width=0.48\textwidth]{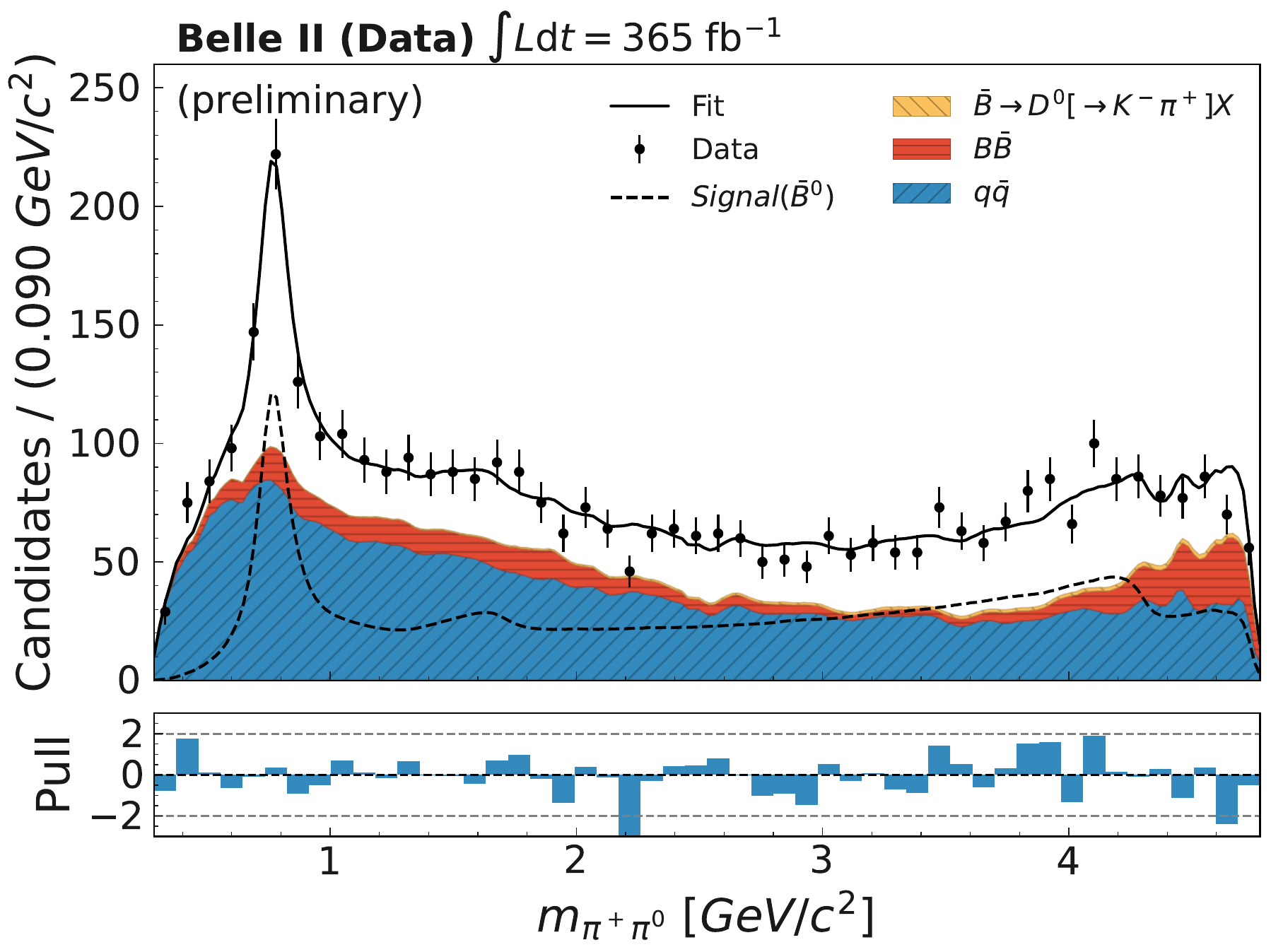}
    \caption{\signalBz individual flavor state distributions in real data (data points) of $m_{K\pi}$ (top), $m_{K\piz}$ (middle) and $m_{\pi\piz}$ (bottom) for \signalBz (left) and \antisignalBz (right). The fit projections are overlaid. The total model is shown as a black line, the signal component as a dashed black line, the continuum and \BBbar backgrounds as blue and red shaded areas, respectively. The {\decay{\B}{\Dzb[K^+\pim]X}\xspace} decays are shown as an orange shaded area. The bottom panel on each plot shows the associated pulls.}
    \label{fig:data_plot_masses_B0}
\end{figure}

\begin{figure}[h!]
    \centering
        \includegraphics[width=0.48\textwidth]{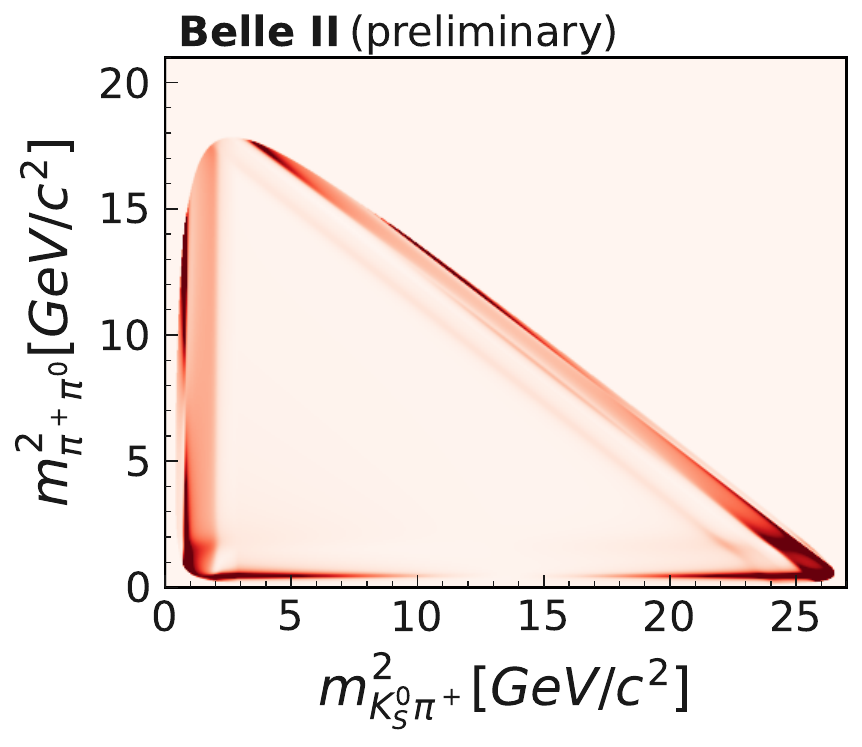}
        \includegraphics[width=0.48\textwidth]{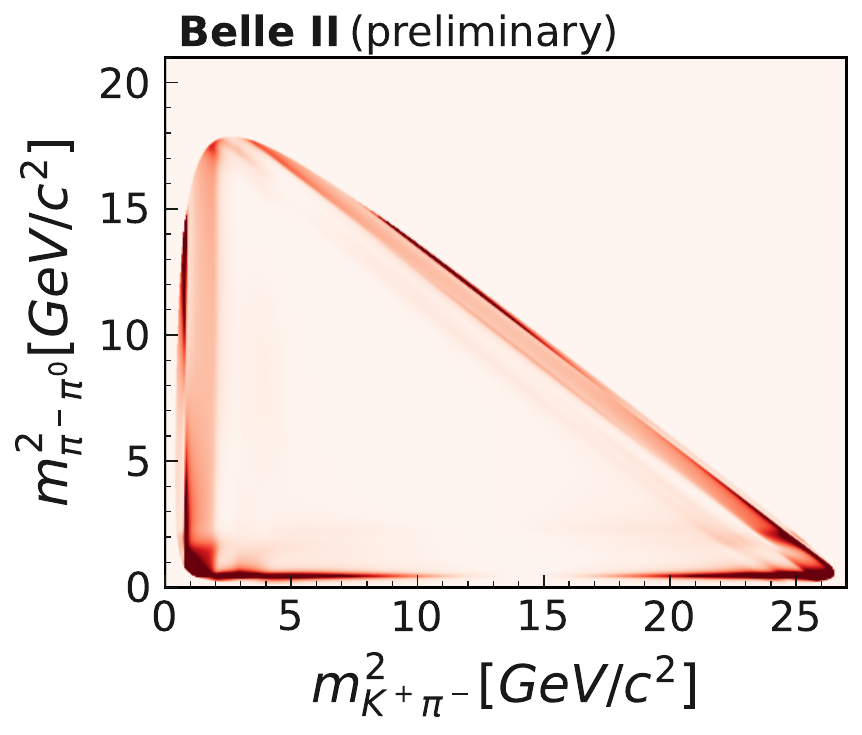}
    \caption{Distribution of signal events in the Dalitz plane for \signalBp (left) and \signalBz (right) decays generated using the selected model and fitted parameters.}
    \label{fig:sig_dist}
\end{figure}

Additional distributions and validation plots are presented in this Appendix. We show the acceptance and SCF fraction in the square Dalitz plot variables of the \signalBp and \signalBz decays in Fig.~\ref{fig:acc_scf}. We show the result of the regularization fits for the resonance selection in Fig.~\ref{fig:res_sel}. We then list the individual contributions to the total uncertainties on the \BR~and \ACP values for \signalBp in Tables~\ref{tab:Bp_unc_br} and \ref{tab:Bp_unc_ACP} and for \signalBz in Tables~\ref{tab:B0_unc_br} and \ref{tab:B0_unc_ACP}. We also support the discussion of the fit results in Sec.~\ref{sec:Results} by adding the fit projections in the invariant masses of the final-state particle combinations in Figs.~\ref{fig:data_plot_masses_Bp} and \ref{fig:data_plot_masses_B0} for \signalBp and \signalBz, respectively. Finally, we show a simulation of the signal components for \signalBp and \signalBz decays with the used resonance parametrization and the obtained coupling parameters from the fit. We show the obtained distributions in the Dalitz plane in Fig.~\ref{fig:sig_dist}.

\begin{table}
    \caption{Systematic and statistical uncertainties of the \BF~values for the considered resonances and the inclusive decay of the \signalBp channel in units of $10^{-7}$.}
    \label{tab:Bp_unc_br}
    \centering
\begin{tabular}{l S S S S S S S S S S}
\hline\hline
Resonance & \rotatebox{270}{$(K\pi)^{*+}_0$ }  & \rotatebox{270}{$(K\pi)^{*0}_0$ }  & \rotatebox{270}{$K_0^*(1950)^0$ }  & \rotatebox{270}{$K^*(892)^+$ }  & \rotatebox{270}{$K^*(892)^0$ }  & \rotatebox{270}{$K_2^*(1430)^0$ }  & \rotatebox{270}{$\rho(770)$ }  & \rotatebox{270}{$\rho(1450)[\to \pip \piz]$}  & \rotatebox{270}{non-resonant }  & \rotatebox{270}{Inclusive }  \\ \hline
Source & \multicolumn{10}{c}{Uncertainties on \BF~$[10^{-7}]$} \\
\hline
\FourS counting             & 3.1 & 5.1 & 0.7 & 1.4 & 1.3 & 2.6 & 1.9 & 0.4 & 1.0 & 9.0 \\
$f^{+-/00}$ uncertainty     & 4.7 & 7.8 & 1.1 & 2.1 & 2.0 & 4.0 & 2.9 & 0.7 & 1.6 & 13.6 \\
Tracking efficiency         & 1.6 & 2.6 & 0.4 & 0.7 & 0.7 & 1.4 & 1.0 & 0.2 & 0.5 & 4.6 \\
CS efficiency               & 2.5 & 4.1 & 0.6 & 1.1 & 1.1 & 2.1 & 1.5 & 0.3 & 0.8 & 7.1 \\
\KS efficiency correction   & 5.6 & 9.5 & 1.4 & 3.0 & 2.3 & 3.8 & 6.3 & 2.0 & 2.1 & 20.5 \\
Pion efficiency correction  & 0.6 & 2.9 & 0.7 & 1.1 & 1.0 & 1.3 & 1.3 & 0.6 & 0.6 & 3.2 \\
\piz efficiency correction  & 2.3 & 4.0 & 0.6 & 1.1 & 0.9 & 2.1 & 1.4 & 0.3 & 0.7 & 6.5 \\
Flavor assignment           & 5.0 & 18.1 & 1.0 & 0.4 & 3.4 & 3.6 & 1.9 & 7.3 & 0.1 & 9.4 \\
Ensemble test               & 1.9 & 6.4 & 4.7 & 1.2 & 2.9 & 13.8 & 1.2 & 1.5 & 2.5 & 2.9 \\
\qqbar model stat.   & 0.1 & 0.6 & 0.1 & 0.1 & 0.4 & 0.4 & 0.1 & 0.1 & 0.1 & 0.2 \\
\BBbar mismodeling   & 8.4 & 0.3 & 10.4 & 4.7 & 0.5 & 5.8 & 0.1 & 6.9 & 5.5 & 10.1 \\
\BBbar model stat.   & 6.6 & 12.4 & 3.9 & 2.3 & 3.9 & 19.1 & 6.5 & 4.4 & 6.6 & 34.4 \\
Resonance selection         & 15.1 & 101.6 & 51.5 & 7.6 & 7.8 & 65.3 & 14.9 & 31.3 & 11.6 & 7.1 \\
Lineshape parameters        & 3.1 & 39.2 & 11.9 & 2.7 & 4.6 & 40.8 & 1.1 & 3.3 & 3.9 & 9.0 \\
\hline
Total Systematic & 21.4 & 112.2 & 54.3 & 10.7 & 11.5 & 81.1 & 18.2 & 33.5 & 15.5 & 48.2 \\
\hline
Statistical & 46.7 & 70.2 & 33.3 & 14.4 & 30.1 & 48.6 & 17.2 & 19.3 & 17.1 & 33.3 \\
\hline
Total & 51.4 & 132.4 & 63.7 & 17.9 & 32.3 & 94.6 & 25.0 & 38.6 & 23.1 & 58.6 \\
\hline\hline
\end{tabular}
\end{table}

\begin{table}
    \caption{Systematic and statistical uncertainties of the \ACP values for the considered resonances and the inclusive decay of the \signalBp channel in units of $10^{-2}$.}
    \label{tab:Bp_unc_ACP}
    \centering

\setlength{\tabcolsep}{2pt}
\begin{tabular}{l S S S S S S S S S S}
\hline\hline
Resonance & \rotatebox{270}{$(K\pi)^{*+}_0$ }  & \rotatebox{270}{$(K\pi)^{*0}_0$ }  & \rotatebox{270}{$K_0^*(1950)^0$ }  & \rotatebox{270}{$K^*(892)^+$ }  & \rotatebox{270}{$K^*(892)^0$ }  & \rotatebox{270}{$K_2^*(1430)^0$ }  & \rotatebox{270}{$\rho(770)$ }  & \rotatebox{270}{$\rho(1450)[\to \pip \piz]$ }  & \rotatebox{270}{non-resonant }  & \rotatebox{270}{Inclusive }  \\ \hline
Source & \multicolumn{10}{c}{Uncertainties on \ACP $[10^{-2}]$} \\
\hline
\KS efficiency correction   & 0.2 & 0.1 & 0.4 & 0.5 & 0.2 & 0.1 & 0.2 & 0.2 & 0.2 & 0.0 \\
Pion efficiency correction  & 0.2 & 0.2 & 0.6 & 0.3 & 0.6 & 0.5 & 0.2 & 1.0 & 0.6 & 0.1 \\
\piz efficiency correction  & 0.1 & 0.0 & 0.6 & 0.0 & 0.2 & 0.1 & 0.0 & 0.1 & 0.1 & 0.0 \\
Flavor assignment           & 0.3 & 0.4 & 4.8 & 0.7 & 0.6 & 6.1 & 0.9 & 10.8 & 2.6 & 0.5 \\
Ensemble test               & 0.7 & 1.8 & 6.8 & 1.2 & 2.6 & 2.9 & 1.1 & 3.9 & 1.8 & 0.4 \\
\qqbar model stat.   & 0.1 & 0.1 & 0.2 & 0.1 & 0.4 & 0.2 & 0.1 & 0.2 & 0.1 & 0.0 \\
\BBbar mismodeling   & 2.2 & 0.3 & 2.4 & 2.7 & 0.1 & 4.1 & 0.1 & 1.2 & 2.1 & 0.2 \\
\BBbar model stat.   & 1.3 & 1.6 & 4.2 & 1.0 & 1.9 & 2.7 & 1.0 & 3.2 & 2.7 & 0.6 \\
Resonance selection         & 4.4 & 20.2 & 38.5 & 7.4 & 3.7 & 40.8 & 11.3 & 64.5 & 42.5 & 1.6 \\
Lineshape parameters        & 0.7 & 9.4 & 6.0 & 0.8 & 2.6 & 16.3 & 1.8 & 2.8 & 4.1 & 0.5 \\
\hline
Total Systematic & 5.2 & 22.5 & 40.2 & 8.1 & 5.6 & 44.7 & 11.6 & 65.6 & 42.9 & 1.9 \\
\hline
Statistical & 20.2 & 16.7 & 40.3 & 13.7 & 24.7 & 27.0 & 13.0 & 50.8 & 18.2 & 4.3 \\
\hline
Total & 20.9 & 28.0 & 56.9 & 16.0 & 25.3 & 52.2 & 17.4 & 83.0 & 46.6 & 4.7 \\
\hline\hline
\end{tabular}
\end{table}

\begin{table}[p]
    \caption{Systematic and statistical uncertainties of the \BF~values for the considered resonances and the inclusive decay of the \signalBz channel in units of $10^{-7}$.}
    \label{tab:B0_unc_br}
    \centering
    \setlength{\tabcolsep}{2pt}
    \rotatebox{90}{
\begin{tabular}{l S S S S S S S S S S S S S S}
\hline\hline
Resonance & \rotatebox{270}{$(K\pi)^{*+}_0$ }  & \rotatebox{270}{$(K\pi)^{*0}_0$ }  & \rotatebox{270}{$K_0^*(1950)^+$ }  & \rotatebox{270}{$K^*(892)^+$ }  & \rotatebox{270}{$K^*(892)^0$ }  & \rotatebox{270}{$K_2^*(1430)^+$ }  & \rotatebox{270}{$K_2^*(1980)^+[\to \Kp \piz]$ }  & \rotatebox{270}{$K_2^*(1980)^0[\to \Kp \pim]$ }  & \rotatebox{270}{$K_3^*(1780)^+$ }  & \rotatebox{270}{$\rho(770)$ }  & \rotatebox{270}{$\rho(1450)[\to \pim \piz]$ }  & \rotatebox{270}{$\rho_3(1690)$ }  & \rotatebox{270}{non-resonant }  & \rotatebox{270}{Inclusive }  \\ \hline
Source & \multicolumn{10}{c}{Uncertainties on \BF~$[10^{-7}]$} \\
\hline
\FourS counting             & 3.4 & 2.8 & 0.2 & 1.6 & 0.7 & 1.1 & 0.2 & 0.2 & 1.4 & 2.3 & 0.7 & 0.2 & 0.3 & 7.3 \\
$f^{+-/00}$ uncertainty     & 4.0 & 3.3 & 0.3 & 1.9 & 0.8 & 1.2 & 0.3 & 0.2 & 1.7 & 2.7 & 0.8 & 0.2 & 0.4 & 8.5 \\
Tracking efficiency         & 1.2 & 1.0 & 0.1 & 0.6 & 0.2 & 0.4 & 0.1 & 0.1 & 0.5 & 0.8 & 0.2 & 0.1 & 0.1 & 2.5 \\
CS efficiency               & 3.0 & 2.5 & 0.2 & 1.5 & 0.6 & 0.9 & 0.2 & 0.2 & 1.2 & 2.0 & 0.6 & 0.2 & 0.3 & 6.4 \\
Kaon efficiency correction  & 3.3 & 1.6 & 0.4 & 0.8 & 0.3 & 3.1 & 1.0 & 0.6 & 2.1 & 1.2 & 0.3 & 0.2 & 0.2 & 3.9 \\
Pion efficiency correction  & 1.8 & 0.5 & 0.4 & 0.8 & 0.3 & 0.7 & 0.3 & 0.2 & 0.9 & 1.0 & 0.3 & 0.1 & 0.3 & 1.8 \\
\piz efficiency correction  & 2.4 & 2.0 & 0.2 & 1.1 & 0.5 & 0.8 & 0.2 & 0.1 & 1.0 & 1.6 & 0.5 & 0.1 & 0.2 & 5.0 \\
Flavor assignment           & 3.5 & 2.5 & 7.1 & 3.4 & 0.6 & 1.7 & 4.3 & 1.2 & 1.2 & 0.7 & 1.8 & 1.1 & 0.6 & 5.3 \\
Ensemble test               & 2.4 & 1.9 & 1.6 & 1.5 & 1.2 & 4.6 & 2.0 & 0.5 & 13.3 & 1.8 & 0.8 & 0.7 & 1.8 & 5.9 \\
\qqbar model stat.   & 0.2 & 0.1 & 0.1 & 0.1 & 0.1 & 0.1 & 0.0 & 0.0 & 0.2 & 0.1 & 0.1 & 0.0 & 0.0 & 0.2 \\
\BBbar mismodeling   & 4.3 & 11.1 & 5.0 & 0.3 & 0.1 & 5.3 & 1.8 & 0.0 & 12.3 & 0.7 & 1.1 & 0.8 & 1.2 & 1.7 \\
\BBbar model stat.   & 5.5 & 5.8 & 2.0 & 1.3 & 0.7 & 4.9 & 2.1 & 0.8 & 9.2 & 4.5 & 2.5 & 0.9 & 2.1 & 16.7 \\
Resonance selection         & 10.8 & 4.2 & 20.5 & 3.0 & 0.3 & 2.0 & 16.8 & 0.5 & 5.7 & 4.2 & 1.0 & 0.6 & 1.5 & 1.6 \\
Lineshape parameters        & 14.1 & 3.1 & 5.8 & 3.1 & 0.7 & 20.7 & 2.9 & 2.8 & 9.4 & 1.8 & 5.4 & 1.9 & 3.1 & 4.1 \\
\hline
Total Systematic & 21.0 & 15.0 & 23.1 & 6.7 & 2.2 & 22.9 & 18.0 & 3.3 & 23.4 & 8.3 & 6.6 & 2.7 & 4.6 & 24.1 \\
\hline
Statistical & 70.3 & 19.4 & 16.6 & 13.6 & 5.7 & 25.8 & 18.0 & 6.0 & 54.5 & 13.3 & 24.2 & 15.5 & 9.1 & 18.2 \\
\hline
Total & 73.3 & 24.5 & 28.4 & 15.2 & 6.1 & 34.5 & 25.4 & 6.8 & 59.4 & 15.6 & 25.0 & 15.8 & 10.2 & 30.2 \\
\hline\hline
\end{tabular}}
\end{table}

\begin{table}[p]
    \caption{Systematic and statistical uncertainties of the \ACP values for the considered resonances and the inclusive decay of the \signalBz channel in units of $10^{-2}$.}
    \label{tab:B0_unc_ACP}
    \centering
    \setlength{\tabcolsep}{2pt}
    \rotatebox{90}{
\begin{tabular}{l S S S S S S S S S S S S S S}
\hline\hline
Resonance & \rotatebox{270}{$(K\pi)^{*+}_0$ }  & \rotatebox{270}{$(K\pi)^{*0}_0$ }  & \rotatebox{270}{$K_0^*(1950)^+$ }  & \rotatebox{270}{$K^*(892)^+$ }  & \rotatebox{270}{$K^*(892)^0$ }  & \rotatebox{270}{$K_2^*(1430)^+$ }  & \rotatebox{270}{$K_2^*(1980)^+[\to \Kp \piz]$ }  & \rotatebox{270}{$K_2^*(1980)^0[\to \Kp \pim]$ }  & \rotatebox{270}{$K_3^*(1780)^+$ }  & \rotatebox{270}{$\rho(770)$ }  & \rotatebox{270}{$\rho(1450)[\to \pim \piz]$ }  & \rotatebox{270}{$\rho_3(1690)$ }  & \rotatebox{270}{non-resonant }  & \rotatebox{270}{Inclusive }  \\ \hline
Source & \multicolumn{10}{c}{Uncertainties on \ACP $[10^{-2}]$} \\
\hline
Kaon efficiency correction  & 0.6 & 0.2 & 2.0 & 0.2 & 0.3 & 0.5 & 3.3 & 1.0 & 0.8 & 0.2 & 0.3 & 2.2 & 0.5 & 0.2 \\
Pion efficiency correction  & 0.2 & 0.1 & 1.4 & 0.1 & 0.4 & 0.6 & 1.3 & 0.7 & 0.2 & 0.1 & 0.4 & 2.6 & 1.9 & 0.1 \\
\piz efficiency correction  & 0.1 & 0.0 & 0.3 & 0.1 & 0.1 & 0.1 & 0.4 & 0.2 & 0.1 & 0.0 & 0.0 & 0.2 & 0.1 & 0.0 \\
Flavor assignment           & 3.5 & 1.0 & 27.0 & 0.4 & 0.4 & 1.0 & 16.7 & 5.0 & 1.5 & 0.5 & 1.6 & 11.4 & 0.9 & 0.2 \\
Ensemble test               & 1.0 & 1.4 & 4.7 & 1.2 & 1.7 & 3.7 & 7.2 & 3.3 & 4.2 & 0.7 & 2.4 & 10.5 & 1.9 & 0.3 \\
\qqbar model stat.   & 0.1 & 0.0 & 0.2 & 0.0 & 0.2 & 0.3 & 0.3 & 0.2 & 0.1 & 0.0 & 0.0 & 0.4 & 0.2 & 0.0 \\
\BBbar mismodeling   & 1.3 & 1.9 & 10.1 & 0.2 & 0.1 & 2.8 & 9.6 & 1.2 & 3.5 & 0.6 & 1.9 & 0.1 & 2.4 & 0.2 \\
\BBbar model stat.   & 1.7 & 0.9 & 6.6 & 0.5 & 0.9 & 2.5 & 6.2 & 3.5 & 2.8 & 0.5 & 1.2 & 6.7 & 4.3 & 0.4 \\
Resonance selection         & 3.0 & 2.1 & 5.3 & 2.6 & 0.6 & 17.4 & 29.7 & 7.1 & 7.2 & 0.5 & 0.4 & 3.2 & 16.2 & 0.0 \\
Lineshape parameters        & 6.7 & 2.1 & 20.9 & 1.7 & 1.8 & 9.0 & 14.7 & 15.3 & 3.8 & 1.3 & 1.8 & 8.9 & 17.5 & 0.6 \\
\hline
Total Systematic & 8.4 & 4.0 & 37.0 & 3.4 & 2.7 & 20.4 & 39.7 & 18.4 & 10.3 & 1.8 & 4.1 & 19.6 & 24.6 & 0.9 \\
\hline
Statistical & 19.5 & 11.3 & 47.4 & 11.0 & 10.1 & 43.0 & 51.5 & 40.1 & 44.3 & 8.6 & 46.0 & 47.1 & 31.1 & 2.8 \\
\hline
Total & 21.2 & 12.0 & 60.1 & 11.5 & 10.4 & 47.6 & 65.0 & 44.1 & 45.5 & 8.8 & 46.2 & 51.0 & 39.7 & 2.9 \\
\hline\hline
\end{tabular}}
\end{table}

\clearpage

This work, based on data collected using the Belle II detector, which was built and commissioned prior to March 2019,
was supported by
Higher Education and Science Committee of the Republic of Armenia Grant No.~23LCG-1C011;
Australian Research Council and Research Grants
No.~DP200101792, 
No.~DP210101900, 
No.~DP210102831, 
No.~DE220100462, 
No.~LE210100098, 
and
No.~LE230100085; 
Austrian Federal Ministry of Education, Science and Research,
Austrian Science Fund (FWF) Grants
DOI:~10.55776/P34529,
DOI:~10.55776/J4731,
DOI:~10.55776/J4625,
DOI:~10.55776/M3153,
and
DOI:~10.55776/PAT1836324,
and
Horizon 2020 ERC Starting Grant No.~947006 ``InterLeptons'';
Natural Sciences and Engineering Research Council of Canada, Digital Research Alliance of Canada, and Canada Foundation for Innovation;
National Key R\&D Program of China under Contract No.~2024YFA1610503,
and
No.~2024YFA1610504
National Natural Science Foundation of China and Research Grants
No.~11575017,
No.~11761141009,
No.~11705209,
No.~11975076,
No.~12135005,
No.~12150004,
No.~12161141008,
No.~12405099,
No.~12475093,
and
No.~12175041,
and Shandong Provincial Natural Science Foundation Project~ZR2022JQ02;
the Czech Science Foundation Grant No. 22-18469S,  Regional funds of EU/MEYS: OPJAK
FORTE CZ.02.01.01/00/22\_008/0004632 
and
Charles University Grant Agency project No. 246122;
European Research Council, Seventh Framework PIEF-GA-2013-622527,
Horizon 2020 ERC-Advanced Grants No.~267104 and No.~884719,
Horizon 2020 ERC-Consolidator Grant No.~819127,
Horizon 2020 Marie Sklodowska-Curie Grant Agreement No.~700525 ``NIOBE''
and
No.~101026516,
and
Horizon Europe Marie Sklodowska-Curie Staff Exchange project JENNIFER3 Grant Agreement No.~101183137 (European grants);
L’Institut National de Physique Nucl\'eaire et de Physique des
Particules (IN2P3) du CNRS under Project Identification No.
CNRS-IN2P3-14-PP-033
and L’Agence Nationale de la Recherche (ANR) under Grant No. ANR-23-CE31-
0018 and ANR-25-CE31-1333 (France);
BMFTR, DFG, HGF, MPG, and AvH Foundation (Germany);
Department of Atomic Energy under Project Identification No.~RTI 4002,
Department of Science and Technology,
and
UPES SEED funding programs
No.~UPES/R\&D-SEED-INFRA/17052023/01 and
No.~UPES/R\&D-SOE/20062022/06 (India);
Israel Science Foundation Grant No.~2476/17,
U.S.-Israel Binational Science Foundation Grant No.~2016113, and
Israel Ministry of Science Grant No.~3-16543;
Istituto Nazionale di Fisica Nucleare and the Research Grants BELLE2,
and
the ICSC – Centro Nazionale di Ricerca in High Performance Computing, Big Data and Quantum Computing, funded by European Union – NextGenerationEU;
Japan Society for the Promotion of Science, Grant-in-Aid for Scientific Research Grants
No.~16H03993,
No.~16H06492,
No.~16K05323,
No.~17H01133,
No.~17H05405,
No.~18K03621,
No.~18H03710,
No.~18H05226,
No.~19H00682, 
No.~20H05850,
No.~20H05858,
No.~22H00144,
No.~22K14056,
No.~22K21347,
No.~23H05433,
No.~26220706,
No.~26400255,
and
No.~26H02056,
and
the Ministry of Education, Culture, Sports, Science, and Technology (MEXT) of Japan;  
National Research Foundation (NRF) of Korea Grants
No.~2021R1-F1A-1064008,
No.~2022R1-A2C-1003993,
No.~RS-2018-NR031074,
No.~RS-2021-NR060129,
No.~RS-2024-00354342,
No.~RS-2025-02219521,
No.~RS-2026-25471491,
No.~RS-2026-25480677,
and
No.~RS-2026-25486791,
Radiation Science Research Institute,
Foreign Large-Size Research Facility Application Supporting project,
the Global Science Experimental Data Hub Center, the Korea Institute of Science and
Technology Information (K26L1M2C3)
and
KREONET/GLORIAD;
Universiti Malaya RU grant, Akademi Sains Malaysia, and Ministry of Education Malaysia;
Frontiers of Science Program Contracts
No.~FOINS-296,
No.~CB-221329,
No.~CB-236394,
No.~CB-254409,
and
No.~CB-180023, and SEP-CINVESTAV Research Grant No.~237 (Mexico);
the Polish Ministry of Science and Higher Education and the National Science Center;
the Ministry of Science and Higher Education of the Russian Federation
and
the HSE University Basic Research Program, Moscow;
University of Tabuk Research Grants
No.~S-0256-1438 and No.~S-0280-1439 (Saudi Arabia);
Slovenian Research Agency and Research Grants
No.~J1-50010
and
No.~P1-0135;
Basque Government through grant IT1977-26,Ikerbasque, Basque Foundation for Science,
State Agency for Research of the Spanish Ministry of Science, Innovation and Universities (MICIU/AEI) through
Grants No. PID2022-136510NB-C33, PID2025-174203NB-I00, and the Severo Ochoa project CEX2023-001292-S,
State Secretariat for  Telecommunications and Digital Infrastructure with reference TSI-069100-2023-0012, Spain;
The Knut and Alice Wallenberg Foundation (Sweden), Contracts No.~2021.0174, No.~2021.0299, and No.~2023.0315;
National Science and Technology Council,
and
Ministry of Education (Taiwan);
Thailand Center of Excellence in Physics;
TUBITAK ULAKBIM (Turkey);
the Science and Technology Facilities Council and the Royal Society of
the United Kingdom;
National Research Foundation of Ukraine, Project No.~2020.02/0257,
and
Ministry of Education and Science of Ukraine;
the U.S. National Science Foundation and Research Grants
No.~PHY-1913789 
and
No.~PHY-2412002, 
and the U.S. Department of Energy and Research Awards
No.~DE-AC06-76RLO1830, 
No.~DE-SC0007983, 
No.~DE-SC0009824, 
No.~DE-SC0009973, 
No.~DE-SC0010007, 
No.~DE-SC0010073, 
No.~DE-SC0010118, 
No.~DE-SC0010504, 
No.~DE-SC0011784, 
No.~DE-SC0012704, 
No.~DE-SC0019230, 
No.~DE-SC0026613, 
No.~DE-SC0026215, 
No.~DE-SC0022350, 
No.~DE-SC0023470; 
and
the Vietnam Academy of Science and Technology (VAST) under Grant
No.~DL0000.05/26-27.

These acknowledgements are not to be interpreted as an endorsement of any statement made
by any of our institutes, funding agencies, governments, or their representatives.

We thank the SuperKEKB team for delivering high-luminosity collisions;
the KEK cryogenics group for the efficient operation of the detector solenoid magnet and IBBelle on site;
the KEK Computing Research Center for on-site computing support; the NII for SINET6 network support;
and the raw-data centers hosted by BNL, DESY, GridKa, IN2P3, INFN, 
and the University of Victoria.

We thank Arkaitz Rodas for providing the parametrization used for the $K \pi$ S-wave.

\ifdefvoid{\hepdata}{}{Numerical data corresponding to the results presented are available as HEPData.}
The full Belle II data are not publicly available.
The collaboration will consider requests for access to the data that support this article.

\bibliographystyle{JHEP}
\bibliography{belle2-references,references}

\end{document}